\documentclass[11pt,a4paper]{article}
\usepackage[a4paper,top=24mm,bottom=24mm,left=23mm,right=23mm,headheight=15pt,headsep=6mm,footskip=11mm]{geometry}
\usepackage{amsmath,amsthm,amssymb,graphicx,booktabs,tabularx,multirow}
\usepackage{algorithm}
\usepackage[noend]{algorithmic}
\usepackage{fontspec,xeCJK}
\setCJKsansfont{FandolHei-Regular.otf}
\setCJKmonofont{FandolFang-Regular.otf}
\usepackage{unicode-math}
\usepackage{fancyhdr,caption,titlesec,needspace,placeins,enumitem,xcolor,tikz}
\usepackage[unicode=true,colorlinks=true,bookmarksnumbered=true,bookmarksopen=false,hypertexnames=false]{hyperref}
\definecolor{ink}{gray}{0}
\definecolor{teal}{HTML}{006761}
\definecolor{gridline}{HTML}{A9BACA}
\definecolor{blue}{HTML}{30289E}
\definecolor{orange}{HTML}{A44818}
\hypersetup{linkcolor=black,citecolor=black,urlcolor=black,pdfborder={0 0 0},pdfauthor={Lidong Wang, Lingfei Ren, Yonghao Li},pdftitle={Support-sensitive X+Y sorting using only comparisons of pair sums}}
\newif\ifzh
\newcommand{\lang}[2]{\ifzh #2\else #1\fi}
\newcommand{\E}{\mathbb E}
\newcommand{\Fp}{\mathbb F_p}
\newcommand{\rowsp}{\operatorname{row}}
\newcommand{\rk}{\operatorname{rank}}
\newcommand{\vz}{\mathbf v_z}
\newcommand{\vw}{\mathbf v_w}
\newcommand{\G}{\mathcal G}
\newcommand{\upcite}[1]{\unskip\nobreak\textsuperscript{\cite{#1}}}
\newcommand{\paperstep}[3]{\par\noindent\hangindent=#1\hangafter=1\hspace*{\dimexpr#1-1.75em\relax}\makebox[1.75em][l]{#2}#3\par}
\newcommand{\proofguide}[1]{\textbf{#1}\quad\ignorespaces}
\newenvironment{paperproof}{\par\smallskip\noindent\textbf{\lang{Proof.}{证明}}\quad\ignorespaces}{\par\smallskip}
\newtheoremstyle{xy}{6pt}{5pt}{\normalfont}{}{\bfseries}{.}{.55em}{}
\theoremstyle{xy}
\newtheorem{theorem}{\lang{Theorem}{定理}}
\newtheorem{corollary}{\lang{Corollary}{推论}}
\newtheorem{lemma}{\lang{Lemma}{引理}}
\newtheorem{example}{\lang{Example}{例}}
\newtheorem{definition}{\lang{Definition}{定义}}
\newcommand{\paperdisplaywidth}{.99\linewidth}
\newcommand{\papertabletype}{\fontsize{8.9pt}{10.9pt}\selectfont\renewcommand{\arraystretch}{1.12}\setlength{\aboverulesep}{1.1pt}\setlength{\belowrulesep}{1.3pt}}
\newcommand{\papersubtabletitle}[1]{\par\addvspace{4pt}\textbf{#1}\par\addvspace{2pt}}
\newcommand{\papertabnote}[1]{\par\vspace{4pt}\noindent\begin{minipage}{\paperdisplaywidth}
  \fontsize{8.6pt}{10.8pt}\selectfont\setlength{\parindent}{0pt}\rightskip=0pt plus 1.5em
  \lang{\textit{Note.}}{\textbf{注.}}\enspace #1\par\end{minipage}}
\newcommand{\cnenfigcaption}[2]{\caption{\lang{#2}{#1}}}
\newcommand{\cnentablecaption}[2]{\caption{\lang{#2}{#1}}}
\floatname{algorithm}{\lang{Algorithm}{算法}}
\makeatletter
\newcommand{\paperlinenumbers}{\renewcommand{\ALC@lno}{\makebox[1.4em][l]{\footnotesize\arabic{ALC@line}.}}}
\makeatother
\newenvironment{paperalgorithm}[3][n,\mathrm{Less}]{\begin{algorithm}[!htb]\small
   \setlength{\algorithmicindent}{1.3em}\caption{\textbf{#2}$(#1)$}\label{#3}}
   {\end{algorithm}}
\newcommand{\zhkeywords}{%
\renewcommand{\algorithmicfor}{\textbf{对}}
\renewcommand{\algorithmicif}{\textbf{若}}
\renewcommand{\algorithmicthen}{\textbf{则}}
\renewcommand{\algorithmicelse}{\textbf{否则}}
\renewcommand{\algorithmicwhile}{\textbf{当}}
\renewcommand{\algorithmicdo}{\textbf{执行}}}
\newif\ifboth
\fancypagestyle{partopening}{
  \fancyhf{}
  \fancyfoot[C]{\small\thepage}
  \fancyfoot[R]{\small\ifzh\hyperlink{readen}{English version}\else\hyperlink{readzh}{中文全文}\fi}
}
\newcommand{\heading}[4]{%
\ifboth\thispagestyle{partopening}\else\thispagestyle{plain}\fi
\begin{center}\ifboth\ifzh\hypertarget{readzh}{}\else\hypertarget{readen}{}\fi\fi
  {\LARGE\bfseries\color{ink}#1\par}
  \vspace{4mm}
  {\large #2\par}\vspace{1.4mm}
  {\small #3\par}
  {\footnotesize #4\quad\href{mailto:liyonghao@swufe.edu.cn}{liyonghao@swufe.edu.cn}\par}
\end{center}
\vspace{3pt}{\color{ink}\hrule height .6pt}\par\vspace{7pt}}
\newenvironment{summarytext}{\begingroup\small\noindent\textbf{\lang{Abstract.}{摘要}}\enspace\ignorespaces}{\par\endgroup}
\newcommand{\kwline}[1]{\par\smallskip\noindent{\small\textbf{\lang{Keywords.}{关键词}}\enspace #1}\par\medskip{\color{ink}\hrule height .4pt}\vspace{3pt}}
\newcommand{\repo}{\href{https://github.com/WLDKK/xy-sorting-repro}{\nolinkurl{github.com/WLDKK/xy-sorting-repro}}}
\titleformat{\section}{\large\bfseries\color{ink}}{\thesection}{.85em}{}
\titleformat{\subsection}{\normalsize\bfseries\color{ink}}{\thesubsection}{.85em}{}
\titlespacing{\section}{0pt}{15pt plus 3pt minus 2pt}{8pt}
\titlespacing{\subsection}{0pt}{12pt plus 3pt minus 1pt}{6pt}
\setlist[enumerate]{leftmargin=2em,itemsep=2pt,topsep=4pt,parsep=0pt}
\newcommand{\startpart}[1]{%
  \clearpage
  \setcounter{section}{0}\setcounter{subsection}{0}\setcounter{equation}{0}%
  \setcounter{figure}{0}\setcounter{table}{0}\setcounter{algorithm}{0}%
  \setcounter{theorem}{0}\setcounter{corollary}{0}\setcounter{lemma}{0}\setcounter{example}{0}\setcounter{definition}{0}
  \ifzh
    \renewcommand{\tablename}{表}\renewcommand{\figurename}{图}\zhkeywords
    \linespread{1.27}\normalsize\setlength{\parindent}{2em}
    \pdfbookmark[0]{中文全文}{zhstart}
  \else
    \linespread{1.09}\normalsize\setlength{\parindent}{1.4em}
    \pdfbookmark[0]{English text}{enstart}
  \fi
  \setlength{\abovedisplayskip}{7pt plus 2pt minus 2pt}
  \setlength{\belowdisplayskip}{7pt plus 2pt minus 2pt}
  \setlength{\abovedisplayshortskip}{4pt plus 2pt}
  \setlength{\belowdisplayshortskip}{5pt plus 2pt}
  \raggedbottom\clubpenalty=10000\widowpenalty=10000\displaywidowpenalty=10000
  \setlength{\intextsep}{11pt plus 2pt minus 2pt}
  \setlength{\textfloatsep}{12pt plus 2pt minus 2pt}
  }
\bothtrue\hypersetup{pdfsubject={English text followed by the Chinese original}}
\begin{document}
\zhfalse\startpart{en}
\heading{Support-sensitive $X+Y$ sorting using only\\[2pt] comparisons of pair sums}
{Lidong Wang\qquad Lingfei Ren\qquad Yonghao Li\textsuperscript{*}}
{School of Computing and Artificial Intelligence\\Southwestern University of Finance and Economics, Chengdu 611130, China}
{\textsuperscript{*}Corresponding author}
\begin{summarytext}
Given two nondecreasing arrays of $n$ real numbers each, let $S$ be the number of distinct values among their $n^2$ pair sums. We give a Las Vegas algorithm that lists all original index pairs in order of their sums, breaking ties lexicographically. Its only queries compare two original pair sums. The algorithm takes $O(n^2+S\log n)$ expected time and $O(n^2)$ space. For any fixed $c>0$, interleaving a constant number of independent copies gives the same time bound with probability at least $1-n^{-c}$. This matches the cost of writing the output when $S=O(n^2/\log n)$. We sort the cells in randomly chosen rows and columns of the sum matrix and retain a forest of at most $2n$ equalities. We draw one further batch of $O(n)$ equal-sum pairs, group cells by finite-field kernel fingerprints, and verify the sums in each group. A weighted count of exceptional equalities and a rank bound from the forest show that the final sort has at most $S+O(n^{7/4})$ representatives in expectation. A separate deterministic algorithm merges adjacent blocks of rows in $\Theta(n^2)$ worst-case time when $S=O(n)$. This guarantee extends to arrays with $O(n/\log n)$ unknown outliers each if the remaining entries yield only $O(n)$ distinct sums. On a two-scale instance with 65,536 pairs, adding the forest to the same samples reduced the median number of representatives from 65,101 to 11,918. Reference code is available at \repo.
\end{summarytext}
\kwline{$X+Y$ sorting, small sumsets, pair-sum comparisons, balanced merging, finite-field kernel fingerprints, Las Vegas algorithms}

\section{Introduction}
Given two nondecreasing arrays $X$ and $Y$ of length $n$, form the matrix with entries $X_i+Y_j$. We want all $N=n^2$ index pairs in order of increasing sum, with ties broken by row and then by column. Merging the $n$ sorted rows with a heap takes $O(N\log n)$ time. If we knew in advance which entries were equal, we could sort just one representative per distinct sum and expand each class in index order. The challenge is to find enough equalities before sorting.

\begin{figure}[!htb]\centering
\includegraphics[trim={0bp 2bp 30.4bp 2bp},clip,width=75.75mm]{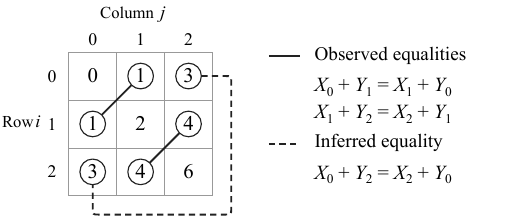}
\caption{A new equality inferred from two known equalities.}
\label{en-fig:equalities}
\end{figure}

Consider $X=Y=(0,1,3)$. The solid lines in Figure~\ref{en-fig:equalities} give $X_0+Y_1=X_1+Y_0$ and $X_1+Y_2=X_2+Y_1$. Adding the equations cancels $X_1$ and $Y_1$, leaving $X_0+Y_2=X_2+Y_0$. Thus two equalities in the middle row and column determine a tie between the opposite corners outside them.

\FloatBarrier

\Needspace{9\baselineskip}
\subsection{Related work}
Fredman~\cite{r1} bounded the number of possible orders of the sums and showed that $O(N)$ comparisons suffice. Lambert~\cite{r2} gave an explicit algorithm attaining this comparison bound. Steiger and Streinu~\cite{r3} attained the same bound by divide and conquer in $O(N\log n)$ total time. Allowing comparisons between two differences of pair sums, Kane, Lovett, and Moran~\cite{r6} reduced the decision-tree depth to $O(n\log^2 n)$. Total time also accounts for choosing queries, accessing memory, and writing the output.

Two recent works give $o(N\log n)$ total time on general inputs under different assumptions. On a real RAM with exact field operations, Turkcan~\cite{turkcan} uses the errors in previous rank predictions to guide subsequent searches and obtains a deterministic worst-case bound of $O(N\log n/\sqrt{\log\log n})$. Zamir~\cite{zamir} allows each side of a comparison to be a sum of a constant number of input entries, with repetitions. His Las Vegas algorithm takes $O(N\log\log n)$ time both in expectation and with high probability on a randomized word RAM. Section~7 of that work asks whether one can obtain $o(N\log n)$ time using only comparisons between elements of $X+Y$.

The distinction already matters for $X=(0,1)$ and $Y=(0,b)$ with $b>1$. The pair sums are always ordered as $0<1<b<1+b$. The first two gaps, $1$ and $b-1$, occur in opposite orders for $b=3/2$ and $b=3$. Even the complete order of the original pair sums cannot distinguish these two gap orders.

Another line of work computes the sumset itself. With real multiplication and division, Fischer~\cite{r7} computes the $S$ distinct sums in $\widetilde O(S)$ expected time. After sorting those values, one can match each row against the list with two pointers and bucket the original pairs by rank in $O(N+nS)$ additional time. The total expected time is $O(N)$ if $S=O(n)$. Deep and Koutris~\cite{deepKoutris25} study ranked enumeration, where a central measure is the delay between consecutive outputs of $X\times Y$ in sum order.

The same matrix also arises in convolution and 3SUM. Bremner et al.~\cite{r8} relate antidiagonal minima and medians to min-plus and median-plus convolution. Chan and Lewenstein~\cite{r9} give a truly subquadratic min-plus convolution algorithm for nondecreasing integer sequences in $[0,O(n)]$. Chan~\cite{r10} improves the deterministic time bound for real 3SUM. Fischer, Jin, and Xu~\cite{fischerJinXu25} exploit the doubling constant $|A+A|/|A|$ of an integer set to count 3SUM solutions involving each element. Dinur and Golovnev~\cite{dinurGolovnev26} study time--space tradeoffs for 3SUM indexing.

In preprocessed 3SUM, Fischer and Schmidt~\cite{fs} encode the input coordinates by a vector in the kernel of an equality matrix over a finite field. They first sort all pair sums and record $O(n^2)$ equations between consecutive equal entries. With high probability a uniform kernel vector preserves the entire equality pattern. Their solver samples a spanning subset of an explicit list of constraints. In our setting, building this list by sorting would already incur the cost we seek to avoid.

\subsection{Approach and main results}
For sorting, several groups may represent the same sum. It suffices that each group be internally homogeneous, since we can combine its representative with others of equal value in the final sort. Table~\ref{en-tab:1} compares time bounds. Both of our algorithms access real numbers only by comparing original pair sums.

The deterministic algorithm merges adjacent row blocks along a balanced tree. It concatenates index lists on ties and emits the lists at the root. This takes $\Theta(N)$ worst-case time if $S=O(n)$ (Theorem~\ref{en-thm:row}). The same guarantee holds with $O(n/\log n)$ unknown outliers per array if the remaining submatrix has only $O(n)$ distinct sums (Corollary~\ref{en-cor:outlier}).

Our randomized algorithm infers equalities throughout the matrix from a sample of rows and columns. Our earlier approach~\cite{original} repeatedly samples equal-sum pairs among the surviving representatives, for $O(N\log\log n+S\log n)$ expected time. A constant-factor reduction per round takes on the order of $\log\log n$ rounds to bring $N$ items down to $O(N/\log n)$, each requiring fresh searches and a new linear system. Here we sort the union of selected rows and columns and retain a forest of equations. One additional batch of $O(n)$ equal-sum pairs then brings the expected number of representatives down to at most $S+O(n^{7/4})$.

\begin{table}[!htb]\centering
\cnentablecaption{不同实数操作下的全输出排序时间界}{Time bounds for full-output sorting under different operations on real inputs}
\label{en-tab:1}\papertabletype\setlength{\tabcolsep}{3pt}
\begin{tabular*}{\paperdisplaywidth}{@{\hspace{4pt}\extracolsep{\fill}}llll@{\hspace{4pt}}}\toprule
Method & Operations on input values & Time guarantee & Upper bound\\\midrule
Heap merge & Pair-sum comparisons & Worst case & $O(N\log n)$\\
Steiger and Streinu\upcite{r3} & Pair-sum comparisons & Worst case & $O(N\log n)$\\
Turkcan\upcite{turkcan} & Field operations, comparisons & Worst case & $O(N\log n/\sqrt{\log\log n})$\\
Zamir\upcite{zamir} & Sums of $O(1)$ entries & Expected, w.h.p. & $O(N\log\log n)$\\
Balanced row merge & Pair-sum comparisons & Worst case & $O(N[1+\log_2(1+S/n)])$\\
Forest and fingerprints & Pair-sum comparisons & Expected, w.h.p. & $O(N+S\log n)$\\
\bottomrule\end{tabular*}
\papertabnote{For the forest algorithm, the high-probability bound with arbitrary fixed exponent uses a constant number of independent copies. $N=n^2$ and $S=|X+Y|$.}
\end{table}

The key distinction is between counting equations and counting redundant entries. A sum of multiplicity $m$ gives $\binom m2$ nontrivial equalities but only $m-1$ redundant entries. We weight each equality by its sampling probability and use the components of the forest to bound the rank still to be learned. This gives $O(N+S\log n)$ expected time (Theorem~\ref{en-thm:main}). For each fixed $c>0$, interleaving a constant number of copies gives the same asymptotic bound with probability at least $1-n^{-c}$ (Corollary~\ref{en-cor:tail}). The bound matches the output cost for $S=O(N/\log n)$ and is $o(N\log n)$ for every family with $S=o(N)$.

For example, with $S=\Theta(n^{3/2})$ the randomized algorithm takes $\Theta(N)$ expected time. Example~1 gives such a family on which balanced row merging takes $\Theta(N\log n)$ in either orientation. When $S=\Theta(N)$ our upper bound is still $O(N\log n)$.

Section~2 specifies the model. Sections~3 and 4 give the algorithms and their analyses. Section~5 reports experiments, Section~6 discusses general inputs and derandomization, and Section~7 concludes.
\FloatBarrier

\section{Problem and model}
\subsection{Pair-sum comparisons and indexed output}
\begin{definition}[Full-output $X+Y$ sorting]
For two nondecreasing real arrays $X,Y$ of length $n$, list all $N=n^2$ pairs $(i,j)$, $0\le i,j<n$, in lexicographic order of $(X_i+Y_j,i,j)$.
\end{definition}
Write $S=|\{X_i+Y_j:0\le i,j<n\}|$. We call $(i,j)$ a cell and $X_i+Y_j$ its sum. The algorithm knows $n$. Its only access to the real inputs is a unit-cost Boolean query $\mathrm{Less}(i,j,k,\ell)$ asking whether
\begin{equation}\label{en-eq:test}
                         X_i+Y_j<X_k+Y_\ell.
\end{equation}
Two negative answers in opposite directions certify equality. Fixing $j=\ell=0$ compares $X_i$ and $X_k$, and fixing the row similarly compares entries of $Y$. Every input comparison, equality test, and sort by value below uses this interface.

Translating all entries of $X$ by a common constant preserves every answer but translates every sum. We therefore report sums by their index pairs. If numerical triples are needed, one addition per output suffices after the order is known, at a further cost of $\Theta(N)$.

The empty case returns an empty list, and a singleton returns $(0,0)$. Assume $n\ge2$. In asymptotic bounds $\log x=\max\{1,\log_2 x\}$. We fix the input and take all expectations over the algorithm's own independent fair bits.

\subsection{Integer operations}
Relative to the simplified real RAM of Gr{\o}nlund and Pettie~\cite{r11}, we further restrict access to real inputs to the test in~\eqref{en-eq:test}. Indices, pointers, and field elements use a word RAM with $\Theta(\log n)$-bit words wide enough to address the arrays. Memory access, addition, subtraction, shifts, bitwise operations, and comparisons have unit cost. The program is uniform. All preprocessing, memory accesses, random bits, and output writes count toward total time.

For integer multiplication and division take the radix
\[
             \beta=2^{\max(1,\lfloor\log_2(n+2)/8\rfloor)}.
\]
Build one-digit products by repeated addition. For each positive one-digit divisor, scan the two-digit dividends in increasing order while maintaining quotient and remainder. The product, normalization-shift, and quotient tables together take $O(\beta^3)=o(N)$ time and space and are shared across subroutines.

Normalize the divisor so its leading digit is at least $\beta/2$. Look up the quotient of the two leading digits of the partial dividend by the leading digit of the divisor and cap it at $\beta-1$. For this even radix, Knuth's estimate~\cite[Section~4.3.1, Theorem~B]{r12} requires at most two downward corrections per quotient digit. All integers used by the algorithm are polynomially bounded and have a constant number of digits. Multiplication and division with remainder thus take a constant number of word operations. Inversion modulo a prime $p=\Theta(n^2)$ takes $O(\log p)$ steps by the extended Euclidean algorithm. A constant number of stable distribution passes with radix $2^{\lceil\log_2 n\rceil}$ sorts polynomially bounded integer keys.

\subsection{Uniform sampling from fair bits}
We charge one unit for each independent fair bit. Sampling a cell, a member of an equality class, or a field element reduces to the following elementary procedure.

\begin{lemma}[Uniform integer sampling]
For $M\ge1$ stored in a constant number of words, a uniform element of $\{0,\ldots,M-1\}$ can be drawn in $O(\log M)$ expected bit and word operations and $O(1)$ space.
\end{lemma}
\begin{paperproof}
Return zero for $M=1$. Otherwise generate an integer from $k=\lceil\log_2 M\rceil$ fresh bits. Accept it if it is below $M$ and repeat otherwise. Every possible output has equal probability in one trial. Since $M/2^k>1/2$, the expected number of trials is less than two. Each trial reuses the same registers.
\end{paperproof}
\FloatBarrier

\section{Deterministic balanced row merging}
\subsection{Merging blocks of rows}
Link the consecutive occurrences of a sum in one row into a list in increasing column order. A record holds the head and tail of a list. To compare records, compare their head cells. When two records tie, linking the left tail to the right head concatenates the lists in constant time.

\begin{paperalgorithm}{DeterministicRowTreeSort}{en-alg:rowmerge}
\noindent\textbf{Input} Length $n$ and the oracle in~\eqref{en-eq:test}. \quad\textbf{Output} All pairs ordered by $(X_i+Y_j,i,j)$.\par\nopagebreak
\begin{algorithmic}[1]\paperlinenumbers
\FOR{$i=0,\ldots,n-1$}
 \STATE Scan row $i$ left to right. Store one $(\mathrm{head},\mathrm{tail})$ record per equal-sum run.
\ENDFOR
\STATE Use the lists of records as leaves.
\WHILE{more than one block remains}
 \FOR{each disjoint pair of adjacent blocks, from left to right}
   \WHILE{both lists have unread records}
     \IF{the head sums are equal}
       \STATE Link the left tail to the right head, append $(\mathrm{head}_L,\mathrm{tail}_R)$ to the parent, and advance both lists.
     \ELSE
       \STATE Append the smaller head record and advance its list.
     \ENDIF
   \ENDWHILE
   \STATE Append the remaining records to the parent.
 \ENDFOR
 \STATE Pass any unpaired block through unchanged. Release merged child arrays, retaining the index lists.
\ENDWHILE
\FOR{each record at the root in order of increasing sum}
 \STATE Emit the pairs on its index list.
\ENDFOR
\end{algorithmic}
\end{paperalgorithm}
\FloatBarrier

\subsection{Bounds by row incidence and by support}
\begin{theorem}[Balanced row merging]\label{en-thm:row}
Let $r_v$ be the number of rows in which the sum $v$ occurs. Algorithm~1 solves full-output sorting in $O(N)$ space. Its worst-case time satisfies both bounds
\[
      O\left(N+\sum_v r_v\log(n/r_v)\right)
      \qquad\text{and}\qquad
      O\bigl(N[1+\log_2(1+S/n)]\bigr).
\]
For $S=O(n)$ the worst-case time is $\Theta(N)$, and for $S=n^{1+o(1)}$ it is $o(N\log n)$.
\end{theorem}
\begin{paperproof}
Each leaf has one record per sum and lists tied pairs in column order. All rows of a left child precede all rows of its right sibling. Concatenating in that order preserves lexicographic tie order, so the records at the root give exactly the required output.

Building the leaves and writing the result each visit $N$ index nodes. A parent array needs at most the sum of the two child lengths in capacity. Unused storage need not be cleared, and carrying a block costs one pointer transfer. Each level costs at most a constant times the number of blocks plus the records read. Releasing child arrays after each level gives $O(N)$ space including the lists.

At level $\ell$ above the leaves, starting at $\ell=0$, there are $b_\ell=\lceil n/2^\ell\rceil$ nonempty blocks. Sum $v$ occupies at most $\min(r_v,b_\ell)$ records. Put $j_v=\lceil\log_2(n/r_v)\rceil$. Using $r_v$ through level $j_v$ and $b_\ell\le 2n/2^\ell$ thereafter gives
\[
 \sum_{\ell=0}^{\lceil\log_2 n\rceil}\min(r_v,b_\ell)
 \le (j_v+1)r_v+2n\sum_{\ell>j_v}2^{-\ell}
 \le (j_v+3)r_v.
\]
There are $O(n)$ blocks in total. Summing over $v$ and including the two traversals gives the first bound.

Alternatively, each block has at most one record per sum, so a level has at most $\min(N,b_\ell S)$ records. Put $\ell_0=\lceil\log_2(1+S/n)\rceil$. The levels up to $\ell_0$ contribute at most $(\ell_0+1)N$ records. The remainder contribute at most
\[
   \sum_{\ell=\ell_0+1}^{\lceil\log_2 n\rceil} b_\ell S
   \le 2nS\sum_{\ell>\ell_0} 2^{-\ell}=2nS\,2^{-\ell_0}<2N.
\]
This gives the second bound. Writing all pairs requires $\Omega(N)$ time.
\end{paperproof}

\Needspace{9\baselineskip}
\subsection{Unknown outliers}
A few outliers can greatly increase the number of distinct sums. We can charge the cells they affect separately.

\begin{corollary}[Outliers]\label{en-cor:outlier}
Delete at most $k$ coordinates per array and let $S_0$ count the distinct sums remaining. For every such choice Algorithm~1 on the full input takes
\[
               O\bigl(N[1+\log_2(1+S_0/n)]+kn\log n\bigr)
\]
time. It need not know $k$ or the positions. If some choice has $S_0=O(n)$ and $k=O(n/\log n)$, the worst-case time is $\Theta(N)$.
\end{corollary}
\begin{paperproof}
A record whose list meets the retained submatrix has one of its $S_0$ sums. At level $\ell$ there are at most $\min(N,b_\ell S_0)$ such records. Summing as in Theorem~1 gives the first term. Every other list contains only cells from deleted rows or columns. There are at most $2kn$ such cells in total and the lists at one level are disjoint. They add at most $2kn$ records per level over $O(\log n)$ levels.
\end{paperproof}
\FloatBarrier

\section{Reducing the final sort using selected rows and columns}
How soon two tied cells meet in a balanced tree depends on their positions. We first illustrate the effect of transposition, then construct an input on which neither orientation helps.

\begin{example}[The cost of choosing an axis]
Let $n=4^k$ for an integer $k\ge1$, $g=\sqrt n$, $X_i=i$, and $Y_j=gj$. The sums form an interval of $n+g(n-1)$ integers. With $X$ indexing the rows, any $g$ consecutive row indices have distinct residues modulo $g$. Thus the first $\log_2 g$ merge levels each read all $N$ records. With $Y$ indexing the rows, a block of $b$ consecutive rows has an interval of $n+g(b-1)$ sums. Summing the per-level bound $N/b+ng$ over $b=1,2,4,\ldots,n$ gives $O(N+ng\log n)=O(N)$. Bucketing by sum rank in original row-major order restores the required tie order in linear time.

Now put both kinds of coordinates on both axes. Take $m=4^k$, $n=2m$, $g=\sqrt m$, and $\tau=4m^2$. Let $X=Y$ be the increasing enumeration of
\[
              \{0,\ldots,m-1\}\cup\{\tau+gj:0\le j<m\}.
\]
The two within-part sumsets each have size $2m-1$. The cross sums form an interval of $m+g(m-1)$ integers. All three sets are disjoint, so $S=5m-2+g(m-1)=\Theta(n^{3/2})$. In the first $m$ rows, any block of at most $g$ consecutive rows has distinct residues modulo $g$. Its entries in the last $m$ columns are therefore all distinct. The first $\log_2 g$ levels each process at least $m^2=N/4$ records. Since $X=Y$, Algorithm~1 takes $\Omega(N\log n)$ time in either orientation.
\end{example}

On this family many ties are invisible within the lower levels of the tree. Sorting a few rows and columns together can reveal ties between distant cells. Turkcan~\cite{turkcan} also sorts selected rows and columns, to locate block centers. We use equalities between adjacent entries of the sorted list.

\subsection{From repeated sampling to a single batch}
Let $R$ be the number of representatives entering the final sort. At least $S$ are necessary. Even a comparison sort spends only $O(N)$ expected additional time on the excess if $\E(R-S)=O(N/\log n)$. This is the target for sampling.

One could simply sample equal-sum pairs and write each equality as a linear relation on four coordinates. At most $2n$ constraints can be independent. But $O(n)$ draws may keep returning the same common relations. Using the column count alone to bound the probability that a fresh equation escapes the sample span gives only a constant bound.

We first choose equations from a partial grid so that most other equations add far less than the full column dimension to their rank. A single batch then suffices to learn much of this residual space. We measure the equations left out by their probability under the sampling rule. Section~\ref{en-sec:rank} bounds the rank increment, and Section~\ref{en-sec:weight} bounds the total weight of exceptional equations.

\subsection{Cell vectors and the forest of equalities}\label{en-sec:partial}
Collapse each run of identical entries on each axis, retaining maps $\xi,\eta$ from original positions to the corresponding labels. The row labels $U$ and column labels $V$ are disjoint even when values on opposite axes coincide. Write
\[
 a=|U|,\quad b=|V|,\quad d=a+b\le2n,\quad
 \G=U\times V,\quad P=ab\le N.
\]
Number the cells in row-major order. Retain an original position for each label so that we can compare cells by~\eqref{en-eq:test}. Denote the sum of cell $z$ by $s(z)$, the set of cells of sum $s$ by $C_s$, and its size by $m_s$. Each row and column is now strictly increasing. Thus $C_s$ is a matching between $U$ and $V$.

Index columns of our linear systems by $U$ followed by $V$. With $\mathbf e_i$ the unit row for label $i$, define the \emph{cell vector} of $z=(i,j)$ as
\[
                         \vz=\mathbf e_i+\mathbf e_j\in\mathbb Z^d.
\]
If $x$ is the column of real coordinates, $\vz x=s(z)$. A tie between $z$ and $w$ gives $(\vz-\vw)x=0$. For $z\ne w$ the difference row has four nonzeros, two $+1$ and two $-1$. We store it with the lower-numbered cell first.

\proofguide{Selecting rows and columns.} Set $T=2^{\lceil(\log_2 n)/4\rceil}$. Mark each label independently with probability $1/T$ and write $F$ for the marked set. In each row, list the whole row if marked and only the marked columns otherwise. This lists in row-major order precisely the cells $\G_F$ with at least one marked endpoint. Each cell is listed with probability $2/T-1/T^2$, so
\begin{equation}\label{en-eq:partial}
                     \E|\G_F|=P(2/T-1/T^2).
\end{equation}
Stably sort the listed cells by sum.

\proofguide{Selecting equations.} Use the unmarked labels and one extra vertex $\star$. Assign a listed cell $z$ to $g(z)$, its unmarked endpoint if there is one, and to $\star$ if both endpoints are marked. Within each equal-sum run, let $w$ be the first cell. For every other cell $z$ in the run, if $g(w)$ and $g(z)$ are in different components, join them and append the full row $\vw-\vz$ to a matrix $B$.

Each edge reduces the component count by one, so this forest has at most $d$ edges. All the vertices of a run end up connected. For instance, mark $X_1$ and $Y_1$ in Figure~\ref{en-fig:equalities}. The two cells of sum 1 join $X_0$ to $Y_0$, and those of sum 4 join $X_2$ to $Y_2$. In variables $x_i,y_j$ for the respective axes, the retained equations are
\[
             x_0+y_1=x_1+y_0,\qquad x_1+y_2=x_2+y_1.
\]
Their sum gives $x_0+y_2=x_2+y_0$. Thus the two cells on the dashed line must receive identical fingerprints, even though neither took part in the initial sort.

\subsection{Sampling equal-sum cells and grouping by fingerprints}\label{en-sec:batch}
Draw $z$ uniformly from all of $\G$, then $w$ uniformly from $C_{s(z)}$, allowing $w=z$. Repeat independently $d$ times, independently also of the marks. These $d$ draws form one batch. Append their difference rows to $B$, dropping zero and duplicate rows to obtain $A$ with at most $2d$ rows.

To find $C_{s(z)}$, scan from the upper right corner. If the current sum is too small, the remaining entries in its row are also too small, so move down. If it is too large, move left. On a match, record the cell and move both down and left, since neither axis can contain a second match in the same row or column. Each scan visits at most $d$ cells. Sorting the sampled targets by sum lets repeated targets share a scan while keeping the partner draws independent.

For a prime $p$, take a column $f$ over $\Fp$ satisfying $Af=0$. One fingerprint component of $z=(i,j)$ is
\[
                           \vz f=(f_i+f_j)\bmod p.
\]
If $\vz-\vw$ lies in the row space of $A$ over this field, $z,w$ agree in this component. One kernel vector thus makes use of all linear combinations of the sampled equations simultaneously.

Compare every cell of each fingerprint group to its first cell. If all groups pass, retain one representative per group. Otherwise draw a fresh prime and kernel vector and refine the groups with the new component. All components use the same matrix $A$. We stop after at most eight.

\begin{paperalgorithm}{ForestKernelSort}{en-alg:fingerprint}
\noindent\textbf{Input} Length $n$ and the oracle in~\eqref{en-eq:test}. \quad\textbf{Output} All pairs ordered by $(X_i+Y_j,i,j)$.\par\nopagebreak
\begin{algorithmic}[1]\paperlinenumbers
\STATE Deduplicate both axes, retaining $\xi,\eta$. Set $d=|U|+|V|$ and $T=2^{\lceil(\log_2 n)/4\rceil}$.
\STATE Mark each label independently with probability $1/T$. Stably sort $\G_F$ by sum. Initialize the forest and $B$ with no edges or rows.
\FOR{each noninitial cell $z$ in each equal-sum run with first cell $w$}
 \IF{$g(z)$ and $g(w)$ are in different components}
  \STATE Join the components and append $\vw-\vz$ to $B$.
 \ENDIF
\ENDFOR
\STATE Set $A\gets B$.
\FOR{$k=1,\ldots,d$}
 \STATE Draw $z$ uniformly from $\G$. Find its class by staircase search. Draw $w$ uniformly in that class and append the difference row in increasing cell order to $A$.
\ENDFOR
\STATE Remove zero and duplicate rows. Give each cell an empty fingerprint and make it its own representative.
\STATE Put $H=2^{\max\{7,\,2(1+\lfloor\log_2 n\rfloor)\}}$.
\FOR{$h=1,\ldots,8$}
 \STATE Draw $p$ uniformly from primes in $[H,2H)$, independently with replacement. Run Algorithm~\ref{en-alg:kernel} for $f\in\ker_{\Fp} A$.
 \STATE Append $\vz f\bmod p$ to each fingerprint. Stably radix-sort by this component.
 \STATE Group consecutive equal prefixes of length $h$. Compare every member's sum to the first in its group.
 \IF{every group passes}
  \STATE Represent each group by its smallest cell number and exit the loop.
 \ENDIF
\ENDFOR
\STATE Sort representatives by sum and assign consecutive ranks, giving ties the same rank.
\FOR{each original pair $(i,j)$ in row-major order}
 \STATE Append $(i,j)$ to the bucket for the rank of the representative of $(\xi[i],\eta[j])$.
\ENDFOR
\STATE Emit the buckets in rank order.
\end{algorithmic}
\end{paperalgorithm}

If all eight checks fail, Algorithm~\ref{en-alg:fingerprint} retains all $P$ cells. Even when a prefix passes, one sum may occupy several groups. To estimate their number we first bound the probability that a fresh difference row falls outside the row space of $A$.
\FloatBarrier

\subsection{The rank added to the forest}\label{en-sec:rank}
Fix $F$ and a prime $p$. To see what a forest edge buys us, temporarily set the marked variables to zero. A listed cell then reduces to its unmarked coordinate or to zero. A four-term equation on an edge identifies two coordinates or sets one coordinate to zero.

Following the use of components to bound dimension after projection by Dvir, Saraf, and Wigderson~\cite{dsw}, take the subspace
\[
 W=\rowsp_{\Fp}(B)+\operatorname{span}_{\Fp}\{\mathbf e_i:i\in F\}.
\]
Write a bar for images in $\Fp^d/W$, and put $\overline{\mathbf e}_\star=0$. For every listed cell, $\overline{\mathbf v}_z=\overline{\mathbf e}_{g(z)}$. Endpoints of every forest edge have the same image, hence so do all vertices of each component. Place the marked labels in the component $D_\star$ of $\star$. We use the marked unit rows only in this quotient. The matrix $B$ stores the four-term equations.

\begin{figure}[!htb]
\centering
\begin{tikzpicture}[x=1cm,y=1cm,font=\small,
  vert/.style={circle,draw=teal,fill=teal!6,minimum size=6.3mm,inner sep=0pt},
  edge/.style={draw=teal,line width=.9pt},lab/.style={fill=white,inner sep=1.1pt,font=\footnotesize}]
\begin{scope}[x=.70cm,y=.66cm]
 \fill[teal!12] (0,3) rectangle (5,5);
 \fill[teal!12] (0,0) rectangle (1,3);
 \fill[teal!23] (0,3) rectangle (1,5);
 \draw[gridline,thin,step=1] (0,0) grid (5,5);
 \foreach \i/\a in {0/0,1/1,2/3,3/4,4/7}{
   \node at (-.48,4.5-\i) {$X_{\i}$};
   \node at (.5+\i,5.48) {$Y_{\i}$};
   \foreach \j/\b in {0/0,1/1,2/3,3/4,4/7}{
    \pgfmathtruncatemacro{\val}{\a+\b}
    \node at (.5+\j,4.5-\i) {$\val$};
   }
 }
 \foreach \i/\j in {2/4,4/2}{\draw[orange,line width=1pt,rounded corners=2pt] (\j+.06,4-\i+.06) rectangle (\j+.94,5-\i-.06);}
 \draw[teal,line width=1pt] (0,0)--(1,0)--(1,3)--(5,3)--(5,5)--(0,5)--cycle;
\end{scope}
\draw[gridline] (4.06,-.05)--(4.06,3.7);
\draw[gridline] (9.1,-.05)--(9.1,3.7);
\foreach \a/\b in {4.85/8.27}{
  \draw[edge] (\a,3.22)--node[lab]{1}(\b,3.22);
  \node[vert] at (\a,3.22) {$\star$};
  \node[vert] at (\b,3.22) {$Y_1$};
  \draw[edge] (\a,1.80)--node[lab]{3}(6.02,1.80)--node[lab]{4}(7.13,1.80)--node[lab]{4}(\b,1.80);
  \node[vert] at (\a,1.80) {$X_2$};
  \node[vert] at (6.02,1.80) {$Y_2$};
  \node[vert] at (7.13,1.80) {$Y_3$};
  \node[vert] at (\b,1.80) {$X_3$};
  \draw[edge] (\a,.38)--node[lab]{7}(\b,.38);
  \node[vert] at (\a,.38) {$X_4$};
  \node[vert] at (\b,.38) {$Y_4$};
}
\node[align=center] at (11.60,3.21) {$\overline{\mathbf e}_{Y_1}=0$};
\node at (11.60,2.43) {$\overline{\mathbf e}_{X_2}=\overline{\mathbf e}_{Y_2}=u$};
\node at (11.60,1.78) {$\overline{\mathbf e}_{X_4}=\overline{\mathbf e}_{Y_4}=v$};
\draw[orange!65] (9.70,1.30)--(13.48,1.30);
\node[black] at (11.60,.84) {$\overline{\mathbf v}_{(2,4)}=u+v$};
\node[black] at (11.60,.27) {$\overline{\mathbf v}_{(4,2)}=v+u$};
\node at (1.61,-.59) {\lang{(a) Marked rows and column}{(a) 标记的行与列}};
\node at (6.55,-.59) {\lang{(b) Forest edges by sum}{(b) 森林及各边对应的和值}};
\node at (11.60,-.59) {\lang{(c) Cancellation in the quotient}{(c) 商空间中的抵消}};
\end{tikzpicture}
\cnenfigcaption{由标记行列构造森林. 两个方框内的格均未参加初次排序.}{Building the forest. Neither outlined cell belongs to the initial sort.}
\label{en-fig:forest}
\end{figure}

In Figure~\ref{en-fig:forest}, take $X=Y=(0,1,3,4,7)$ and mark $X_0,X_1,Y_0$. Of the four cells of sum 4, the initial sort includes $(0,3),(1,2),(3,0)$ and omits $(2,1)$. The three listed cells have unmarked endpoints $Y_3,Y_2,X_3$. This run adds two edges from $Y_3$. The sum 3 also links $X_2$ to $Y_2$. Let $u$ be the common image of the unit rows in this component, and $v$ that of the component containing $X_4,Y_4$. The outlined cells have difference $(u+v)-(v+u)=0$ in the quotient.

Consider any nontrivial equality $s(z)=s(w)$. A component appearing once on each side cancels in the difference row. Call a component small if it is distinct from $D_\star$ and has fewer than $T$ labels. We distinguish two types of exceptional equalities.
\begin{enumerate}
 \item Some label $v$ outside $D_\star$ is connected to neither of the two labels on the other side of the equation. We call this particular $v$ a witness.
 \item A small component contains at least three of the four labels.
\end{enumerate}
An equality may have both types. All remaining equalities, including the zero difference, are ordinary. Let $\delta(F)$ be the probability that one draw as in Section~\ref{en-sec:batch} gives an exceptional equality.

\begin{lemma}[Rank increment and sampling]\label{en-lem:rank}
Over any prime field, adding all ordinary rows to $B$ increases its rank by at most $r(F)=|F|+\lfloor d/T\rfloor$. If $c$ is one fresh difference row drawn independently by the same rule after the $d$ training draws, then
\begin{equation}\label{en-eq:coverage}
   \Pr[c\notin\rowsp_{\Fp}(A)\mid F,p]\le\delta(F)+\frac{r(F)}{d+1}.
\end{equation}
\end{lemma}
\begin{paperproof}
Zero rows do not change rank. In any other ordinary row a small component that occurs must occur once on each side. Occurrences on just one side would give type 1, and three or more would give type 2. Thus small components cancel in the quotient, and $D_\star$ contributes zero. At most $\lfloor d/T\rfloor$ components remain, each contributing at most one dimension. Lifting back the marked unit rows costs at most $|F|$ more dimensions.

Stack the $d+1$ draws in their original positions below $B$. Among ordinary positions, flag those whose deletion lowers the rank of the entire stack. Their rows are independent modulo the row space of $B$, since a dependence would express one row in terms of $B$ and the others. At most $r(F)$ positions are flagged. Conditional on $F,p$, exchangeability~\cite{r13} gives probability at most $r(F)/(d+1)$ that the last position is flagged. Adding the probability that it is exceptional gives~\eqref{en-eq:coverage}. The probability averages over the training draws as well as the fresh draw.
\end{paperproof}

Using just the number of columns to bound the rank increment would give $d/(d+1)$ for the second term of~\eqref{en-eq:coverage}. With the forest, $\E|F|=d/T$ makes its expectation less than $2/T$. To bound the first term, we exploit the fact that a sum of larger multiplicity gives more equations but a smaller probability for each specific one.

\subsection{Counting exceptional equalities with weights}\label{en-sec:weight}
For distinct $z,w$ in $C_s$, adding the probabilities of the two orders of selection gives $2/(Pm_s)$. Regard the equality $e$ as unordered and give it weight $w_e=2/m_s\le1$. The total weight in a class is exactly $\binom{m_s}{2}2/m_s=m_s-1$, the number of redundant cells. The exceptional equalities have total weight $P\delta(F)$.

\begin{lemma}[Weight of exceptional equalities]\label{en-lem:weight}
For independent marks of probability $1/T$,
\begin{equation}\label{en-eq:weight}
                   P\,\E_F\delta(F)\le 3dT^3+\frac{dT^2}{4}.
\end{equation}
\end{lemma}
\begin{paperproof}
\proofguide{Type 1.} Fix a possible witness $v$. Orient an equality it witnesses with the cell containing $v$ on the left. Using labels for their coordinate values, write it uniquely as
\[
                           v+\alpha=u+\beta,
\]
where $u$ is on the same axis as $v$ and $\alpha,\beta$ are on the other axis. Put $D_e=\{\alpha,u,\beta\}$. Marking all three in addition to $F$ would connect $v$ to $\star$, since the left cell would map to $v$ and the right one to $\star$. Map $(F,e)$ to $G=F\cup D_e$. For fixed $v,G$ call $e$ a candidate if it has a preimage witnessed by $v$.

\proofguide{Crossing property.} For candidates $e_i,e_j$ with $\alpha_i\ne\alpha_j$,
\begin{equation}\label{en-eq:cross}
                \alpha_i=\beta_j\quad\text{or}\quad\alpha_j=\beta_i.
\end{equation}
Suppose both identities fail. The sets $D_{e_i},D_{e_j}$ can then intersect only at a shared $u$ or a shared $\beta$. Sharing both would force $\alpha_i=\alpha_j$. Take a preimage $F_i$ for $e_i$. Since $D_{e_j}\subseteq G=F_i\cup D_{e_i}$, every label of $D_{e_j}\setminus D_{e_i}$ belongs to $F_i$. If all of $D_{e_j}$ is marked, the equality $e_j$ connects $v$ to $\star$. Otherwise the only unmarked label in $D_{e_j}$ is the shared $u_i$ or $\beta_i$. In this case $e_j$ connects $v$ to that label. In either case $v$ cannot witness $e_i$ under $F_i$, proving~\eqref{en-eq:cross}.

\proofguide{Weight for fixed $v,G$.} Group the candidates by $\alpha$. Since $v+\alpha$ fixes the sum $s$, there are at most $m_s-1$ choices of the other cell. Each group's total weight is at most $2(m_s-1)/m_s<2$. For any two groups, one must have every $\beta$ equal to the other group's $\alpha$. Otherwise choose a counterexample in each group to contradict~\eqref{en-eq:cross}. The group with this property is a singleton, since $v,\alpha,\beta$ determine $u$. Its unique $\beta$ also determines the other group.

Let there be $h$ groups, $t$ of which are singletons. Assign each pair of groups to a singleton satisfying the property above. No singleton can receive two different pairs. Thus $\binom h2\le t\le h$, so $h\le3$ and
\[
                    \sum_e w_e\le2(h-t)+t\le2h-\binom h2\le3.
\]

\proofguide{Probability of preimages.} Let $\mu(F)$ be the probability of marking exactly $F$. Every preimage for given $G,e$ has $F=G\setminus J$ for some $J\subseteq D_e$. Unmarking one label multiplies its probability by $T-1$. Hence
\[
 \sum_{F:\,F\cup D_e=G}\mu(F)
 \le \mu(G)\sum_{J\subseteq D_e}(T-1)^{|J|}=T^3\mu(G).
\]
Multiply by $w_e$, sum over candidates for this $G$, and then over $G$. The expected weight witnessed by a fixed $v$ is at most $3T^3$. Counting once for each actual witness counts every type 1 equality at least once. The resulting upper bound is $3dT^3$.

\Needspace{7\baselineskip}
\proofguide{Type 2.} Let a small component contain $x,y$ labels from the two axes, with $c=x+y\ge3$. Choose two labels from one axis and one from the other. Specifying which of the first two shares a side with the third determines the fourth coordinate. The values on its axis are distinct, so the number of equalities is at most
\[
           2\binom{x}{2}y+2\binom{y}{2}x=xy(c-2)\le cT^2/4.
\]
Each has weight at most one. Summing over small components gives at most $dT^2/4$, completing~\eqref{en-eq:weight}.
\end{paperproof}

\begin{example}[Candidate weight three]\label{en-ex:tight}
Take $X=(-1,0,2)$ and $Y=(0,1,2)$, using values as subscripts in this example. Let $v=X_0$ and let $G$ contain every label except $v$. Consider
\[
 X_0+Y_0=X_{-1}+Y_1,\qquad X_0+Y_1=X_{-1}+Y_2,\qquad X_0+Y_2=X_2+Y_0.
\]
For each equality take $F=G\setminus D_e$. In order these sets are $\{X_2,Y_2\}$, $\{X_2,Y_0\}$, and $\{X_{-1},Y_1\}$. In each resulting forest $v$ is connected neither to $\star$ nor to a label on the right of the corresponding equality. All three are candidates. Each sum occurs twice, so each equation has weight one.
\end{example}

\subsection{Sampling a kernel vector over a finite field}\label{en-sec:kernel}
Every kernel vector preserves the equalities in the row span. To separate different sums we also need control over the distribution of the vector. We construct a projection onto the kernel using Wiedemann's scalar Krylov method~\cite{r14} with diagonal preconditioning on both sides~\cite{r15}. The general sparse solver of Fischer and Schmidt~\cite[Theorem~4.1]{fs} assumes that the field size exceeds the fourth power of the number of equations. Here the system is homogeneous with at most $2d$ four-term rows, and primes of order $n^2$ suffice.

\begin{lemma}[Verified kernel sampling]\label{en-lem:kernel}
Let $A$ have $d$ columns and $r'\le 2d$ nonzero difference rows. Set $H=2^{\max\{7,\,2(1+\lfloor\log_2 n\rfloor)\}}$. Sampling a prime $p$ uniformly from $[H,2H)$ takes $O(n\log n)$ expected time. Given $A,p$, we can return $f\in\Fp^d$ satisfying $Af=0$ in $O(d^2+d\log p)$ expected time. There is an event of probability at least $1-4d/p$ conditional on which $f$ is uniform on $\ker_{\Fp} A$. Excluding the shared integer tables, sampling the prime takes $O(1)$ space and sampling the kernel vector takes $O(d+r')$ space.
\end{lemma}

\begin{paperalgorithm}[A,p]{SparseKernelVector}{en-alg:kernel}
\noindent\textbf{Input} Sparse $r'\times d$ matrix $A$, prime $p$. \quad\textbf{Output} A verified $f\in\ker_{\Fp} A$.\par\nopagebreak
\begin{algorithmic}[1]\paperlinenumbers
\IF{$A$ has no nonzero rows}
  \STATE Return a uniform vector in $\Fp^d$.
\ENDIF
\STATE Draw all diagonal entries of $D_1,D_2$ independently and uniformly. Set $M=D_2A^\top D_1A$ implicitly.
\STATE Draw independent uniform $u,\omega\in\Fp^d$. Set $y=\omega$.
\FOR{$j=0,\ldots,2d-1$}
 \STATE Record $s_j=u^\top y$. If $j+1<2d$, apply the factors in turn to obtain $y\gets My$.
\ENDFOR
\STATE Run Berlekamp--Massey on $s_0,\ldots,s_{2d-1}$ for the shortest order $\ell$ and connection polynomial $C(t)$.
\STATE Set $\widehat m(t)=t^\ell C(1/t)$.
\IF{$\widehat m(0)\ne0$ or the coefficient of $t$ vanishes}
 \STATE Return the zero vector.
\ENDIF
\STATE Draw a fresh uniform $\omega'\in\Fp^d$ and put $\widehat h(t)=\widehat m(t)/t$.
\STATE Compute $f=\widehat h(M)\omega'/\widehat h(0)$ by Horner's rule.
\STATE Return $f$ if $Af=0$ and zero otherwise.
\end{algorithmic}
\end{paperalgorithm}

\begin{paperproof}
\proofguide{Choosing a prime.} Since $H$ is a power of two, a uniform odd candidate in $[H,2H)$ takes $\log_2(H/2)$ fair bits. Trial division up to the square root takes $O(n)$ steps. By the prime number theorem the fraction of odd candidates that are prime is $\Omega(1/\log n)$. Independent rejection sampling takes $O(\log n)$ trials in expectation and returns a uniform prime.

\proofguide{Preserving the kernel.} If $A$ has no nonzero row, its kernel is the entire space and Lemma~1 gives a uniform vector in $O(d\log p)$ expected time. Otherwise put $\rho=\rk_{\Fp}A$. Every row has the form $(\mathbf e_i-\mathbf e_{i'})+(\mathbf e_j-\mathbf e_{j'})$, with $i,i'\in U$ and $j,j'\in V$. The nonzero vector
\[
 w_0=\Bigl(\underbrace{1,\ldots,1}_{a},\ \underbrace{-1,\ldots,-1}_{b}\Bigr)^\top
\]
is orthogonal to each row. The entries $\pm1$ stay nonzero, so $1\le\rho\le d-1$.

Choose diagonal matrices $D_1$ of size $r'$ and $D_2$ of size $d$, with all diagonal entries independent and uniform in $\Fp$, including zero. A product by $M=D_2A^\top D_1A$ takes $O(d+r')$ field operations by applying its factors. By the principal minor expansion and Cauchy--Binet, the coefficient of $t^{d-\rho}$ in $\det(tI-M)$ is, up to sign,
\[
 Q(D_1,D_2)=\sum_{|I|=|J|=\rho}\det(A_{J,I})^2
     \prod_{i\in I}(D_2)_{ii}\prod_{j\in J}(D_1)_{jj}.
\]
At least one rank minor is nonzero and different pairs $(I,J)$ give different monomials. Thus $Q$ is nonzero of degree $2\rho$. Write $\mathcal E_1=\{Q\ne0\}$. Schwartz--Zippel gives $\Pr[\mathcal E_1^c\mid A,p]\le2\rho/p$.

Since $\ker A\subseteq\ker M$, the geometric multiplicity of zero is at least $d-\rho$. On $\mathcal E_1$ its algebraic multiplicity is at most $d-\rho$. Both are therefore $d-\rho$. It follows that $\ker M=\ker A$ and that $t$ divides the minimal polynomial $m_M$ exactly once. Write $m_M(t)=t h(t)$ with $h(0)\ne0$. Since $\rk M=\rho\ge1$, $M$ is nonzero and $\deg m_M\ge2$.

\proofguide{Recovering the minimal polynomial.} Choose independent uniform vectors $u,\omega$ in $\Fp^d$ and generate $s_j=u^\top M^j\omega$ for $0\le j<2d$ by sparse products in $O(d(d+r'))$ steps. Berlekamp--Massey~\cite{r16} takes $O(d^2+d\log p)$ steps and returns the shortest order $\ell\le d$ and coefficients satisfying
\[
                 s_i+\sum_{j=1}^{\ell} c_js_{i-j}=0\qquad(\ell\le i<2d).
\]
For $C(t)=1+\sum_{j=1}^{\ell} c_jt^j$ form $\widehat m(t)=t^\ell C(1/t)$. Reversing at order $\ell$ preserves the factor $t^{\ell-\deg C}$. For example, $1,0,0,\ldots$ has order one and $C=1$, so $\widehat m=t$.

The residual sequence $u^\top M^j\widehat m(M)\omega$ starts with $2d-\ell\ge d$ zeros and satisfies the characteristic recurrence of $M$. Thus it vanishes identically. The remainder on dividing $m_M$ by $\widehat m$ annihilates the same scalar sequence. Making a nonzero remainder monic would give a recurrence of lower order. Hence $\widehat m\mid m_M$.

If the divisor is proper, then $\widehat m\mid m_M/g$ for some irreducible factor $g$. Thus $m_M/g$ annihilates the sequence and in particular $u^\top B_g\omega=0$ for $B_g=(m_M/g)(M)$. For fixed $M,g$ this matrix is nonzero by minimality. The probability that $B_g\omega=0$ is at most $1/p$. Conditional on any nonzero $B_g\omega$, the probability that $u$ is orthogonal to it is $1/p$. A union bound over at most $d$ factors gives
\[
                   \Pr[\widehat m\ne m_M\mid M]\le 2d/p.
\]
Let $\mathcal E_2=\{\widehat m=m_M\}$.

\proofguide{Projection and cost.} When $\widehat m(0)=0$ and the linear coefficient $\gamma_1$ is nonzero, put $\widehat h=\widehat m/t$. Apply $\widehat h(M)/\gamma_1$ to a fresh uniform vector $\omega'$ using at most $d$ sparse products. Check $Af=0$ row by row. Return zero if the polynomial conditions or the final check fail.

On $\mathcal E_1\cap\mathcal E_2$, $\Pi=h(M)/h(0)$ maps into $\ker M$ because $Mh(M)=0$, and acts as the identity on that kernel. All fibers of this projection are cosets of $\ker\Pi$. The two events are independent of the fresh vector, so $\Pi\omega'$ is uniform on $\ker M=\ker A$ conditional on their intersection. The probability of the complement is at most $(2\rho+2d)/p\le4d/p$.

The products and recurrence use $O(d^2)$ field additions and multiplications and $O(d)$ inversions. The random vectors and diagonal entries take $O((d+r')\log p)$ expected steps by Lemma~1. Since $r'\le2d$, the total is $O(d^2+d\log p)$ in expectation. Storing the sparse rows, working vectors, and scalar sequence takes $O(d+r')$ space.
\end{paperproof}

\subsection{How many representatives enter the final sort?}\label{en-sec:bound}
For the analysis, imagine drawing all eight components in advance with independent primes and fresh randomness for each kernel call. A split of an equal-sum class leaves extra representatives. A collision between distinct sums requires further refinement or, at the eighth component, a return to sorting individual cells.

\begin{lemma}[Final sort size]\label{en-lem:reps}
Let $R$ count the representatives entering the last comparison sort of Algorithm~2. For every fixed input,
\begin{equation}\label{en-eq:R}
                 \E R\le S+O(dT^3+P/T)=S+O(n^{7/4}).
\end{equation}
\end{lemma}

\begin{paperproof}
\proofguide{Splits within a sum.} Fix the complete fingerprints. Within $C_s$ let $q_{s,1},q_{s,2},\ldots$ be the fractions in the different fingerprint groups. Select one largest group per class. The number of cells outside the selected groups is
\[
                    K=\sum_s m_s(1-\max_j q_{s,j}).
\]
Make a fresh draw as in Section~\ref{en-sec:batch}. The first cell lands in $C_s$ with probability $m_s/P$. Conditional on that class, the two cells are independent and uniform in it. They disagree in their fingerprints with probability
\[
                      1-\sum_j q_{s,j}^2\ge1-\max_j q_{s,j}.
\]
Thus, given the fingerprints, the probability of disagreement is at least $K/P$.

For any one component, the two cells agree whenever their difference row lies in $\rowsp_{\Fp}(A)$, since every returned vector passes the kernel condition. Apply Lemma~\ref{en-lem:rank}, take a union bound over the eight components, and use Lemma~\ref{en-lem:weight} to obtain
\begin{equation}\label{en-eq:K}
  \E K\le8P\left(\E\delta(F)+\frac{\E r(F)}{d+1}\right)
     \le8\left(3dT^3+\frac{dT^2}{4}+\frac{2Pd}{T(d+1)}\right).
\end{equation}
There are $S$ selected groups and at most $K$ other groups within the true classes. A prefix that passes verification can only give a coarser partition within each class. Consequently $R\le S+K$ on acceptance.

\proofguide{Collisions between different sums.} Fix the marks and the matrix $A$. For any two cells $z,w$ of different sums, put $c=\vz-\vw$. The real input vector $x$ satisfies $Ax=0$ and $cx\ne0$, so $c\notin\rowsp_{\mathbb Q}(A)$. Write $\rho_{\mathbb Q}=\rk_{\mathbb Q}(A)$ and choose a nonzero minor $\Delta$ of order $\rho_{\mathbb Q}+1$ after appending $c$ to $A$. All row norms are at most two, so Hadamard's inequality gives $|\Delta|\le2^d$.

Unless $p\mid\Delta$, the augmented matrix has rank at least $\rho_{\mathbb Q}+1$ modulo $p$, whereas the rank of $A$ is at most $\rho_{\mathbb Q}$. Then $f\mapsto cf$ is a nonzero functional on $\ker_{\Fp}A$, and for a uniform vector in that kernel the probability of $cf=0$ is $1/p$. Among the $\Omega(H/\log H)$ primes in $[H,2H)$ at most $d/\log_2 H$ divide $\Delta$. Including the exceptional event of Lemma~\ref{en-lem:kernel}, the probability of a collision in one component is at most
\[
                       O(d/H)+4d/H+1/H=O(1/n).
\]
The components are independent given $F,A$, so this pair collides in all eight with probability $O(n^{-8})$. Summing over fewer than $n^4$ pairs bounds the probability of failing all eight checks by $O(n^{-4})$.

A fallback retains at most $P$ cells. Combining this with~\eqref{en-eq:K} yields
\[
           \E R\le S+\E K+P\cdot O(n^{-4})\le S+O(dT^3+P/T).
\]
This explains the marking probability. Using $d\le2n$ and $P\le n^2$ gives terms bounded by $2nT^3$ and $n^2/T$. Balancing $nT^3=n^2/T$ gives $T=n^{1/4}$. Rounding up to a power of two gives $n^{1/4}\le T<2n^{1/4}$, keeping both terms in $O(n^{7/4})$ and allowing a mark to be decided by $\log_2 T$ bits.
\end{paperproof}

\Needspace{6\baselineskip}
\begin{theorem}[Sorting by pair-sum comparisons]\label{en-thm:main}
For every fixed input, Algorithm~\ref{en-alg:fingerprint} terminates almost surely and always outputs the correct sequence on termination. It needs no knowledge of $S$ and queries the input only by~\eqref{en-eq:test}. Its expected total time is
\[
                            O(N+S\log n).
\]
It uses $O(N)$ words of space in the worst case and $O(n\log n)$ fair random bits in expectation. For $S=O(N/\log n)$ the expected time is $\Theta(N)$.
\end{theorem}
\begin{paperproof}
Every cell has the same sum as its representative by direct verification. Representatives of the same sum receive the same rank. The traversal of original pairs appends each pair to exactly one bucket, in lexicographic order within the bucket. Reading by rank therefore gives the required order.

Put $M_F=|\G_F|$. Keeping a list of marked columns permits enumeration in $O(n+M_F)$ time. Sort the $M_F$ cells by comparison and maintain components by union by size, which costs $O(\log n)$ per find. Including deduplication and marking, the expected cost through the forest construction is, by~\eqref{en-eq:partial},
\[
       O\bigl((d+\E M_F)\log n+n\bigr)=O\bigl((n+N/T)\log n\bigr)=O(N).
\]
The $d$ staircase scans visit at most $d^2$ cells. The draws take $O(d\log n)$ expected time by Lemma~1. Sorting and deduplicating the four-label rows takes $O(d\log d)$ time.

By Lemma~\ref{en-lem:kernel}, each prime and kernel sample takes $O(n\log n+d^2)$ expected time. A stable sort on the new component retains the previous order among cells with identical new components, so identical prefixes are consecutive. Radix distribution and verification cost $O(P+n)$ per component. There are at most eight, for $O(N)$ expected time in all.

The last comparison sort, bucketing, and output take expected time
\[
    O(N+\E R\log n)
      =O(N+S\log n+n^{7/4}\log n)=O(N+S\log n)
\]
by Lemma~\ref{en-lem:reps}. Even if every label is marked, no list exceeds $N$ cells. The indices, fingerprint components, and bucket pointers take a constant number of words per cell. Including the integer tables, sparse system, and output buffer, peak space is $O(N)$.

Marking, cell samples, and random vectors together use $O(n\log n)$ expected bits. Each of at most eight prime draws tries $O(\log n)$ candidates in expectation at $O(\log n)$ bits each. All rejection samplers terminate almost surely. For $S=O(N/\log n)$ the upper bound matches the cost of writing $N$ pairs.
\end{paperproof}
\FloatBarrier

\Needspace{12\baselineskip}
\subsection{A tail bound for total running time}\label{en-sec:tail}
Writing the answer already costs $N$ steps up to a constant factor. To bound the probability of exceeding the claimed time scale, we isolate the work that can fluctuate beyond it. For example, at least $S$ representatives survive every run, so only the excess $R-S$ can make the final sort larger than a sort of $S$ items.

\begin{corollary}[Running time with high probability]\label{en-cor:tail}
Let $\tau$ be the running time of Algorithm~\ref{en-alg:fingerprint}. For an absolute constant $C$,
\begin{equation}\label{en-eq:tail}
               \Pr\{\tau>C(N+S\log n)\}=O(n^{-1/4}\log n).
\end{equation}
For any fixed $c>0$, a constant number of independent copies gives $O_c(N+S\log n)$ time with probability at least $1-n^{-c}$, with the same asymptotic expected time and $O_c(N)$ worst-case space.
\end{corollary}
\begin{paperproof}
Let $U_{\rm rnd}$ include the cost of generating all random choices, including retries and all trial divisions in prime generation. Lemmas~1 and~\ref{en-lem:kernel} give $\E U_{\rm rnd}=O(n\log n)$. Once the choices are supplied, the scans, sparse arithmetic for up to eight components, grouping, verification, and bucket output each have deterministic $O(N)$ cost. Use merge sort for both the listed cells and the surviving representatives. For constants $C_0,C_1$, every terminating run satisfies
\[
 \tau\le C_0(N+S\log n)+Z,\qquad
 Z=C_1(M_F+R-S)\log n+U_{\rm rnd}.
\]
Here $M_F=|\G_F|$ and $R\ge S$, so $Z\ge0$. Equation~\eqref{en-eq:partial} and Lemma~\ref{en-lem:reps} give $\E Z=O(n^{7/4}\log n)$. With $C=C_0+1$, exceeding the time threshold requires $Z>N$. Markov's inequality applied to $Z$ proves~\eqref{en-eq:tail}.

Fix an integer $k>4c$. Interleave $k$ independent copies in round-robin order, advancing each by one step at a time. Each writes to a private buffer. Return the first completed buffer, spending at most $O(N)$ additional time to emit its contents. If any copy finishes in $C(N+S\log n)$ steps, the simulation takes $O(k(N+S\log n))$ time. Independence bounds the probability that every copy exceeds its threshold by
\[
                 \bigl(O(n^{-1/4}\log n)\bigr)^k=o(n^{-c}).
\]
Increasing the time constant covers the finitely many smaller sizes. The simulation takes at most $k$ times as many steps as the first copy would take alone, preserving the expected bound. Each copy verifies its own merges. Choosing the first to finish requires no estimate of $S$ and preserves exactness.
\end{paperproof}

\section{Experiments}
\subsection{Setup}
The cost of balanced merging depends on how many records enter the merges at each level. For fingerprints, sorting a partial grid costs extra comparisons up front. We first compare record reads and running times against heap merging. We then hold the sampled pairs fixed and measure both the final sort size and the full comparison count with and without the forest.

In addition to the two constructions in Example~1, we use seven input families.
\begin{list}{}{\setlength{\leftmargin}{5.1em}\setlength{\labelwidth}{4.5em}\setlength{\labelsep}{.6em}\setlength{\topsep}{3pt}\setlength{\itemsep}{1pt}\setlength{\parsep}{0pt}\renewcommand{\makelabel}[1]{\textbf{#1}\hfil}}
\item[linear] Independently on each axis, sample $n$ distinct integers uniformly without replacement from $[0,2n)$. Thus $S\le4n-1$.
\item[outliers] On each linear axis replace $k=\lfloor n/\log_2 n\rfloor$ randomly chosen entries. Use $4nt$ on one axis and $4n(k+1)t$ on the other for $1\le t\le k$. The replacements occupy the high ends after sorting.
\item[distinct] Set $X_i=i$, $Y_j=nj$. All sums are distinct.
\item[skew] One array is $0,\ldots,39$. The other contains $0,\ldots,33$ and $1600,3200,\ldots,9600$. High multiplicities concentrate in the dense interval.
\item[collision] Use $X=Y=(0,\ldots,13)$ for forced fingerprint collisions.
\item[blocks] Each axis has 14 separated blocks, each with eight offsets sampled without replacement from 24 consecutive integers, giving $n=112$.
\item[scales] On each axis independently choose $n/2$ integers uniformly without replacement from each of $[0,a)$ and $[8b,9b)$, and sort. The two cross-sum ranges overlap. For $n=256,512,1024,2048,4096$ the respective $(a,b)$ are $(384,4224)$, $(1024,16384)$, $(2048,45056)$, $(5120,163840)$, and $(12288,552960)$.
\end{list}

The timings in Section~5.2 and the fixed-sample study in Section~5.3 come from the data accompanying~\cite{original}. The native programs ran on one thread on an Intel Core Ultra 9 275HX, compiled with GCC 15.1.0 (C++17, \texttt{-O2}). Inputs and all sums fit signed 64-bit integers. Timings include construction and writing full triples but exclude input generation and validation. For large outputs we check every index and sum, strict order of the triples, and the output count.

Section~5.4 uses CPython 3.13.15 to measure the representative count and the number of comparisons in Algorithm~2. The sorter receives $n$ and the oracle in~\eqref{en-eq:test}. One call counts as one comparison. The harness holds the input arrays and checks every output pair against a separate sort of all enumerated triples.

\subsection{Balanced merging and outliers}
Table~\ref{en-tab:2}(a) counts full-key comparisons during heap pops and insertions. For the balanced row tree it counts comparisons of head sums and records read by actual merges. On blocks and the base scales instance the reads per output are $57729/12544\approx4.60$ and $321604/65536\approx4.91$. On distinct with 32 entries per axis, all 1,024 records survive each of the five input levels.

Table~\ref{en-tab:2}(b) times three methods at $n=2048,4096$. Following Bernstein~\cite[Section~3]{r17}, the optimized heap merge replaces the emitted root by its successor in the same row and sifts down once, removing the root if its row is exhausted. Full sorting enumerates the triples and calls \texttt{std::sort}. We warm up each method once and run the six possible orders twice each. Speedup is the ratio of median heap time to median tree time over the twelve runs.

Figure~\ref{en-fig:experiment2} shows speedups from $n=512$ to $4096$ for linear, outliers, and scales. At $n=4096$ there are 16,777,216 outputs. The speedup on linear is 1.82. Replacing 341 entries per axis increases $S$ from 16,382 to 2,693,573, a factor of 164.4, while tree time increases by 18.4\%, from 511.72 to 606.04~ms. The speedup is still 1.45. The retained submatrix has linear support as in Corollary~1, whose bound holds for arbitrary outlier positions.

On scales the tree reads 6.82 records per output against 2.72 on linear, and the speedup drops to 0.91. The support bound of Theorem~1 grows with $S/n$. On distinct ($S=N$) it has the same order as the heap bound. Both the heap and full sorting beat the tree, whose speedups over the heap are 0.65 and 0.63 for $n=2048,4096$.

When the digits of integer sums are accessible, stable radix sorting also beats the tree on all eight inputs in a separate interleaved benchmark with 20 runs per method. On linear at $n=4096$ the corresponding medians are 520.32~ms for the tree, 231.02~ms for radix sorting, and 129.06~ms for direct counting buckets.

On the original construction in Example~1, reads per output with $X$ indexing rows are 5.88, 6.94, and 7.97 for $n=256,1024,4096$. All $N$ records survive at block lengths up to $\sqrt n$. Transposing the last instance reduces reads per output to 2.16. For the original orientation and the optimized heap, medians over 20 separate processes each were 1.21~s and 0.950~s.
\begingroup\setlength{\intextsep}{6pt plus 2pt minus 2pt}\setlength{\textfloatsep}{10pt plus 2pt minus 2pt}
\begin{table}[H]\centering
\cnentablecaption{归并操作计数与三种排序方法的运行时间}{Merge operation counts and running times of three sorting methods}
\label{en-tab:2}\papertabletype\setlength{\tabcolsep}{4pt}
\papersubtabletitle{(a) Operation counts}
\begin{tabular*}{\paperdisplaywidth}{@{\hspace{4pt}\extracolsep{\fill}}lrrrrrr@{\hspace{4pt}}}\toprule
Input & $n$ & $S$ & \shortstack[r]{Heap\\comparisons} & \shortstack[r]{Row-tree\\comparisons} & \shortstack[r]{Row-tree\\reads} & \shortstack[r]{Output\\triples} \\\midrule
blocks & 112 & 6648 & 110612 & 55484 & 57729 & 12544 \\
scales & 256 & 11674 & 701288 & 412251 & 321604 & 65536 \\
skew & 40 & 313 & 10758 & 4642 & 4142 & 1600 \\
distinct & 32 & 1024 & 6127 & 7520 & 5120 & 1024 \\
collision & 14 & 27 & 883 & 367 & 392 & 196 \\
\bottomrule\end{tabular*}
\papersubtabletitle{(b) Median running time (ms) and speedup}
\begin{tabular*}{\paperdisplaywidth}{@{\hspace{4pt}\extracolsep{\fill}}lrrrrrr@{\hspace{4pt}}}\toprule
Input & $n$ & $S$ & \shortstack[r]{Balanced\\row merge} & Heap merge & Full sort & \shortstack[r]{Speedup over\\heap merge} \\\midrule
linear & 2048 & 8189 & 113.08 & 214.95 & 263.17 & 1.90 \\
outliers & 2048 & 735449 & 140.96 & 202.84 & 255.17 & 1.44 \\
scales & 2048 & 454836 & 215.01 & 193.40 & 244.20 & 0.90 \\
distinct & 2048 & 4194304 & 266.14 & 173.54 & 222.61 & 0.65 \\
linear & 4096 & 16382 & 511.72 & 933.72 & 1133.25 & 1.82 \\
outliers & 4096 & 2693573 & 606.04 & 876.20 & 1056.43 & 1.45 \\
scales & 4096 & 1546738 & 925.16 & 842.51 & 1063.30 & 0.91 \\
distinct & 4096 & 16777216 & 1143.41 & 717.86 & 958.73 & 0.63 \\
\bottomrule\end{tabular*}
\papertabnote{In (a), heap comparisons use the full triple as the key. Row-tree comparisons count $<$ checks between head sums (at most two per merge step). Reads count the input records of actual merges (unpaired blocks pass directly to the next level).}
\end{table}

\begin{figure}[H]\centering
\includegraphics[trim={3bp 10bp 2bp 5bp},clip,width=\paperdisplaywidth]{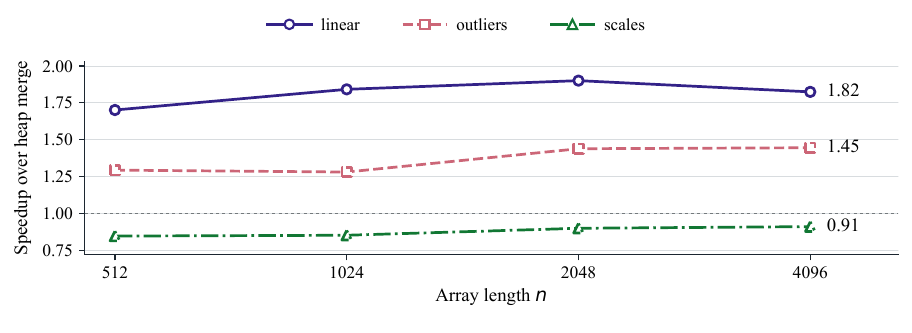}\par
\cnenfigcaption{三类输入上平衡行归并相对优化堆归并的加速比}{Speedup of balanced row merging over optimized heap merging on three input families}
\label{en-fig:experiment2}\end{figure}
\endgroup

\subsection{Inferences from a fixed sample}
On blocks, draw 672 pairs from 12,544 cells by the two-step rule of Section~\ref{en-sec:batch}. This control omits the forest and uses $3d$ draws. The scans cover 634 target sums, and the draws supply 311 distinct nonzero rows. Direct merging groups all cells found by each scan. The kernel method puts only the sampled equations into $A$ and then partitions the entire grid.

Compute a basis $u_1,\ldots,u_t$ for the kernel of $A$ over the rationals and label $z$ by $(\vz u_1,\ldots,\vz u_t)$. Two labels coincide exactly when the difference row lies in $\rowsp_{\mathbb Q}(A)$. Table~\ref{en-tab:3} uses this partition as a reference. We choose the smallest cell number in each group and compare the assigned representatives cell by cell.
\begin{table}[H]\centering
\cnentablecaption{固定样本下三种合并方式与有理数消元结果的比较 ($S=6648$，有理秩 194)}{Compression on a common witness sample ($S=6648$, rational rank 194)}
\label{en-tab:3}\papertabletype\setlength{\tabcolsep}{3pt}
\begin{tabular*}{\paperdisplaywidth}{@{\hspace{4pt}\extracolsep{\fill}}lrrrrrrr@{\hspace{4pt}}}\toprule
Method & Removed & Retained & \shortstack[r]{Cells differing\\from reference} & \shortstack[r]{Sparse\\products} & Checks & Fallbacks & \shortstack[r]{Output\\triples} \\\midrule
direct & 837 & 11707 & 4982 & 0 & 0 & 0 & 12544 \\
kernel & 5803 & 6741 & 0 & 1282 & 5804 & 0 & 12544 \\
both & 5811 & 6733 & 8 & 1282 & 5804 & 0 & 12544 \\
rational & 5803 & 6741 & 0 & -- & -- & -- & 12544 \\
\bottomrule\end{tabular*}
\papertabnote{\emph{direct}, \emph{kernel} and \emph{both} use observed equalities, fingerprints and their combination, respectively. \emph{rational} is the exact elimination reference. Each sparse product applies $D_2A^\top D_1A$. Checks count within-bucket sum equality tests across fingerprint prefixes, excluding subsequent direct merges. In \emph{both}, the first prefix took one check and the second took 5803. Direct merging then removed eight more representatives. A mixed bucket at the field limit triggers a fallback. Dashes mean inapplicable.}
\end{table}

Direct merging eliminates 837 items, or 6.7\% of the original cells. Fingerprints on the same sample eliminate 5,803, or 46.3\%. The 6,741 remaining groups agree exactly with rational elimination. There are 6,648 distinct sums, so at most $12544-6648=5896$ items can be eliminated. The two methods account for 14.2\% and 98.4\% of this redundancy. Merging the observed classes after fingerprinting removes eight more representatives.
\subsection{Effect of the forest on the final sort}
Algorithm~2 supplements the forest with just $d$ pairs. We used nine seeds (55 through 63) per input. Each seed gave one run of Algorithm~2 and a second run that consumed the same marking bits but skipped the partial sort and forest construction, forming $A$ from the $d$ draws alone. The ordered lists of sampled pairs agreed exactly in all 72 comparisons.
\begin{table}[H]\centering
\cnentablecaption{相同抽样下加入森林前后的收尾代表数}{Final representative counts with and without the forest for matched samples}
\label{en-tab:paired}\papertabletype\setlength{\tabcolsep}{3pt}
\begin{tabular*}{\paperdisplaywidth}{@{\hspace{3pt}\extracolsep{\fill}}lrrrrrrrr@{\hspace{3pt}}}\toprule
Input & $n$ & $S$ & $T$ & Listed cells & Forest edges & Without forest & With forest & Runs with $R=S$ \\\midrule
blocks & 112 & 6648 & 4 & 5664 & 163 & 12425 & 6910 & 1/9\\
scales & 256 & 11674 & 4 & 29824 & 378 & 65101 & 11918 & 3/9\\
Original & 64 & 568 & 4 & 1896 & 93 & 3882 & 568 & 5/9\\
Original & 256 & 4336 & 4 & 29824 & 378 & 9674 & 4847 & 2/9\\
Symmetric & 32 & 138 & 4 & 478 & 47 & 887 & 138 & 8/9\\
Symmetric & 128 & 822 & 4 & 7662 & 187 & 16107 & 822 & 5/9\\
Symmetric & 512 & 5358 & 8 & 59660 & 900 & 20787 & 5870 & 2/9\\
distinct & 32 & 1024 & 4 & 478 & 0 & 1024 & 1024 & 9/9\\
\bottomrule\end{tabular*}
\papertabnote{Original and Symmetric refer to Example~1. Cell, edge and representative counts are column medians over nine seeds. The last column counts runs of Algorithm~2 in which one representative remained per sum.}
\end{table}

In Table~\ref{en-tab:paired} the forest reduces $R$ in all 63 matched runs on the seven inputs with ties. On scales, the median number of representatives with 512 draws alone is 65,101 out of 65,536. With the forest it falls to 11,918, close to the actual 11,674 sums. On the symmetric construction of Example~1 at $n=512$, the median falls from 20,787 to 5,870. Two runs out of nine leave one representative per sum.

\begin{figure}[H]\centering
\includegraphics[width=\paperdisplaywidth]{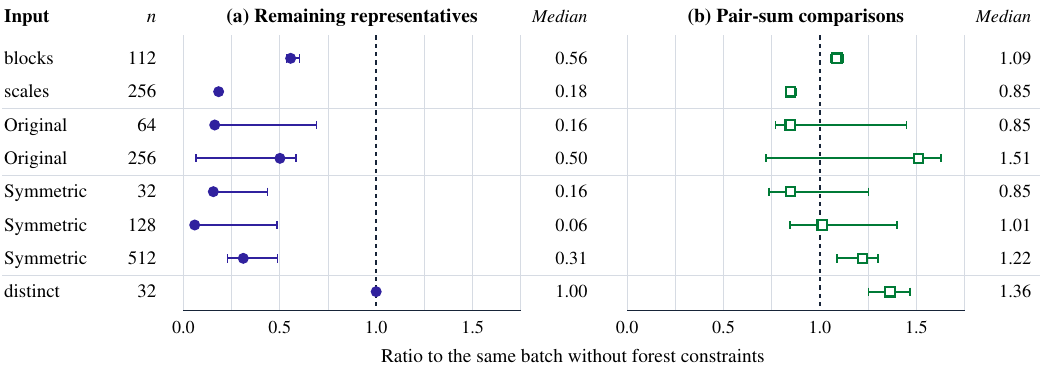}
\cnenfigcaption{收尾代表数与总比较次数的变化 (以未加入森林时为基准)}{Ratios with versus without the forest for matched samples}
\label{en-fig:ratios}
\end{figure}

Figure~\ref{en-fig:ratios} divides each measurement by its paired value without the forest. The markers give the median of the nine ratios, and the bars span their range. Comparisons include deduplication, the partial sort, sampling, verification, and the final sort. On scales the median ratio for representatives is 0.18 and that for comparisons is 0.85. On blocks the respective values are 0.56 and 1.09. Fewer representatives thus came at the cost of more comparisons on blocks.

Without the forest, one of the 72 runs passed in one dimension, 68 in two, and the remaining three in three dimensions. With the forest, 45 passed in one dimension and 27 in two. The mean dimension count fell from $146/72$ to $99/72$, a reduction of 32.2\%.
\subsection{One batch versus repeated sampling}\label{en-sec:timing}
Does the cost of sorting the partial grid outweigh the saving from fewer rounds? We timed a C++17 implementation of Algorithm~2 alongside the earlier multi-round algorithm and optimized heap merging on the same machine as in Section~5.1. Both randomized methods share field arithmetic, Krylov routines, and fingerprint grouping. The fixed schedule in~\cite{original} samples $6d$ pairs of active cells in each of $\lceil\log_2\log_2(n+2)\rceil$ rounds. The new method runs one copy of Algorithm~2. Both cache integer sums for comparisons and write triples of the same type. The amplification in Section~\ref{en-sec:tail} is used only for the tail bound.

After one warm-up per method and input, we timed each of the six execution orders once. Each seed (55, 1729, 20261128) was used for two orders that reverse each other. Input generation precedes timing and all output triples are checked afterwards. Both ratios in Table~\ref{en-tab:native} use unrounded medians.

Across the four two-scale inputs, median time for repeated sampling was 1.36 to 2.13 times that for the single batch. At $n=4096$, the multi-round method retained exactly $S=1{,}546{,}738$ representatives. One batch left between 1,550,643 and 1,566,901. Sorting some redundant items let us dispense with the later scans and grouping passes. Median time fell from 5.76 to 3.54~s. The optimized heap remained faster than both at 0.803~s.

\begin{table}[H]\centering
\cnentablecaption{三种方法在同一批输入上的用时中位数 (ms)}{Median running times on the same inputs (ms)}
\label{en-tab:native}\papertabletype\setlength{\tabcolsep}{3pt}
\begin{tabular*}{\paperdisplaywidth}{@{\extracolsep{\fill}}lrrrrrrr@{}}\toprule
Input & $n$ & $S$ & Heap (H) & Multi-round (M) & One batch (F) & M/F & F/H\\\midrule
scales & 256 & 11674 & 2.25 & 17.42 & 12.84 & 1.36 & 5.71 \\
scales & 512 & 43559 & 9.70 & 69.15 & 32.43 & 2.13 & 3.34 \\
scales & 1024 & 125581 & 42.78 & 280.95 & 139.31 & 2.02 & 3.26 \\
scales & 4096 & 1546738 & 802.97 & 5764.17 & 3540.81 & 1.63 & 4.41 \\
Original & 256 & 4336 & 2.52 & 24.45 & 8.85 & 2.76 & 3.51 \\
Original & 1024 & 33760 & 49.07 & 249.89 & 154.85 & 1.61 & 3.16 \\
Original & 4096 & 266176 & 947.82 & 5563.50 & 4111.53 & 1.35 & 4.34 \\
Symmetric & 512 & 5358 & 10.24 & 54.65 & 30.95 & 1.77 & 3.02 \\
blocks & 112 & 6648 & 0.20 & 3.92 & 2.38 & 1.65 & 11.90 \\
distinct & 1024 & 1048576 & 38.75 & 319.48 & 173.49 & 1.84 & 4.48 \\
\bottomrule\end{tabular*}
\papertabnote{Each median uses six runs. The ratios use unrounded medians. H replaces the heap root, M runs the fixed schedule of the earlier algorithm, and F is one copy of Algorithm~2.}
\end{table}

Aggregating the six single-batch runs on this input, the partial sort and forest accounted for 11.3\% of total time, staircase sampling and assembling the equations for 5.5\%, prime and kernel sampling for 34.9\%, radix grouping and verification for 34.1\%, and sorting and output for 10.2\%. The remainder includes array setup and cleanup. Grouping and verification now take nearly as much time as kernel sampling.

\subsection{Variation across seeds}
Table~\ref{en-tab:robust} reports 20 additional runs of the single-batch implementation per input, with seeds 55 through 74. At $n=4096$ on scales, all 20 runs retained more than $S$ representatives, with at most 28,191 extra. The final sort gave tied representatives the same rank, and all 20 outputs passed validation.

\begin{table}[H]\centering
\cnentablecaption{单批算法在 20 个种子下的代表数、指纹维数与用时}{Representatives, fingerprint dimensions and running time over 20 seeds}
\label{en-tab:robust}\papertabletype\setlength{\tabcolsep}{3pt}
\begin{tabular*}{\paperdisplaywidth}{@{\extracolsep{\fill}}lrrrrrrr@{}}\toprule
Input & $n$ & $R=S$ & Median $R$ & Range of $R$ & 1/2/3 dims & Median (ms) & IQR (ms) \\\midrule
scales & 256 & 5/20 & 11916 & 11674--12882 & 16/4/0 & 8.13 & 0.85 \\
scales & 512 & 15/20 & 43559 & 43559--44308 & 20/0/0 & 31.64 & 0.77 \\
scales & 1024 & 8/20 & 126540.5 & 125581--127602 & 19/1/0 & 138.61 & 3.03 \\
scales & 4096 & 0/20 & 1558759 & 1550643--1574929 & 17/3/0 & 3517.04 & 93.57 \\
Original & 256 & 6/20 & 4592 & 4336--5357 & 16/4/0 & 8.37 & 0.87 \\
Original & 1024 & 1/20 & 36829.5 & 33760--37856 & 15/5/0 & 154.54 & 27.71 \\
Original & 4096 & 0/20 & 305076 & 286652--319402 & 13/7/0 & 4157.06 & 2620.25 \\
Symmetric & 512 & 4/20 & 5870 & 5358--6894 & 19/1/0 & 30.94 & 1.03 \\
blocks & 112 & 1/20 & 6861 & 6648--7500 & 0/20/0 & 2.38 & 0.17 \\
distinct & 1024 & 20/20 & 1048576 & 1048576--1048576 & 0/19/1 & 173.47 & 6.53 \\
\bottomrule\end{tabular*}
\papertabnote{The three counts give runs using one, two and three dimensions. The IQR is the difference between the 75th and 25th percentiles, using linear interpolation at zero-based ranks $19q$ for quantile $q$.}
\end{table}

The two timing studies use different seed schedules. For instance, on scales with $n=256$ the paired schedule needed two dimensions in four of six runs. In the 20-seed study, only four of twenty runs used two dimensions. The respective medians were 12.84 and 8.13~ms.

\Needspace{5\baselineskip}
The timing spread on the original construction of Example~1 at $n=4096$ is particularly wide. The 13 runs that passed in one dimension had median time 4.12~s. The seven that used two had median time 6.93~s. A second component requires another kernel vector and another pass over the grid. On distinct, there is nothing to merge. All 20 runs ended with $R=S=N$, with 19 using two components and one using three.
\subsection{Order and structural checks}
We enumerated all 811 equal-length pairs of nondecreasing arrays of lengths 1 through 5 over $\{-1,0,2\}$ and tested 100 rational and 16 skewed cases. For $X=Y=(0,\ldots,n-1)$ at $n=2,3,4$ we tried all 336 marking patterns. On collision we forced every modulus to 2. All 12 runs fell back to sorting individual cells after eight checks. The outputs of all these tests and all 144 runs in Table~\ref{en-tab:paired} agreed with independent full sorts.

For Section~\ref{en-sec:weight}, we took each axis to be a subset of $\{0,\ldots,5\}$ of size at most four containing zero. Across 676 pairs of sets and 68,644 marking patterns we found 55,474 nonempty candidate sets. Exactly 76 attained total weight three. On three small grids, enumerating the possible row spaces after sampling and summing their probabilities gave 448 checks of~\eqref{en-eq:coverage} over the fields of orders 2 and 3.

We also cross-checked the C++ and Python implementations on 928 inputs. Forest edge counts, row counts, dimensions, sparse product counts, fallbacks, and final representative counts agreed. These cases included the 811 small pairs, 100 random integer inputs, 12 forced modulus-2 controls, four structured inputs, and one near the signed integer limits. Two additional inputs would have overflowed the respective endpoints of the signed 64-bit range. Both were rejected before generating the sums.
\FloatBarrier

\Needspace{9\baselineskip}
\section{Discussion}
\subsection{Query model and scope}
The symmetric construction in Example~1 has $\Theta(n^{3/2})$ sums. Balanced merging takes $\Theta(N\log n)$ time in either orientation, whereas Algorithm~2 takes $\Theta(N)$ expected time. The difference lies in how the two methods use ties across blocks. Balanced merging can concatenate lists only when their blocks meet. An equation retained by the forest can combine with others to identify a tie outside the selected rows and columns.

When $S=\Theta(N)$, even one representative per sum leaves $\Theta(N)$ items to order. Compression of ties alone does not give a sub-$N\log n$ bound from Theorem~\ref{en-thm:main} for general inputs. Zamir~\cite{zamir} uses randomly chosen coordinates and a signed forest to process inequalities by gap size. In the present model the order of all original pair sums need not determine the order of two gaps. A question that remains is how to use inequalities among the pair sums directly to reduce the cost of sorting.

If we allow the bounded-length comparisons and random word operations in Zamir's model~\cite{zamir}, we can interleave his algorithm and Algorithm~2 and take the first answer. Both break ties by original indices. The simulation takes at most twice the steps of the faster run. Without knowing $S$, this gives expected time
\[
           O\bigl(N+\min\{S\log n,\,N\log\log n\}\bigr).
\]
This combination uses the broader comparison model. Under~\eqref{en-eq:test}, when all sums are distinct the forest has no edges, so an improvement would have to use information beyond equality.

\Needspace{13\baselineskip}
\subsection{Choosing the marking rate and the primes}
The two terms in~\eqref{en-eq:K} reflect a tradeoff. Denser marking exposes more ties but lists more cells and costs more marked coordinates in the rank bound. To derandomize this step, one would like to choose rows and columns in $O(N)$ time while keeping both the exceptional weight and the residual rank small.

The choice of prime also affects which cells can be separated. Take both axes equal to
\[
              (0,1,2,4,8,16,32,64,128,256,257)
\]
and use values as subscripts. Take $x_t+y_0=x_0+y_t$ for each positive entry $t$, the equations $x_{2t}+y_0=x_t+y_t$ for $t=1,2,4,\ldots,128$, and $x_{257}+y_0=x_{256}+y_1$. With no marks these 19 equations can occur in a batch of 22 draws, with three self-pairs. Every solution satisfies
\[
                   x_{257}-x_0=257(x_1-x_0).
\]
Here $H=256$. If we fix the prime at 257, the cells $(257,0)$ and $(0,0)$ have different sums but identical fingerprints for every kernel vector. Repeating the draw in the same field cannot separate them. Drawing a fresh prime in each dimension controls such collisions in Lemma~\ref{en-lem:reps}.

\subsection{Implementation costs and space}
In the experiments a single batch sometimes left more representatives yet took less time. A further kernel computation pays off only if the saving in the final sort covers another pass over the grid and the field operations. On the two-scale instance with $n=4096$, grouping and verification together with kernel sampling took 69.0\% of total time. Reducing memory traffic in grouping deserves attention alongside faster sparse products.

Streaming heap merging uses $O(n)$ words. Our two methods use $O(N)$ words in the worst case for index lists or for fingerprints and buckets. A blocked output scheme might reduce this space requirement.

\Needspace{9\baselineskip}
\section{Conclusion}
Under comparisons of original pair sums, ties can be handled locally as adjacent row blocks merge or inferred from a sparse collection of equations. Balanced row merging takes deterministic $\Theta(N)$ time for linear support and tolerates $O(n/\log n)$ unknown outliers per axis. For larger sumsets, a forest built from selected rows and columns and a single batch of equal-sum pairs leave at most $S+O(n^{7/4})$ representatives in expectation. This gives $O(N+S\log n)$ expected time. A constant number of independent copies gives the same asymptotic bound with high probability. Both bounds match the output cost when $S=O(N/\log n)$.

\Needspace{10\baselineskip}
\subsection*{Research and reproducibility notes}
\noindent\textbf{Versions and materials.}
This paper extends the multi-round method~\cite{original} and the \href{https://github.com/WLDKK/xy-sorting-repro/releases/tag/strict-v1}{one-batch research note} with a tail bound and controlled experiments. The earlier data are in \href{https://github.com/WLDKK/xy-sorting-repro/releases/tag/v1.4.4}{v1.4.4} and the reference implementation in strict-v1.

\smallskip\noindent\textbf{Funding.} National Natural Science Foundation of China (62606412 and 62506308).

\smallskip\noindent\textbf{Competing interests.} The authors declare no competing interests.

\smallskip\noindent\textbf{AI use statement.} The authors used GPT-6.2 Astra to restructure and translate text and to write and organize code. They also used AI to develop and check the one-batch algorithm and its proofs and to verify experimental results. They manually reviewed the AI-generated content and take full responsibility for the accuracy, completeness, and originality of the paper.
\FloatBarrier
\clearpage
\zhtrue\startpart{zh}
\heading{严格成对和比较模型下小和集 $X+Y$ 的全输出排序}
{王立栋\qquad 任灵飞\qquad 李永豪\textsuperscript{*}}
{西南财经大学计算机与人工智能学院，成都 611130}
{\textsuperscript{*}通信作者}
\begin{summarytext}
本文研究小和集 $X+Y$ 的全输出排序问题. 设两个非降序实数数组的长度均为 $n$，其 $n^2$ 个成对和中有 $S$ 个不同的值. 我们给出一种只比较原始成对和的拉斯维加斯算法，按和值从小到大输出全部下标对，同值时按原下标对的字典序排列. 算法的期望总时间为 $O(n^2+S\log n)$，空间为 $O(n^2)$. 对任意常数 $c>0$，交错执行常数个独立副本即可使这一时间界以至少 $1-n^{-c}$ 的概率成立. 当 $S=O(n^2/\log n)$ 时，该界达到输出下界. 算法先把随机选取的行列中的格按和值排序，从中选出至多 $2n$ 条等式构成森林. 再抽取一批 $O(n)$ 对同值格，利用有限域核指纹分组并逐组核验. 利用森林的连通分量估计秩的增量，再对例外等式加权计数，可得收尾排序的期望规模至多为 $S+O(n^{7/4})$. 另给出一种确定性的平衡行归并算法，当 $S=O(n)$ 时，最坏总时间为 $\Theta(n^2)$. 若每轴含至多 $O(n/\log n)$ 个未知离群坐标，只要其余坐标仅产生 $O(n)$ 种和值，该界仍成立. 在含 65536 个下标对的双尺度实例上，对同一批样本加入森林约束后，收尾代表数的中位数由 65101 降至 11918. 基础代码见 \repo.
\end{summarytext}
\kwline{$X+Y$ 排序，小和集，成对和比较，平衡行归并，有限域核指纹，拉斯维加斯算法}

\section{引言}
经典的 $X+Y$ 排序问题考察两个数组的全部成对和. 给定长度均为 $n$ 的非降序实数数组 $X,Y$，本文要求按和值从小到大输出全部 $N=n^2$ 个下标对，和值相同时按下标对的字典序排列. 将 $X_i+Y_j$ 放在第 $i$ 行、第 $j$ 列，和矩阵的每行都有序，因而用堆归并可在 $O(N\log n)$ 时间内输出全部结果. 若其中只有 $S$ 种不同的和值，每种和值只取一项参与排序，最后再依次列出相应的下标对，排序规模就从 $N$ 降到了 $S$. 困难在于，排序之前并不知道哪些项的和值相同.

例如，取 $X=Y=(0,1,3)$. 图~\ref{zh-fig:equalities} 中，两条实线分别连接和值为 1 和 4 的格，对应的等式为
$X_0+Y_1=X_1+Y_0$ 和 $X_1+Y_2=X_2+Y_1$. 两式相加并消去 $X_1,Y_1$，得到 $X_0+Y_2=X_2+Y_0$. 可见，只要知道中间一行和中间一列中哪些格同值，就能推断出右上角与左下角两格的和值相等.

\begin{figure}[!htb]\centering
\begin{tikzpicture}[x=9mm,y=9mm,font=\small]
\draw[gridline,step=1] (0,0) grid (3,3);
\foreach \i in {0,1,2}{
  \node at (\i+.5,3.28) {$\i$};
  \node at (-.25,2.5-\i) {$\i$};
}
\node at (1.5,3.79) {列 $j$};
\node at (-.97,1.5) {行 $i$};
\draw[thick] (.5,1.5)--(1.5,2.5) (1.5,.5)--(2.5,1.5);
\draw[thick,dashed,rounded corners=3pt] (2.5,2.5)--(3.39,2.5)--(3.39,-.4)--(.5,-.4)--(.5,.5);
\foreach \x/\y/\v in {0/2/0,1/2/1,2/2/3,0/1/1,1/1/2,2/1/4,0/0/3,1/0/4,2/0/6}{
 
 \ifnum\v=1 \draw[fill=white] (\x+.5,\y+.5) circle[radius=2.65mm];\fi
 \ifnum\v=4 \draw[fill=white] (\x+.5,\y+.5) circle[radius=2.65mm];\fi
 \ifnum\v=3 \draw[fill=white] (\x+.5,\y+.5) circle[radius=2.65mm];\fi
 \node at (\x+.5,\y+.5) {$\v$};
}
\draw[thick] (4,2.72)--(4.8,2.72);
\draw[thick,dashed] (4,.81)--(4.8,.81);
\node[right] at (4.9,2.72) {观测到的等式};
\node[right] at (4.9,2.16) {$X_0+Y_1=X_1+Y_0$};
\node[right] at (4.9,1.60) {$X_1+Y_2=X_2+Y_1$};
\node[right] at (4.9,.81) {推得的等式};
\node[right] at (4.9,.24) {$X_0+Y_2=X_2+Y_0$};
\end{tikzpicture}
\cnenfigcaption{由两条已知等式推出新的等值关系}{A new equality inferred from two known equalities}
\label{zh-fig:equalities}
\end{figure}
\FloatBarrier

\Needspace{8\baselineskip}
\subsection{相关工作}

关于 $X+Y$ 排序，早期研究给出了比较次数的上界. Fredman\upcite{r1} 通过估计成对和的可能次序数，证明 $O(N)$ 次比较足以排定全部成对和，Lambert\upcite{r2} 随后给出了达到该界的显式算法. \mbox{Steiger 与 Streinu}\upcite{r3} 用分治法也达到了这一比较界，总时间为 $O(N\log n)$. 若允许比较两组成对和之差，Kane 等\upcite{r6} 将决策树深度降至 $O(n\log^2 n)$. 从比较次数转向总时间，还要计入选择下一次比较、访存和写出结果的开销.

Turkcan\upcite{turkcan} 和 Zamir\upcite{zamir} 分别在两种模型下给出了适用于一般输入的 $o(N\log n)$ 时间算法. Turkcan 在允许精确四则运算的实数 RAM 上，利用先前查找时的秩偏差估计后续成对和的位置，确定性最坏时间为 $O(N\log n/\sqrt{\log\log n})$. Zamir 允许比较两边各由常数个输入项相加所得的和，其拉斯维加斯算法在随机字 RAM 上的期望时间与高概率时间界均为 $O(N\log\log n)$. 该文第 7 节进一步提出，若每次只能比较两个原始成对和，能否仍在 $o(N\log n)$ 时间内完成排序.

两种比较所能获得的信息有所不同. 以 $X=(0,1)$、$Y=(0,b)$ 为例，只要 $b>1$，四个成对和的次序总是 $0<1<b<1+b$. 但取 $b=3/2$ 和 $b=3$ 时，前两个间距 $1$ 与 $b-1$ 的大小关系恰好相反. 即使已经知道所有成对和的次序，也无法据此比较这两个间距.

与排序密切相关的另一类问题是求和集. 在允许实数乘除的模型下，Fischer\upcite{r7} 可在 $\widetilde O(S)$ 期望时间内求出全部不同和值. 将这些和值排序后，逐行用双指针匹配，再按秩分桶，可在 $O(N+nS)$ 时间内恢复全部原下标对. 当 $S=O(n)$ 时，两步合计只需 $O(N)$ 期望时间. Deep 与 Koutris\upcite{deepKoutris25} 从有序枚举的角度考察按和值列出 $X\times Y$ 时相邻两次输出间的延迟.

和矩阵的加法结构也可用于卷积与 3SUM 相关问题. Bremner 等\upcite{r8} 由反对角线的最小值和中位数分别求得最小加卷积和中位数加卷积. 对取值在 0 至 $O(n)$ 之间的非降整数序列，Chan 与 Lewenstein\upcite{r9} 给出了严格次二次时间的最小加卷积算法. Chan\upcite{r10} 改进了实数 3SUM 判定的确定性时间界. Fischer、Jin 与 Xu\upcite{fischerJinXu25} 利用整数集 $A$ 的倍增常数 $|A+A|/|A|$，确定性地计算每个 $a\in A$ 参与的 3SUM 解数. Dinur 与 Golovnev\upcite{dinurGolovnev26} 则研究了 3SUM 索引中查询时间与索引空间的权衡.

Fischer 与 Schmidt\upcite{fs} 在预处理 3SUM 时，用有限域上的核向量为实数坐标编码. 他们先排定全部成对和，再由相邻同值项列出 $O(n^2)$ 条稀疏等式. 随后从等式矩阵的核中均匀抽取一个向量，用其分量代替原坐标，以高概率同时保留所有成对和之间的等值关系. 他们从已列出的约束中抽取一组张成原行空间的行，以加快求解. 在排序问题中，建立这一完整的约束表本身就要先排定全部成对和.

\subsection{本文方法与主要结果}

在全输出排序中，同一和值的格可以暂时分属不同组. 只要每组中的格确实同值，就可以各取一个代表参加排序，最后再合并同值的代表. 表~\ref{zh-tab:1} 列出了几种算法的总时间界，本文两种算法都只比较原始成对和.

第一种做法沿平衡树归并相邻行块. 遇到同值项时，直接拼接两条下标链，归并到根后沿各链输出即可. 当 $S=O(n)$ 时，算法的最坏总时间为 $\Theta(N)$ (定理~\ref{zh-thm:row}). 即使每个数组中混入 $O(n/\log n)$ 个位置未知的离群坐标，只要其余坐标仍满足上述条件，时间界就保持不变 (推论~\ref{zh-cor:outlier}).

第二种做法从部分行列出发推断整个矩阵中的等值关系. 在先前的多轮算法\upcite{original}中，每轮从剩余代表中抽取同值格对，反复分组，期望总时间为 $O(N\log\log n+S\log n)$. 若每次把尚待排序的冗余项减少一个常数比例，要把 $N$ 项降到 $O(N/\log n)$ 项，通常需要 $\Theta(\log\log n)$ 轮. 每一轮都要重新寻找同值格，求解新的线性方程组. 本文先随机标记行、列，将标记行列中的格排序，从中选出一组等式构成森林. 森林一旦建好，只须再抽取一批 $O(n)$ 对同值格，便可将收尾排序的期望规模控制在 $S+O(n^{7/4})$ 以内.

\begin{table}[!htb]\centering
\cnentablecaption{不同实数操作下的全输出排序时间界}{Time bounds for full-output sorting under different operations on real inputs}
\label{zh-tab:1}\papertabletype\setlength{\tabcolsep}{3pt}
\begin{tabular*}{\paperdisplaywidth}{@{\hspace{4pt}\extracolsep{\fill}}llll@{\hspace{4pt}}}\toprule
方法 & 对实数输入的操作 & 时间保证 & 时间上界 \\\midrule
堆归并 & 成对和比较 & 最坏时间 & $O(N\log n)$\\
Steiger 与 Streinu\upcite{r3} & 成对和比较 & 最坏时间 & $O(N\log n)$\\
Turkcan\upcite{turkcan} & 四则运算与比较 & 最坏时间 & $O(N\log n/\sqrt{\log\log n})$\\
Zamir\upcite{zamir} & 常数项加和比较 & 期望与高概率 & $O(N\log\log n)$\\
平衡行归并 & 成对和比较 & 最坏时间 & $O(N[1+\log_2(1+S/n)])$\\
等式森林与核指纹 & 成对和比较 & 期望与高概率 & $O(N+S\log n)$\\
\bottomrule\end{tabular*}
\papertabnote{森林算法用常数个独立副本即可获得任意固定指数的高概率保证. 这里 $N=n^2$，$S=|X+Y|$.}
\end{table}

\Needspace{5\baselineskip}
估计收尾排序的规模时，需要区分等式的条数与可合并的项数. 同一和值若出现 $m$ 次，便有 $\binom m2$ 条非平凡等式，而这个等值类至多可消去 $m-1$ 项. 我们按每条等式被抽中的概率赋权，再利用森林连通分量之间的关系估计样本还需补足的秩. 由此得到算法~2 的期望总时间 $O(N+S\log n)$ (定理~\ref{zh-thm:main}). 对任意固定的 $c>0$，用常数个独立副本交错执行即可将超出这一时间量级的概率降至 $n^{-c}$ 以内 (推论~\ref{zh-cor:tail}). 当 $S=O(N/\log n)$ 时，该界达到输出下界. 对所有 $S=o(N)$ 的输入，期望总时间均为 $o(N\log n)$.

例如 $S=\Theta(n^{3/2})$ 时，算法~2 只需期望 $\Theta(N)$ 时间. 例~1 将给出一族这样的输入，无论沿哪个方向分行，平衡行归并都需 $\Theta(N\log n)$ 时间. 若 $S=\Theta(N)$，本文的时间上界仍为 $O(N\log n)$.

第 2 节给出计算模型，第 3 节分析平衡行归并，第 4 节给出随机算法并证明上述时间界. 第 5 节考察两种方法在不同输入上的表现，第 6 节讨论一般输入和去随机化问题，第 7 节总结全文.
\FloatBarrier

\section{问题定义与计算模型}
\subsection{成对和比较与带下标输出}
\begin{definition}[$X+Y$ 的全输出排序]
给定两个长度均为 $n$ 的非降序实数数组 $X,Y$，按 $(X_i+Y_j,i,j)$ 的字典序输出全部 $N=n^2$ 个下标对 $(i,j)$，其中 $0\le i,j<n$.
\end{definition}

记 $S=|\{X_i+Y_j:0\le i,j<n\}|$. 把下标对 $(i,j)$ 称为一个格，称 $X_i+Y_j$ 为该格的和值. 在严格成对和比较模型中，算法已知 $n$，每次可以指定两个格，询问下列不等式是否成立
\begin{equation}\label{zh-eq:test}
             X_i+Y_j<X_k+Y_\ell\text{.}
\end{equation}
两个方向的答案均为否时，两格同值. 将 $j,\ell$ 都取为 0 即可比较 $X_i$ 与 $X_k$，同理可比较 $Y$ 中的任意两项. 下文的比较、相等判定和按和值排序都通过式~\eqref{zh-eq:test} 完成.

所有 $X_i$ 同时加上一个常数，比较结果不变，和值却随之平移. 因此纯比较算法以下标对表示各个和值. 需要写出数值时，按排好的下标对各做一次加法即可得到完整三元组，另需 $\Theta(N)$ 时间.

空输入返回空表，$n=1$ 时直接输出 $(0,0)$. 以下设 $n\ge2$，渐近估计中取 $\log x=\max\{1,\log_2 x\}$. 对每个固定输入，期望均取自算法内部的独立公平随机位.

\subsection{整数运算}
式~\eqref{zh-eq:test} 的一次查询耗时为常数. 与简化实数 RAM\upcite{r11} 相比，这里进一步限制了实数运算，算法只保存格的下标，通过查询获取次序信息. 下标、指针与有限域元素存放在字长为 $\Theta(\log n)$ 位的字 RAM 中，寻址、加减、比较、移位及按位运算均取单位代价. 同一程序适用于所有输入规模，构表、访存、随机位的生成与输出均计入总时间.

为在上述字操作下实现整数乘除，取基数
\[\beta = 2^{\max(1,\lfloor\log_{2}(n + 2)/8\rfloor)}\text{.}\]

用累加法逐行填乘法表，对每个单数位除数依次递增被除数并维护商和余数. 这样可在 $O(\beta^3)=o(N)$ 时间和空间内预建单数位乘法表、归一化移位表及两位数除以一位数的商表，供各子程序共用. 在上述偶基数 $\beta$ 下，先将除数归一化至首位不小于 $\beta/2$，再用部分被除数的高两位和除数首位查表，取所得商与 $\beta-1$ 的较小值作为估商. 由 Knuth\upcite{r12}第 4.3.1 节定理 B，每个商位至多向下修正两次. 本文的整数只占常数个 $\beta$ 进制位，因此多位乘法和带余除法各需常数次字操作.
对素数$p = \Theta(n^{2})$，扩展欧几里得求逆需$O(\log\, p)$次字操作. 以$2^{\lceil\log_{2}\, n\rceil}$为基数，常数趟稳定分发即可排定多项式有界整数键.

\subsection{用公平随机位均匀抽样}
每个独立公平随机位的生成费用为一个时间单位. 在网格中抽取一个格、在同值格中选取一项，或在素域中抽取一个元素，均可归结为下述抽样.
\Needspace{4\baselineskip}\begin{lemma}[公平随机位均匀整数抽样]

设$M \geq 1$可用常数个机器字表示. 仅使用单位代价的独立公平随机位即可在期望$O(\log\, M)$次位/字操作和$O(1)$空间内生成$\{ 0,\allowbreak 1,\allowbreak \ldots,\allowbreak M - 1\}$上的严格均匀随机整数.

\end{lemma}
\begin{paperproof}$M = 1$时确定性输出$0$. 否则令$k = \lceil\log_{2}\, M\rceil$，抽取$k$个独立公平随机位拼成整数$u \in \{ 0,\allowbreak \ldots,\allowbreak 2^{k} - 1\}$；若$u < M$则接受并返回，否则丢弃重试. 单次成功概率$M/2^{k} > 1/2$，期望尝试次数为$2^{k}/M < 2$，且每次复用同一常数个寄存器，故耗时为期望$O(k) = O(\log\, M)$，空间为$O(1)$.
\end{paperproof}

\FloatBarrier

\section{确定性平衡行归并}

\subsection{行块的归并}
把同一行中和值相等的项按列号串成下标链. 每条链对应一条记录，只需保存首尾指针. 比较两条记录时，取两条链的首个格比较和值. 归并相邻行块时，若左右两条记录的和值相等，只需将左链尾结点的后继指向右链的首结点，即可在常数时间内完成拼接.

\begin{paperalgorithm}{DeterministicRowTreeSort}{zh-alg:rowmerge}
\noindent\textbf{输入}\quad 数组长度 $n$ 和式~\eqref{zh-eq:test} 的比较接口. \quad\textbf{输出}\quad 按 $(X_i+Y_j,i,j)$ 的字典序排定的全部下标对. \par\nopagebreak
\begin{algorithmic}[1]\paperlinenumbers
\FOR{$i=0,\ldots,n-1$}
\STATE 按列号递增扫描第 $i$ 行，把连续同值项的下标对接成链，将记录 $(\mathrm{head},\mathrm{tail})$ 写入第 $i$ 行的记录表.
\ENDFOR
\STATE 把各行记录表作为叶结点.
\WHILE{本层仍有多个行块}
\FOR{从左到右依次配成的每一对相邻行块}
\WHILE{两表均有未读记录}
\IF{两表头和值相等}
\STATE 将左链尾接到右链首，在父表中追加 $(\mathrm{head}_{L},\mathrm{tail}_{R})$，两表各前进一步.
\ELSE
\STATE 将和值较小的表头追加到父表，只推进相应的指针.
\ENDIF
\ENDWHILE
\STATE 将未读记录依次追加到父表.
\ENDFOR
\STATE 若有未配对的行块，将其记录表直接传至下一层. 释放已归并的子表，保留下标链.
\ENDWHILE
\FOR{根表中的每条记录 (按和值递增)}
\STATE 沿下标链依次输出 $(i,j)$.
\ENDFOR
\end{algorithmic}
\end{paperalgorithm}
\FloatBarrier

\subsection{按和值出现的行数与和集大小估计时间}
\Needspace{4\baselineskip}\begin{theorem}[确定性平衡行归并上界]\label{zh-thm:row}

记 $r_v$ 为和矩阵中至少包含一次和值$v$的行数，$S$为不同和值总数. 算法~1按定义~1 的次序输出全部下标对，工作空间为$O(N)$，最坏总时间有如下两个上界

\[O\left( N + \sum_{v}{r_{v}\,\log(n/r_{v})} \right)\quad\text{与}\quad O\left( N\lbrack 1 + \log_{2}(1 + S/n)\rbrack \right)\text{.}\]

$S=O(n)$ 时，结合写出全部 $N$ 项的 $\Omega(N)$ 下界，最坏总时间为 $\Theta(N)$. 即使 $S=n^{1+o(1)}$，总时间仍为 $o(N\log n)$.

\end{theorem}
\begin{paperproof}每行和值非降，叶表中同值项的下标链按列号递增. 归并时，左块的行号都小于右块，同值记录按左链在前拼接便能保持 $(i,j)$ 的字典序，故根表按和值递增逐链输出即得全序.

建叶和输出各遍历 $N$ 个下标结点一次. 父表按两子表的实际记录总数预留容量，未用区域无须清零，落单表只移交指针. 每层费用因此至多与行块数和实际读入的记录数之和成正比，逐层释放子表后，连同下标链共用 $O(N)$ 空间.

从叶层向上数，第 $\ell$ 层有 $b_\ell=\lceil n/2^\ell\rceil$ 个非空行块. 和值 $v$ 出现在 $r_v$ 行中，在该层至多占 $\min(r_v,b_\ell)$ 条记录. 令 $j_v=\lceil\log_2(n/r_v)\rceil$. 直到第 $j_v$ 层，每层按 $r_v$ 条计，此后的各层按行块数计. 由于 $b_\ell\le 2n/2^\ell$，有
\[
 \sum_{\ell=0}^{\lceil\log_2 n\rceil}\min(r_v,b_\ell)
 \le (j_v+1)r_v+2n\sum_{\ell>j_v}2^{-\ell}
 \le (j_v+3)r_v.
\]
各行块数之和为 $O(n)$，对各和值求和并计入建叶与输出，即得第一界.

\Needspace{5\baselineskip}
也可以直接逐层求和. 每个行块内不同记录的和值互异，第 $\ell$ 层至多有 $\min(N,b_\ell S)$ 条记录. 令 $\ell_0=\lceil\log_2(1+S/n)\rceil$. 计至第 $\ell_0$ 层，记录总数至多为 $(\ell_0+1)N$. 此后各层由 $b_\ell\le 2n/2^\ell$ 可得
\[
   \sum_{\ell=\ell_0+1}^{\lceil\log_2 n\rceil}b_\ell S
   \le 2nS\sum_{\ell>\ell_0}2^{-\ell}=2nS\,2^{-\ell_0}<2N\text{.}
\]
两段合计即得第二个上界.
\end{paperproof}

\Needspace{9\baselineskip}
\subsection{未知离群坐标}
两个数组各有少量坐标远离其余各项时，不同和值数可能大幅增加. 这些坐标影响的格数却有直接的上界，可以单独计入归并开销.

\Needspace{4\baselineskip}\begin{corollary}[未知离群坐标容错]\label{zh-cor:outlier}

从 $X$ 与 $Y$ 中各删去至多 $k$ 个坐标，记剩余子阵的不同和值数为 $S_0$. 对任意这样的删去方案，算法~1 的确定性总时间均满足

\[O\left( N\lbrack 1 + \log_{2}(1 + S_{0}/n)\rbrack + kn\,\log\, n \right)\text{.}\]

算法无需预知 $k$ 或离群位置. 只要存在一种删去方案使 $S_0=O(n)$ 且 $k=O(n/\log n)$，结合写出全部 $N$ 项所需的 $\Omega(N)$ 时间，最坏总时间即为 $\Theta(N)$.

\end{corollary}
\begin{paperproof}只要下标链中有一个格来自保留子阵，这条记录的和值就属于该子阵的和集. 因此在第$\ell$层，每个行块至多有$S_{0}$条这样的记录，整层至多有$\min(N,\lceil n/2^{\ell}\rceil S_{0})$条. 按定理~1 的方法逐层求和，得到上界中的第一项.
其余记录的下标链只含被删行或被删列中的格. 这样的格总共至多有$2kn$个，同一层中各条下标链又互不相交，因此每层至多增加$2kn$条记录. 对全部$O(\log\, n)$层求和便得到第二项.
\end{paperproof}

\FloatBarrier

\section{利用部分行列中的等式压缩排序规模}

平衡行归并能否及早合并同值格，取决于这些格在矩阵中的位置. 下面先考察交换两轴对归并开销的影响，再将这一构造对称化.

\begin{example}[分行方向与平衡行归并的下界]
令 $n=4^k$ ($k\ge1$ 为整数)，取 $g=\sqrt n,\ X_i=i,\ Y_j=gj$，和集为长度 $n+g(n-1)$ 的整数区间. 按 $X$ 分行，连续 $g$ 个行号模 $g$ 互异，前 $\log_2 g$ 层各读 $N$ 条记录. 按 $Y$ 分行，连续 $b$ 行的和值构成长度为 $n+g(b-1)$ 的区间，各层上界 $N/b+ng$ 对 $b=1,2,4,\ldots,n$ 求和为 $O(N+ng\log n)=O(N)$，按原行主序分入各秩桶也只需线性时间.

将两类坐标同时放入两轴. 取 $m=4^k,\ n=2m,\ g=\sqrt m,\ \tau=4m^2$，令 $X=Y$ 为 $\{0,\ldots,m-1\}\cup\{\tau+gj:0\le j<m\}$ 的递增排列. 两段自和各有 $2m-1$ 种，交叉和有 $m+g(m-1)$ 种，三者不交，故 $S=5m-2+g(m-1)=\Theta(n^{3/2})$. 在前 $m$ 行中，任取至多 $g$ 个连续行号，它们模 $g$ 互异，与后 $m$ 列相配时块内和值互异. 前 $\log_2 g$ 层各至少处理 $m^2=N/4$ 条记录，由于 $X=Y$，算法~1 沿任一方向分行都需 $\Omega(N\log n)$ 时间.
\end{example}

例~1 中，同值格分散在不同的行块，要到归并树的较高层才会相遇. 若预先选取几行几列，一起排定这些格的次序，就有机会在排序前发现相距较远的同值格. Turkcan\upcite{turkcan} 也将部分行列排序，用以确定分块的中心. 这里所用的是排好序后相邻格之间的等式.

\subsection{从多轮合并到一次抽样}
假设最后留下 $R$ 个代表. 其中至少有 $S$ 个必须保留，若能使 $\E(R-S)=O(N/\log n)$，多出的代表即使逐个参加比较排序，所增加的期望时间也只有 $O(N)$. 这给出了选择等式的目标.

随机抽取一对同值格，就得到四个坐标之间的一条线性关系. 等式只涉及至多 $2n$ 个坐标，所以独立的约束也至多有 $2n$ 条. 但抽取 $O(n)$ 条等式时，有些常见的关系可能反复被抽到. 仅凭列数来估计新抽到的等式不在已有行空间中的概率，只能得到常数量级的上界.

我们先从部分行列中选出一组等式，使余下的大部分等式所能增加的秩远小于列数. 随机抽样于是只需补足这部分秩. 衡量被遗漏的等式时，我们给每条等式赋予与其抽样概率成正比的权重. 第~\ref{zh-sec:rank} 节估计秩的增量，第~\ref{zh-sec:weight} 节给出其余例外等式的总权重上界.

\subsection{格向量与等式森林}\label{zh-sec:partial}

分别扫描 $X,Y$，将每段相同坐标缩为一项，记原下标到新位置的映射为 $\xi,\eta$. 给去重后的行和列分别赋予标签，记两组标签为 $U,V$，即使两轴出现同一个实数，也给它们不同的标签. 令
\[
  a=|U|,\quad b=|V|,\quad d=a+b\le 2n,\quad
  \G=U\times V,\quad P=ab\le N\text{.}
\]
给格按行主序编号. 每个标签保留一个原下标，因而仍可按式~\eqref{zh-eq:test} 比较 $\G$ 中任意两格. 记格 $z=(i,j)$ 的和值为 $s(z)$，以 $C_s$ 表示和值为 $s$ 的全体格，$m_s=|C_s|$. 由于去重后各行、各列都严格递增，$C_s$ 中任意两个不同的格既不同行也不同列.

以 $U$ 和 $V$ 中的标签依次作为列标，记 $\mathbf e_i$ 为标签 $i$ 对应的单位行向量. 定义格 $z=(i,j)$ 的\mbox{\textbf{格向量}}为
\[
                        \vz=\mathbf e_i+\mathbf e_j\in\mathbb Z^d\text{.}
\]
\Needspace{4\baselineskip}
将各标签的真实坐标按列标顺序排成向量 $x$，则 $\vz x=s(z)$. 每对同值格 $z,w$ 给出一条齐次方程 $(\vz-\vw)x=0$. 当 $z\ne w$ 时，这条方程的系数行恰有四个非零项，两个为 $1$，两个为 $-1$. 以下称 $\vz-\vw$ 为差行，存入矩阵时统一将编号较小的格放在前面.

\proofguide{选取行列}取 $T=2^{\lceil(\log_2 n)/4\rceil}$，以概率 $1/T$ 独立标记每个标签，记标记集为 $F$. 按行号递增的顺序，若该行已标记，便按列号依次列出整行，否则只列出标记列上的格. 所得格集 $\G_F$ 恰由至少一端被标记的格组成. 每个格列入的概率为 $2/T-1/T^2$，故
\begin{equation}\label{zh-eq:partial}
             \E|\G_F|=P(2/T-1/T^2)\text{.}
\end{equation}
将 $\G_F$ 按和值稳定排序，同一和值的格便排在一起.

\proofguide{选取等式}以未标记的标签和一个公共顶点 $\star$ 为顶点集. 对 $\G_F$ 中的每个格 $z$，若只有一端被标记，令 $g(z)$ 为另一端的标签，若两端都被标记，令 $g(z)=\star$. 对排序后的每个等值段，取段首格 $w$，依次考察其余各格 $z$. 每当 $g(z)$ 与 $g(w)$ 尚未连通，就在二者之间连一条边，并把段首格与当前格的差行 $\vw-\vz$ 存入矩阵 $B$.

每加一条边，连通分量就减少一个，因而所得森林至多有 $d$ 条边. 处理完一个等值段后，该段各格对应的顶点均已连通. 例如，在图~\ref{zh-fig:equalities} 中标记 $X_1$ 和 $Y_1$，和值为 1 的两个格连起 $X_0,Y_0$，和值为 4 的两个格连起 $X_2,Y_2$. 令 $x_i,y_j$ 分别表示这两轴上各个标签所对应的未知量. 两条边在矩阵 $B$ 中保留的方程为
\[
       x_0+y_1=x_1+y_0,\qquad x_1+y_2=x_2+y_1\text{.}
\]
将这两式相加，就有 $x_0+y_2=x_2+y_0$. 虽然图中虚线两端的格都没有参加这次排序，给它们分配的指纹却必然相同.

\subsection{同值格抽样与指纹分组}\label{zh-sec:batch}

在整个 $\G$ 中均匀抽取一格 $z$，再从 $C_{s(z)}$ 中均匀抽取一格 $w$，允许 $w=z$. 独立重复 $d$ 次，抽样与标记互相独立. 全部 $d$ 对格合称一批. 将抽得的差行与 $B$ 合在一起，删去零行及重复行，所得矩阵 $A$ 至多有 $2d$ 行.

寻找 $C_{s(z)}$ 时，从网格右上角开始比较. 当前和值偏小，所在行余下的格也都偏小，故向下走一步. 当前和值偏大，则向左走一步. 相等时记下该格，再同时向下、向左各走一步，因为当前行与列中都不会有第二个同值格. 每次这样扫描至多访问 $d$ 个格. 将抽得的 $z$ 按和值排序后，同值的格可共用一次扫描，每次仍独立抽取 $w$.

在素域 $\Fp$ 上取一个满足 $Af=0$ 的列向量 $f$. 对格 $z=(i,j)$，以
\[
                \vz f=(f_i+f_j)\bmod p
\]
作为它的一个指纹分量. 只要 $\vz-\vw$ 属于 $A$ 在该域上的行空间，$z,w$ 的这个分量就相同. 这样，一次计算核向量便可同时利用样本等式及其线性组合.

指纹相同的格还须比较和值. 一组内的格只需逐一与组首比较. 若所有组中各格都与本组组首同值，便可每组保留一个代表. 若有一组混入了不同和值的格，则独立地再取素数和核向量，用新分量细分原来的组. 整个过程共用同一个 $A$，最多取八个分量.

\begin{paperalgorithm}{ForestKernelSort}{zh-alg:fingerprint}
\noindent\textbf{输入}\quad 数组长度 $n$ 和式~\eqref{zh-eq:test} 的比较接口.
\quad\textbf{输出}\quad 按 $(X_i+Y_j,i,j)$ 的字典序排定的全部下标对.\par\nopagebreak
\begin{algorithmic}[1]\paperlinenumbers
\STATE 两轴分别去重，保存 $\xi,\eta$，令 $d=|U|+|V|$，$T=2^{\lceil(\log_2 n)/4\rceil}$.
\STATE 独立地以概率 $1/T$ 标记各行、列，按和值稳定排列 $\G_F$ 中的格，初始化空森林和空矩阵 $B$.
\FOR{每个等值段中除段首 $w$ 外的各格 $z$}
  \IF{$g(z)$ 与 $g(w)$ 分属不同连通分量}
     \STATE 连接 $g(z),g(w)$，将差行 $\vw-\vz$ 加入 $B$.
  \ENDIF
\ENDFOR
\STATE 置 $A\gets B$.
\FOR{$k=1,\ldots,d$}
  \STATE 从 $\G$ 均匀抽取 $z$，阶梯扫描列出 $C_{s(z)}$，从中均匀抽取 $w$，按编号从小到大取两格的差行加入 $A$.
\ENDFOR
\STATE 删去 $A$ 中的零行及重复行. 各格初始以自身为代表，指纹置空.
\STATE 令 $H=2^{\max\{7,\,2(1+\lfloor\log_2 n\rfloor)\}}$.
\FOR{$h=1,\ldots,8$}
  \STATE 从 $[H,2H)$ 内的所有素数中独立均匀抽取 $p$ (有放回)，调用算法~\ref{zh-alg:kernel} 求 $f\in\ker_{\Fp} A$.
  \STATE 给每个格 $z$ 的指纹追加分量 $\vz f\bmod p$，按新分量稳定地做基数排序.
  \STATE 将前 $h$ 个分量相同的连续项划为一组，逐组比较各格与组首的和值.
  \IF{所有组均通过核验}
    \STATE 各格以本组编号最小的格为代表，结束指纹分组.
  \ENDIF
\ENDFOR
\STATE 按和值排序全部代表，给不同的和值依次编号，同值代表取相同的秩.
\FOR{每个原下标对 $(i,j)$ (按行号递增，同行按列号递增)}
  \STATE 找到格 $(\xi[i],\eta[j])$ 的代表，将 $(i,j)$ 追加到该代表的秩所对应的桶尾.
\ENDFOR
\STATE 依次输出各桶中的下标对.
\end{algorithmic}
\end{paperalgorithm}

若八次核验均未通过，算法~\ref{zh-alg:fingerprint} 保留全部 $P$ 个格. 无论在哪一步结束分组，同值格都可能分属几个组. 为估计最后还要排序多少项，先考察另抽一对同值格时，其差行有多大概率落在 $A$ 的行空间之外.
\FloatBarrier

\subsection{森林约束与样本的增量秩}\label{zh-sec:rank}

固定标记集 $F$ 和素数 $p$. 为了看清森林中一条边对等式的作用，先把所有标记坐标暂时置零. 这时，$\G_F$ 中的格只剩一个未标记的坐标，或两端都已置零. 一条边所对应的四项等式便化成两个坐标相等，或一个坐标等于零.

借鉴 Dvir 等\upcite{dsw} 以连通分量估计投影后维数的做法，令 $W$ 为森林行与标记标签的单位向量共同张成的子空间，即
\[
        W=\rowsp_{\Fp}(B)+\operatorname{span}_{\Fp}\{\mathbf e_i:i\in F\}\text{.}
\]
用横线表示模 $W$ 后在商空间中的像，并令 $\overline{\mathbf e}_{\star}=0$. 对每个列入的格 $z$，有 $\overline{\mathbf v}_z=\overline{\mathbf e}_{g(z)}$. 森林中的边使同一连通分量内各顶点的单位向量有相同的像. 以下把标记标签也归入 $\star$ 所在的分量，记为 $D_\star$. 取商只用于估计秩，矩阵 $B$ 中保存的仍是完整的四项等式.

\begin{figure}[!htb]
\centering
\begin{tikzpicture}[x=1cm,y=1cm,font=\small,
  vert/.style={circle,draw=teal,fill=teal!6,minimum size=6.3mm,inner sep=0pt},
  edge/.style={draw=teal,line width=.9pt},lab/.style={fill=white,inner sep=1.1pt,font=\footnotesize}]
\begin{scope}[x=.70cm,y=.66cm]
 \fill[teal!12] (0,3) rectangle (5,5);
 \fill[teal!12] (0,0) rectangle (1,3);
 \fill[teal!23] (0,3) rectangle (1,5);
 \draw[gridline,thin,step=1] (0,0) grid (5,5);
 \foreach \i/\a in {0/0,1/1,2/3,3/4,4/7}{
   \node at (-.48,4.5-\i) {$X_{\i}$};
   \node at (.5+\i,5.48) {$Y_{\i}$};
   \foreach \j/\b in {0/0,1/1,2/3,3/4,4/7}{
    \pgfmathtruncatemacro{\val}{\a+\b}
    \node at (.5+\j,4.5-\i) {$\val$};
   }
 }
 \foreach \i/\j in {2/4,4/2}{\draw[orange,line width=1pt,rounded corners=2pt] (\j+.06,4-\i+.06) rectangle (\j+.94,5-\i-.06);}
 \draw[teal,line width=1pt] (0,0)--(1,0)--(1,3)--(5,3)--(5,5)--(0,5)--cycle;
\end{scope}
\draw[gridline] (4.06,-.05)--(4.06,3.7);
\draw[gridline] (9.1,-.05)--(9.1,3.7);
\foreach \a/\b in {4.85/8.27}{
  \draw[edge] (\a,3.22)--node[lab]{1}(\b,3.22);
  \node[vert] at (\a,3.22) {$\star$};
  \node[vert] at (\b,3.22) {$Y_1$};
  \draw[edge] (\a,1.80)--node[lab]{3}(6.02,1.80)--node[lab]{4}(7.13,1.80)--node[lab]{4}(\b,1.80);
  \node[vert] at (\a,1.80) {$X_2$};
  \node[vert] at (6.02,1.80) {$Y_2$};
  \node[vert] at (7.13,1.80) {$Y_3$};
  \node[vert] at (\b,1.80) {$X_3$};
  \draw[edge] (\a,.38)--node[lab]{7}(\b,.38);
  \node[vert] at (\a,.38) {$X_4$};
  \node[vert] at (\b,.38) {$Y_4$};
}
\node[align=center] at (11.60,3.21) {$\overline{\mathbf e}_{Y_1}=0$};
\node at (11.60,2.43) {$\overline{\mathbf e}_{X_2}=\overline{\mathbf e}_{Y_2}=u$};
\node at (11.60,1.78) {$\overline{\mathbf e}_{X_4}=\overline{\mathbf e}_{Y_4}=v$};
\draw[orange!65] (9.70,1.30)--(13.48,1.30);
\node[black] at (11.60,.84) {$\overline{\mathbf v}_{(2,4)}=u+v$};
\node[black] at (11.60,.27) {$\overline{\mathbf v}_{(4,2)}=v+u$};
\node at (1.61,-.59) {\lang{(a) Marked rows and column}{(a) 标记的行与列}};
\node at (6.55,-.59) {\lang{(b) Forest edges by sum}{(b) 森林及各边对应的和值}};
\node at (11.60,-.59) {\lang{(c) Cancellation in the quotient}{(c) 商空间中的抵消}};
\end{tikzpicture}
\cnenfigcaption{由标记行列构造森林. 两个方框内的格均未参加初次排序.}{Building the forest. Neither outlined cell belongs to the initial sort.}
\label{zh-fig:forest}
\end{figure}

图~\ref{zh-fig:forest} 中取 $X=Y=(0,1,3,4,7)$，标记 $X_0,X_1,Y_0$，下标从 0 开始. 和值为 4 的四个格中，$(2,1)$ 不在标记行列上. 参加初次排序的三个格为 $(0,3),(1,2),(3,0)$，它们的未标记端分别为 $Y_3,Y_2,X_3$. 因此以 $Y_3$ 为起点连出两条边. 和值为 3 的等式还连起 $X_2,Y_2$. 记这个分量中单位向量的像为 $u$，记 $X_4,Y_4$ 所在分量对应的像为 $v$. 于是图中两个方框所示格的差行在商空间中的像为 $(u+v)-(v+u)=0$.

考察任一非平凡等式 $s(z)=s(w)$. 若一个分量在等号两侧各出现一次，则它在差行中对应的两项恰好抵消. 我们将 $D_\star$ 以外含少于 $T$ 个标签的分量称为小分量，并把以下两种等式列为例外.

\paperstep{2.1em}{1.}{某个标签 $v$ 不在 $D_\star$ 中，且与等号另一侧的两个标签都不连通. 称 $v$ 为这条等式的见证.}
\paperstep{2.1em}{2.}{某个小分量含有这条等式的四个标签中的至少三个.}

两类例外可以重合. 其余等式称为普通等式，零差行也归入此类. 记 $\delta(F)$ 为按第~\ref{zh-sec:batch} 节的规则抽到例外等式的概率.

\begin{lemma}[增量秩与抽样]\label{zh-lem:rank}
在任一素域上，将全部普通等式的差行加入 $B$，秩至多增加 $r(F)=|F|+\lfloor d/T\rfloor$. 在构造 $A$ 的 $d$ 次抽样之外，按同一规则再独立抽取一条差行 $c$，则
\begin{equation}\label{zh-eq:coverage}
    \Pr[c\notin\rowsp_{\Fp}(A)\mid F,p]\le \delta(F)+\frac{r(F)}{d+1}\text{.}
\end{equation}
\end{lemma}

\begin{paperproof}
零差行不影响秩. 对任一非平凡的普通等式，其中出现的每个小分量都在等号两侧各出现一次. 否则，若它只出现在一侧，就有第一类例外，若它出现三次或四次，则有第二类例外. 因而在商空间中，小分量的贡献全部抵消，$D_\star$ 的贡献为零. 剩下的每个分量至少含 $T$ 个标签，各贡献至多一个维数，合计至多 $\lfloor d/T\rfloor$ 维. 将取商时一并去掉的 $|F|$ 个单位向量计入，得到所述增量秩界.

把 $d+1$ 次抽样所得的差行按原次序排在 $B$ 下方. 在普通差行中，标出所有删去该行便会使整个矩阵降秩的位置. 这些行在模 $B$ 的行空间所得的商空间中线性无关，否则其中一行可以由 $B$ 和其余各行表示. 因此标出的位置至多有 $r(F)$ 个. 给定 $F,p$ 后，各次抽样独立同分布，依可交换性\upcite{r13}，最后一个位置被标出的概率至多为 $r(F)/(d+1)$. 再加上最后一条等式属于例外的概率，即得式~\eqref{zh-eq:coverage}. 这里的概率对前 $d$ 次抽样和最后一次抽样一并计算.
\end{paperproof}

若直接以列数 $d$ 估计秩的增量，式~\eqref{zh-eq:coverage} 中的分数就会变为 $d/(d+1)$，随 $n$ 增长未必趋于零. 引入森林后，由 $\E |F|=d/T$ 可知，式~\eqref{zh-eq:coverage} 右端第二项的期望小于 $2/T$. 下面估计第一项. 同一和值出现得越多，它对应的等式也越多，但抽到其中某一条特定等式的机会反而越小.

\subsection{例外等式的加权计数}\label{zh-sec:weight}

对于和值为 $s$ 的两个不同格 $z,w$，将两种抽取顺序的概率相加，得到 $2/(Pm_s)$. 以下不区分等式两边的次序，给这条等式 $e$ 赋权 $w_e=2/m_s$. 由于 $m_s\ge 2$，每条非平凡等式的权重至多为 1. 对同一和值的全部等式求和，恰有 $\binom{m_s}{2}\cdot 2/m_s=m_s-1$，等于这个等值类中可消去的代表数. 全部例外等式的权重之和则为 $P\delta(F)$.

\begin{lemma}[例外等式的总权重]\label{zh-lem:weight}
每个标签以概率 $1/T$ 独立标记时，有
\begin{equation}\label{zh-eq:weight}
                   P\,\E_F\delta(F)\le 3dT^3+\frac{dT^2}{4}\text{.}
\end{equation}
\end{lemma}
\begin{paperproof}
\proofguide{第一类例外}固定一个见证 $v$. 把含 $v$ 的格写在左边，并用标签代指相应的坐标值，这条等式就唯一地写成
\[
                        v+\alpha=u+\beta\text{，}
\]
其中 $u$ 与 $v$ 同轴，$\alpha,\beta$ 在另一轴上. 记 $D_e=\{\alpha,u,\beta\}$. 若把 $D_e$ 中的标签全部加入标记集 $F$，则左侧的格对应 $v$，右侧的格对应 $\star$，二者在新森林中必定连通. 我们把 $(F,e)$ 映到 $G=F\cup D_e$，固定 $v,G$，把具有这种原像的等式称为候选等式.

\proofguide{候选等式的交叉关系}两条候选等式 $e_i,e_j$ 若有 $\alpha_i\ne\alpha_j$，则必有
\begin{equation}\label{zh-eq:cross}
               \alpha_i=\beta_j\quad\text{或}\quad\alpha_j=\beta_i\text{.}
\end{equation}
假设这两个等式都不成立. 此时 $D_{e_i},D_{e_j}$ 只能在 $u_i=u_j$ 或 $\beta_i=\beta_j$ 处相交. 若两处都相交，则 $\alpha_i=\alpha_j$. 取一个标记集 $F_i$，使 $v$ 在 $F_i$ 下见证 $e_i$ 且 $F_i\cup D_{e_i}=G$. 因 $D_{e_j}\subseteq G$，$D_{e_j}\setminus D_{e_i}$ 中的标签都已标记. 若 $D_{e_j}$ 的三个标签都已标记，$e_j$ 使 $v$ 与 $\star$ 连通. 若还剩一个未标记的标签，它只能是两式共有的 $u_i$ 或 $\beta_i$，此时 $e_j$ 使 $v$ 与这个标签连通. 两种情形都与 $v$ 见证 $e_i$ 矛盾，故式~\eqref{zh-eq:cross} 成立.

\proofguide{固定 $v,G$ 后的总权重}按 $\alpha$ 对候选等式分组. 同一组的和值 $s=v+\alpha$ 已定，右侧至多有 $m_s-1$ 种选法，因而每组总权重至多为 $2(m_s-1)/m_s<2$. 任取两组，式~\eqref{zh-eq:cross} 要求其中至少一组的所有 $\beta$ 都等于另一组的 $\alpha$，否则各取一条不满足此条件的等式便得到矛盾. 固定 $v,\alpha,\beta$ 后 $u$ 唯一确定，所以这一组只有一条等式. 由于该式的 $\beta$ 已定，与这一组配对的另一组也就唯一确定.

设共有 $h$ 组，其中 $t$ 组只含一条等式. 对每对组，任选一个符合上述条件的单条等式作为代表. 两对不同的组不会选中同一条等式，因此 $\binom h2\le t\le h$. 于是 $h\le3$，给定 $v,G$ 时的候选总权重满足
\[
                   \sum_e w_e\le 2(h-t)+t\le 2h-\binom h2\le 3\text{.}
\]

\Needspace{5\baselineskip}
\proofguide{原像的概率}记 $\mu(F)$ 为恰好标记集合 $F$ 的概率. 对给定的 $G,e$，原像只能是 $F=G\setminus J$，其中 $J\subseteq D_e$. 将一个标记标签改为未标记，概率便变为原来的 $T-1$ 倍，故
\[
   \sum_{F:\,F\cup D_e=G}\mu(F)
   \le \mu(G)\sum_{J\subseteq D_e}(T-1)^{|J|}
   =T^3\mu(G)\text{.}
\]
乘以 $w_e$，先对 $G$ 的所有候选等式求和，再对 $G$ 求和，固定 $v$ 所见证的等式的期望总权重至多为 $3T^3$. 同一条等式可以有多个见证. 对每个实际见证各计一次，每条第一类例外至少计一次，于是总权重的期望至多为 $3dT^3$.

\Needspace{7\baselineskip}
\proofguide{第二类例外}设一个小分量在两轴上分别含有 $x,y$ 个标签，$c=x+y\ge3$. 从中选出同一轴上的两个标签和另一轴上的一个标签. 指定单个标签与前两个标签中的哪一个同侧，第四个坐标值就已确定，而该轴上的各坐标互异. 因此这样的等式条数至多为
\[
                 2\binom x2y+2\binom y2x=xy(c-2)\le cT^2/4\text{.}
\]
每条权重至多为 1，对所有小分量求和至多为 $dT^2/4$. 两类上界相加即得式~\eqref{zh-eq:weight}.
\end{paperproof}

\begin{example}[候选总权重可以达到 3]\label{zh-ex:tight}
取 $X=(-1,0,2)$、$Y=(0,1,2)$，本例用坐标值作下标. 令 $v=X_0$，$G$ 包含除 $v$ 外的所有标签. 考察
\[
 X_0+Y_0=X_{-1}+Y_1,\qquad
 X_0+Y_1=X_{-1}+Y_2,\qquad
 X_0+Y_2=X_2+Y_0.
\]
对其中每条等式 $e$，分别取 $F=G\setminus D_e$. 三种标记集依次为
$\{X_2,Y_2\}$、$\{X_2,Y_0\}$ 和 $\{X_{-1},Y_1\}$.
在相应的森林中，$v$ 均不与 $\star$ 及等号右侧的标签连通，故三式都是候选. 三个和值各出现两次，每条等式的权重均为 1.
\end{example}

\subsection{稀疏有限域核采样}\label{zh-sec:kernel}

用 $A$ 构造指纹时，任选一个核向量就能保留行空间中已有的等式. 要让不同和值的格尽可能分开，还需控制核向量的分布. 这里采用 Wiedemann 的标量 Krylov 递推\upcite{r14} 和双边对角预处理\upcite{r15}，构造到核空间的投影，再将独立均匀向量投影到核中. Fischer 与 Schmidt\upcite{fs} 的定理 4.1 处理一般的稀疏相容方程组，要求域的大小超过方程数的四次方. 这里最多有 $2d$ 条四项齐次方程，取 $p=\Theta(n^2)$ 即可得到下述概率界.

\Needspace{6\baselineskip}
\begin{lemma}[核向量的抽取与核验]\label{zh-lem:kernel}
设 $A$ 有 $d$ 列、$r'\le 2d$ 条非零差行，$H=2^{\max\{7,\,2(1+\lfloor\log_2 n\rfloor)\}}$. 在 $[H,2H)$ 中均匀抽取素数 $p$ 的期望时间为 $O(n\log n)$. 给定 $A,p$，可在期望 $O(d^2+d\log p)$ 时间内返回满足 $Af=0$ 的 $f\in\Fp^d$. 存在概率至少为 $1-4d/p$ 的事件，使得在该事件下，$f$ 在 $\ker_{\Fp}A$ 上均匀分布. 除共享整数表外，抽素数和求核向量分别用 $O(1)$ 和 $O(d+r')$ 空间.
\end{lemma}
\begin{paperalgorithm}[A,p]{SparseKernelVector}{zh-alg:kernel}
\noindent\textbf{输入}\quad $r'\times d$ 稀疏矩阵 $A$ 与素数 $p$. \quad\textbf{输出}\quad 经核验的核向量 $f\in\Fp^d$.\par\nopagebreak
\begin{algorithmic}[1]\paperlinenumbers
\IF{$A$ 没有非零行}
 \STATE 从 $\Fp^d$ 均匀抽取一个向量并返回.
\ENDIF
\STATE 分别独立均匀抽取对角阵 $D_1,D_2$ 的各对角元，令 $M=D_2A^\top D_1A$.
\STATE 独立均匀地抽取 $u,\omega\in\Fp^d$，置 $y=\omega$.
\FOR{$j=0,\ldots,2d-1$}
 \STATE 记 $s_j=u^\top y$. 若 $j+1<2d$，则按因子依次计算 $y\gets My$.
\ENDFOR
\STATE 用 Berlekamp--Massey 算法求 $s_0,\ldots,s_{2d-1}$ 的最短递推阶数 $\ell$ 和连接多项式 $C(t)$.
\STATE 令 $\widehat m(t)=t^\ell C(1/t)$.
\IF{$\widehat m(0)\ne0$ 或 $\widehat m$ 的一次项系数为零}
 \STATE 返回零向量.
\ENDIF
\STATE 另取独立均匀向量 $\omega'\in\Fp^d$，令 $\widehat h(t)=\widehat m(t)/t$.
\STATE 用 Horner 法计算 $f=\widehat h(M)\omega'/\widehat h(0)$.
\STATE 若 $Af=0$，则返回 $f$，否则返回零向量.
\end{algorithmic}
\end{paperalgorithm}

\begin{paperproof}\proofguide{素数抽取}因 $H$ 是 2 的幂，从 $[H,2H)$ 中均匀抽取一个奇数只需 $\log_2(H/2)$ 个公平随机位. 对每个候选数 $q$ 依次试除至 $\lfloor\sqrt q\rfloor$ 需 $O(n)$ 步. 由素数定理，候选中素数的比例为 $\Omega(1/\log n)$，找到一个素数平均需试 $O(\log n)$ 次，共用 $O(n\log n)$ 期望字操作.

\proofguide{双边预处理保核}若 $A$ 没有非零行，整个向量空间都是它的核，按引理~1 均匀抽取$f \in \mathbb{F}_{p}^{d}$即可，期望时间为$O(d\,\log\, p) = o(N)$. 以下设$A$非空，记$\rho = {\operatorname{rank}}_{\mathbb{F}_{p}}(A)$. 矩阵$A$的每一行都形如$\mathbf{v}_{(i,j)} - \mathbf{v}_{(i',j')} = (\mathbf{e}_{i} - \mathbf{e}_{i'}) + (\mathbf{e}_{j} - \mathbf{e}_{j'})$.

\Needspace{5\baselineskip}
由此可知非零向量
\[w_0=\Bigl(\underbrace{1,\ldots,1}_{a},\quad\underbrace{-1,\ldots,-1}_{b}\Bigr)^{\top}\in\mathbb{F}_{p}^{d}\]
与每一差行正交，故 $Aw_0=0$，$\rho\le d-1$. 非零差行含有 $\pm1$ 系数，在奇素域上仍非零，故 $\rho\ge1$.

分别独立均匀地抽取对角线上各元素，得到两个对角阵$D_{1} \in \mathbb{F}_{p}^{r' \times r'}$和$D_{2} \in \mathbb{F}_{p}^{d \times d}$. 计算$M = D_{2}A^{\top}D_{1}A$与列向量的乘积时，依次应用右侧各因子即可，每次需要$O(d + r')$次域操作. 由主子式展开和Cauchy--Binet公式，$\det(tI - M)$中$t^{d - \rho}$的系数除符号外为
\[Q(D_{1},D_{2}) = \sum_{|I| = |J| = \rho}(\det\, A_{J,I})^{2}\prod_{i \in I}(D_{2})_{ii}\prod_{j \in J}(D_{1})_{jj}\text{.}\]

由于$\operatorname{rank} A=\rho$，上式至少有一个系数$(\det A_{J,I})^2$非零. 各组$(I,J)$对应的单项式互不相同，因此$Q$是总次数为$2\rho$的非零多项式. 记$\mathcal E_1=\{Q(D_1,D_2)\ne0\}$. 由 Schwartz--Zippel 引理，$\Pr[\mathcal E_1^c\mid A,p]\le 2\rho/p$.

由$M=D_2A^\top D_1A$可知$\ker A\subseteq\ker M$，所以零特征值的几何重数至少为$\dim\ker A=d-\rho$. 在$\mathcal E_1$上，特征多项式中$t^{d-\rho}$的系数非零，零特征值的代数重数至多为$d-\rho$. 几何重数不超过代数重数，故二者同为$d-\rho$. 于是$\ker M=\ker A$，且零是最小多项式$m_M$的单根，即$m_M(t)=t h(t)$，其中$h(0)\ne0$. 此时$\operatorname{rank} M=\rho\ge1$，多项式$t$不能湮灭$M$，故$\deg m_M\ge2$.

\proofguide{标量 Krylov 最小多项式}按引理~1 独立均匀抽取 $u,\omega\in\mathbb F_p^{d}$，逐次做稀疏矩阵向量乘，用 $O(d(r'+d))$ 步求出 $s_j=u^\top M^j\omega$ 的前 $2d$ 项. Berlekamp--Massey 递推 (参见 Massey\upcite{r16}) 用 $O(d^2+d\log p)$ 步求得最短递推阶数 $\ell\le d$ 及连接多项式 $C$. 若递推写成 $s_i+\sum_{j=1}^\ell c_j s_{i-j}=0$，则 $C(t)=1+\sum_{j=1}^{\ell}c_jt^j$. 按 $\ell$ 反转得首一多项式 $\widehat m(t)=t^\ell C(t^{-1})$，保留因子 $t^{\ell-\deg C}$. 例如序列 $1,0,0,\ldots$ 的递推阶数为 1，虽有 $C=1$，前向多项式却是 $t$. 一般地，递推残差为 $u^\top M^j\widehat m(M)\omega$ ($j\ge0$). 前 $2d-\ell\ge d$ 个残差均为零，残差序列又满足 $M$ 的特征多项式递推，故其后各项也为零. 将 $m_M$ 除以 $\widehat m$，所得余式也湮灭整个标量序列. 若余式非零，将其首一化即得阶数小于 $\ell$ 的递推，与最短性矛盾. 故余式为零，$\widehat m\mid m_M$.

若$\widehat{m}$是$m_{M}$的真因子，可取一个不可约因子$g$使$\widehat{m} \mid m_{M}/g$. 此时$m_{M}/g$也湮灭标量序列. 代入$j = 0$可得$u^{\top}B_{g}\omega = 0$，其中$B_{g} = (m_{M}/g)(M)$. 由$m_{M}$的最小性可知$B_{g} \neq 0$. 因此，$\omega$落入$\ker\, B_{g}$的概率至多为$1/p$. 若$B_{g}\omega \neq 0$，独立均匀选取的$u$与这个非零向量正交的概率恰为$1/p$. 不同的不可约因子至多有$d$个，合并这些概率界得到

\[\Pr\lbrack\widehat{m} \neq m_{M} \mid M\rbrack \leq 2d/p\text{.}\]

记$\mathcal{E}_{2} = \{\widehat{m} = m_{M}\}$.

\proofguide{投影均匀性与复杂度}当$\deg\widehat{m} \geq 1$、$\widehat{m}(0) = 0$且一次项系数$\gamma_1 \neq 0$时，令$\widehat{h}(t) = \widehat{m}(t)/t$，按引理~1另取独立均匀的向量$\omega' \in \mathbb{F}_{p}^{d}$. 用Horner法做至多$d$次稀疏矩阵向量乘，算出$f = \widehat{h}(M)\omega'/\gamma_1$，再逐行检查$Af = 0\ (\mathrm{mod}\ p)$. 多项式不满足上述条件或检验未通过时，返回$f = 0$.

两个事件同时成立，即$\mathcal{E}_{1} \cap \mathcal{E}_{2}$时，令$\Pi = h(M)/h(0)$. 由$Mh(M) = m_{M}(M) = 0$可知$\operatorname{im}\,\Pi \subseteq \ker\, M$，而每个$x \in \ker\, M$都满足$h(M)x = h(0)x$. 这说明$\Pi$把整个空间投影到$\ker\, M = \ker\, A$上，且在这个核上保持恒等. 每个核元素的原像都是$\ker\,\Pi$的一个陪集，大小相同. 新抽取的$\omega'$独立于前面两个事件，所以$f = \Pi \omega'$在$\ker_{\mathbb{F}_{p}}(A)$上均匀分布. 两个事件中至少一个不成立的概率至多为$2\rho/p + 2d/p \leq 4d/p$.
矩阵向量乘和递推共用 $O(d^2)$ 次域加乘及 $O(d)$ 次求逆. 按引理~1 逐项抽取随机向量的分量与对角阵的对角元，期望开销为 $O((d+r')\log p)$ 步. 由于 $r'\le 2d$，合计期望时间为 $O(d^2+d\log p)$. 存放稀疏矩阵、工作向量和标量序列共需$O(d + r')$空间.
\end{paperproof}

\subsection{收尾排序的规模与总时间}\label{zh-sec:bound}

为便于分析，设想算法~2 事先抽足八个指纹分量. 各维独立抽取素数，每次求核向量也使用新的随机位. 同值格的指纹不同，会多留一些代表. 异值格的指纹相同，则需要继续细分，直到所有组都通过核验，或用完八个分量后退回逐格排序.

\begin{lemma}[收尾代表数]\label{zh-lem:reps}
记 $R$ 为算法~2 最后参与比较排序的代表数. 对每个固定输入，均有
\begin{equation}\label{zh-eq:R}
               \E R\le S+O(dT^3+P/T)=S+O(n^{7/4})\text{.}
\end{equation}
\end{lemma}

\begin{paperproof}
\proofguide{同一和值分成的组数}固定完整的八维指纹. 在 $C_s$ 中，各指纹组所占的比例记为 $q_{s,1},q_{s,2},\ldots$. 保留其中一个最大的组，令 $K$ 为各等值类中落在所选最大组以外的格数之和，即
\[
                      K=\sum_s m_s(1-\max_j q_{s,j})\text{.}
\]
按第~\ref{zh-sec:batch} 节的规则独立再抽一对同值格，第一格落在 $C_s$ 的概率为 $m_s/P$. 在此条件下，两格独立均匀地取自 $C_s$，二者指纹不同的概率为
\[
                 1-\sum_j q_{s,j}^2\ge 1-\max_j q_{s,j}\text{.}
\]
故在给定指纹后，这次抽样得到不同指纹的概率至少为 $K/P$.

另一方面，对任意一个分量，只要新差行属于 $\rowsp_{\Fp}(A)$，它与抽出的核向量就必然正交，两格在该分量上取值相同. 由引理~\ref{zh-lem:rank}，对八个分量取并界，再由引理~\ref{zh-lem:weight} 得
\begin{equation}\label{zh-eq:K}
   \E K\le 8P\left(\E\delta(F)+\frac{\E r(F)}{d+1}\right)
         \le 8\left(3dT^3+\frac{dT^2}{4}+\frac{2Pd}{T(d+1)}\right)\text{.}
\end{equation}
各等值类各取一个最大组，共 $S$ 组，其余每组至少含一个格，合计至多 $K$ 组. 若某个指纹前缀已通过核验，继续增加分量只会把现有的组分得更细. 因此，只要核验通过，就有 $R\le S+K$.

\proofguide{不同和值落在同一组的概率}固定标记集与矩阵 $A$，取任意两个和值不同的格 $z,w$，令 $c=\vz-\vw$. 真实坐标向量 $x$ 满足 $Ax=0$ 而 $cx\ne0$，所以 $c\notin\rowsp_{\mathbb Q}(A)$. 令 $\rho_{\mathbb Q}=\rk_{\mathbb Q}(A)$，在 $A$ 下添入 $c$ 后取一个非零的 $\rho_{\mathbb Q}+1$ 阶子式 $\Delta$. 每行的欧氏范数至多为 2，由 Hadamard 不等式有 $|\Delta|\le 2^d$.

只要 $p\nmid\Delta$，增广矩阵在模 $p$ 后的秩至少为 $\rho_{\mathbb Q}+1$，而 $A$ 的秩至多为 $\rho_{\mathbb Q}$. 因此 $f\mapsto cf$ 在 $\ker_{\Fp}A$ 上是非零线性泛函，均匀抽取核向量时，$cf=0$ 的概率恰为 $1/p$. 区间 $[H,2H)$ 中至多有 $d/\log_2 H$ 个素数整除 $\Delta$，该区间内共有 $\Omega(H/\log H)$ 个素数. 计入引理~\ref{zh-lem:kernel} 的失败概率，单个分量碰撞的概率至多为
\[
                 O(d/H)+4d/H+1/H=O(1/n)\text{.}
\]
给定 $F,A$ 后，各分量独立，同一对异值格在八个分量上都碰撞的概率为 $O(n^{-8})$. 对不足 $n^4$ 对格求和，八维仍未通过核验的概率为 $O(n^{-4})$.

核验失败时至多保留 $P$ 个代表. 结合式~\eqref{zh-eq:K}，得到
\[
          \E R\le S+\E K+P\cdot O(n^{-4})
                \le S+O(dT^3+P/T)\text{.}
\]
这也解释了标记概率的选择. 利用 $d\le 2n$ 和 $P\le n^2$，两项分别由 $2nT^3$ 和 $n^2/T$ 控制. 令 $nT^3=n^2/T$ 得 $T=n^{1/4}$. 向上取整到 2 的幂后 $n^{1/4}\le T<2n^{1/4}$，两项均为 $O(n^{7/4})$. 此时每个标签用 $\log_2 T$ 位即可决定是否标记.
\end{paperproof}

\Needspace{6\baselineskip}
\begin{theorem}[严格成对和比较下的全输出排序]\label{zh-thm:main}
算法~\ref{zh-alg:fingerprint} 无需预知 $S$，对任意固定输入，以概率 1 终止，输出的下标对次序总是正确的. 它只通过式~\eqref{zh-eq:test} 访问实数输入，期望总时间为
\[
                         O(N+S\log n)\text{，}
\]
最坏空间为 $O(N)$ 个机器字，期望使用 $O(n\log n)$ 个公平随机位. 当 $S=O(N/\log n)$ 时，期望总时间为 $\Theta(N)$.
\end{theorem}

\begin{paperproof}
各格与其代表的和值相同，这一点由分组后的逐项比较保证. 排序时将同值代表赋予同一秩，恢复原下标时按 $i$ 递增、同行按 $j$ 递增的次序访问全部下标对. 每个下标对恰好进入一个桶，桶内次序即为原下标对的字典序，按秩依次输出便得到所求全序.

设 $M_F=|\G_F|$. 预先列出标记列的编号，枚举所选格只需 $O(n+M_F)$ 时间. 两轴去重、生成标记、列出所选格后，用比较排序排定这 $M_F$ 个格. 并查集按分量大小合并，每次查找至多用 $O(\log n)$ 时间. 由式~\eqref{zh-eq:partial}，到森林建成为止的期望时间为
\[
           O\bigl((d+\E M_F)\log n+n\bigr)
              =O\bigl((n+N/T)\log n\bigr)=O(N)\text{.}
\]
其后 $d$ 次阶梯扫描至多访问 $d^2$ 个格. 由引理~1，抽取同值格对的期望时间为 $O(d\log n)$. 差行按四个标签排序去重，所需时间为 $O(d\log d)$.

由引理~\ref{zh-lem:kernel}，每个指纹分量的素数抽取与核采样共需 $O(n\log n+d^2)$ 期望时间. 在上一次的排列上按新分量稳定排序，相同新分量的格保留原有相对次序，故前缀相同的格连续出现. 整数分发与逐组核验每维共需 $O(P+n)$ 时间. 至多计算八维，合计期望时间为 $O(N)$.

最后按和值排序 $R$ 个代表，随后分桶写出. 由引理~\ref{zh-lem:reps}，这两步的期望时间为
\[
       O(N+\E R\log n)
       = O(N+S\log n+n^{7/4}\log n)
       = O(N+S\log n)\text{.}
\]
即使全部行列都被标记，待排序的格也不超过 $N$ 个. 每格只存常数个下标、指纹分量和桶指针，连同共享整数表、稀疏矩阵和输出缓冲区，峰值空间为 $O(N)$.

标记、抽样和生成随机向量期望共需 $O(n\log n)$ 个随机位. 每次抽素数平均试取 $O(\log n)$ 个奇数，每个用 $O(\log n)$ 位，合计期望使用 $O(\log^2 n)$ 个随机位. 所有拒绝抽样都以概率 1 终止. 当 $S=O(N/\log n)$ 时，上述总时间界与写出 $N$ 个下标对的下界同阶.
\end{paperproof}
\FloatBarrier

\Needspace{12\baselineskip}
\subsection{运行时间的高概率界}\label{zh-sec:tail}

定理~\ref{zh-thm:main} 的时间界中，写出结果本身就需要 $N$ 步. 要估计一次运行超出这一量级的概率，可以把工作量分开计算. 例如，收尾时每个和值至少占一个代表，只有多出的 $R-S$ 个代表会使排序规模超过 $S$.

\begin{corollary}[时间上界的尾概率]\label{zh-cor:tail}
记算法~\ref{zh-alg:fingerprint} 的运行时间为 $\tau$. 存在与输入无关的常数 $C$，使得
\begin{equation}\label{zh-eq:tail}
  \Pr\{\tau>C(N+S\log n)\}=O(n^{-1/4}\log n).
\end{equation}
对任意给定的常数 $c>0$，用常数个独立副本即可使运行时间以至少 $1-n^{-c}$ 的概率为 $O_c(N+S\log n)$，同时保持同阶的期望时间和 $O_c(N)$ 的最坏空间.
\end{corollary}

\begin{paperproof}
记 $U_{\rm rnd}$ 为所有随机数的生成费用，包括拒绝后重抽及抽素数时的全部试除. 由引理~1 和引理~\ref{zh-lem:kernel}，$\E U_{\rm rnd}=O(n\log n)$. 给定抽出的数之后，阶梯扫描、八个分量以内的稀疏运算、分组核验及按秩输出都各有 $O(N)$ 的确定性上界. 对列出的格和剩余代表均采用归并排序. 因此有常数 $C_0,C_1$ 使每次终止运行都满足
\[
 \tau\le C_0(N+S\log n)+Z,\qquad
 Z=C_1(M_F+R-S)\log n+U_{\rm rnd}.
\]
这里 $M_F=|\G_F|$，$R\ge S$，故 $Z\ge0$. 由式~\eqref{zh-eq:partial} 和引理~\ref{zh-lem:reps}，$\E Z=O(n^{7/4}\log n)$. 取 $C=C_0+1$，超时必有 $Z>N$. 对 $Z$ 用 Markov 不等式即得式~\eqref{zh-eq:tail}.

取整数 $k>4c$，为 $k$ 个独立副本各备一份工作区，轮流让每个副本执行一步，取最先完成的副本的结果. 每份输出先写入各自的缓冲区，最后只需再用 $O(N)$ 时间写出获选的结果. 若有任一副本在 $C(N+S\log n)$ 步内完成，交错执行就只需 $O(k(N+S\log n))$ 步. 由独立性，所有副本都超时的概率至多为
\[
        \bigl(O(n^{-1/4}\log n)\bigr)^k=o(n^{-c}).
\]
对有限个较小的 $n$，增大时间界中的常数即可. 交错执行的步数至多为第一个副本独自运行步数的 $k$ 倍，故期望时间界也成立. 各副本均按原算法核验，选择最先完成者不需要知道 $S$，也不影响输出次序.
\end{paperproof}

\section{实验设计与结果}
\subsection{实验设置}

平衡行归并的开销取决于各层有多少条记录参加归并. 对核指纹算法，除最后有多少个代表参加排序外，还需考察从部分行列中选取等式要多做多少次比较. 因此，先对照堆归并考察逐层归并的读入量与用时，再固定同一批同值格对，考察加入森林前后代表数与比较次数的变化.

除例~1 的两种构造外，实验使用以下七类输入.
\begin{list}{}{\setlength{\leftmargin}{5.35em}\setlength{\labelwidth}{4.65em}\setlength{\labelsep}{.6em}\setlength{\topsep}{3pt}\setlength{\itemsep}{1pt}\setlength{\parsep}{0pt}\renewcommand{\makelabel}[1]{\textbf{#1}\hfil}}
\item[线性支撑] 两轴独立生成，每轴从 $[0,2n)$ 的整数中均匀无放回抽取 $n$ 个，故 $S\le 4n-1$.
\item[含离群值] 在线性支撑输入的两个数组中各随机选取 $k=\lfloor n/\log_2 n\rfloor$ 个位置，分别以 $4nt$ 和 $4n(k+1)t$ ($1\le t\le k$) 替换两轴的入选坐标. 排序后离群值均位于两轴高端.
\item[全异] 取 $X_i=i$、$Y_j=nj$，所有成对和互异.
\item[偏斜] 一轴取 $0,\ldots,39$，另一轴取 $0,\ldots,33$ 及 $1600,3200,\ldots,9600$，使高重数和值集中在稠密区间.
\item[碰撞] 取 $X=Y=(0,\ldots,13)$，用于检验指纹碰撞时的处理.
\item[分块] 每轴有 14 个相互分离的坐标块，每块从 24 个连续整数偏移中无放回抽取 8 个，故 $n=112$.
\item[双尺度] 两轴独立生成，每轴从低段 $[0,a)$ 和高段 $[8b,9b)$ 各无放回均匀抽取 $n/2$ 个整数，再排序拼接，两种高低交叉配对的和值区间因而重叠. 每轴为 256、512、1024、2048、4096 项时，参数 $(a,b)$ 依次取 $(384,4224)$、$(1024,16384)$、$(2048,45056)$、$(5120,163840)$ 和 $(12288,552960)$.
\end{list}

第~5.2 节的计时与第~5.3 节的固定样本实验取自文献\upcite{original} 的复现数据. 计时程序在 Intel Core Ultra 9 275HX 上以 GCC 15.1.0 编译 (C++17，\texttt{-O2})，单线程运行. 输入和全部成对和均在 64 位有符号整数范围内. 三种排序方法都写出完整三元组，计时包括建表和输出，不包括生成输入及核对结果. 对大规模输出，逐项检查下标、和值与严格次序，并核对输出总数.

第~5.4 节考察算法~2 的代表数和比较次数，使用 CPython 3.13.15 运行参考程序. 排序程序接收 $n$ 和式~\eqref{zh-eq:test} 的比较接口，每调用一次接口计一次比较. 输入数据由核对程序保管，核对程序独立枚举全部三元组并排序，逐项比对两份下标序列.

\subsection{平衡行归并的性能与离群容错}

表~\ref{zh-tab:2}(a) 对堆归并统计出堆、入堆的完整键比较，对平衡行归并 (下称行树) 统计表头和值比较和实际读入的记录数. 在分块和基准双尺度输入上，每输出一项平均读 $57729/12544\approx4.60$ 和 $321604/65536\approx4.91$ 条记录. 32 项的全异输入在五层均保留全部 1024 条记录.

表~2(b) 比较每轴 2048 和 4096 项时三种方法的用时. 堆归并按 Bernstein\upcite{r17} 第 3 节，输出堆顶后以同行后继替换并下滤一次，行耗尽时移除堆顶. 全量排序枚举三元组后调用 std::sort. 三法各预热一次，六种执行次序各测两遍，取十二次用时的中位数. 用堆归并的中位用时除以行树的中位用时，得到表中的加速比.

图~\ref{zh-fig:experiment2} 给出线性支撑、含离群值和双尺度三类输入在每轴 512 至 4096 项时的加速比. 每轴 4096 项共输出 16777216 个三元组，线性支撑输入的加速比为 1.82. 每轴以离群值替换 341 个坐标后，$S$ 从 16382 增至 2693573 (164.4 倍)，行树用时从 511.72 增至 606.04~ms，增加 18.4\%，仍有 1.45 倍加速. 剩余子阵满足推论~1 的线性支撑条件，推论的上界与离群位置无关. 在双尺度输入上，行树每输出一项平均读取 6.82 条记录，高于线性支撑输入的 2.72 条，加速比降至 0.91. 定理~1 的支撑上界随 $S/n$ 增大而放宽，在全异输入 ($S=N$) 上与堆归并的 $O(N\log n)$ 界同阶. 此时堆归并与全量排序均快于行树，2048、4096 项时行树相对堆归并的加速比分别为 0.65 和 0.63 (表~\ref{zh-tab:2}(b)). 

作为对照，在允许读取整数和值的数位时，还可以直接做基数排序. 对表~2(b) 的八组整数输入另作交错计时 (每法 20 次)，稳定基数排序均快于行树. 在每轴 4096 项的线性支撑输入上，行树、按和值取位的基数排序和直接计数分桶的同批中位用时分别为 520.32、231.02 和 129.06~ms.

例~1 的原构造还可用来比较两种分行方向. 当 $n=256,1024,4096$ 时，按 $X$ 分行每项输出平均读 5.88、6.94、7.97 条记录，块长至多为 $\sqrt n$ 的各层均保留全部 $N$ 条记录. 4096 项时改按 $Y$ 分行，平均只读 2.16 条. 按原方向归并与优化堆归并各测 20 次，每次使用独立进程，两者的用时中位数分别为 1.21~s 和 0.950~s.

\begingroup\setlength{\intextsep}{6pt plus 2pt minus 2pt}\setlength{\textfloatsep}{10pt plus 2pt minus 2pt}
\begin{table}[H]\centering
\cnentablecaption{归并操作计数与三种排序方法的运行时间}{Merge operation counts and running times of three sorting methods}
\label{zh-tab:2}\papertabletype\setlength{\tabcolsep}{4pt}
\papersubtabletitle{(a) 操作计数}
\begin{tabular*}{\paperdisplaywidth}{@{\hspace{4pt}\extracolsep{\fill}}lrrrrrr@{\hspace{4pt}}}\toprule
输入 & $n$ & $S$ & 堆比较次数 & 行树比较次数 & 行树读取量 & 输出项数 \\\midrule
分块 & 112 & 6648 & 110612 & 55484 & 57729 & 12544 \\
双尺度 & 256 & 11674 & 701288 & 412251 & 321604 & 65536 \\
偏斜 & 40 & 313 & 10758 & 4642 & 4142 & 1600 \\
全异 & 32 & 1024 & 6127 & 7520 & 5120 & 1024 \\
碰撞 & 14 & 27 & 883 & 367 & 392 & 196 \\
\bottomrule\end{tabular*}
\papersubtabletitle{(b) 用时中位数 (ms) 与加速比}
\begin{tabular*}{\paperdisplaywidth}{@{\hspace{4pt}\extracolsep{\fill}}lrrrrrr@{\hspace{4pt}}}\toprule
输入 & $n$ & $S$ & 平衡行归并 & 堆归并 & 全量排序 & 相对堆归并加速比 \\\midrule
线性支撑 & 2048 & 8189 & 113.08 & 214.95 & 263.17 & 1.90 \\
含离群值 & 2048 & 735449 & 140.96 & 202.84 & 255.17 & 1.44 \\
双尺度 & 2048 & 454836 & 215.01 & 193.40 & 244.20 & 0.90 \\
全异 & 2048 & 4194304 & 266.14 & 173.54 & 222.61 & 0.65 \\
线性支撑 & 4096 & 16382 & 511.72 & 933.72 & 1133.25 & 1.82 \\
含离群值 & 4096 & 2693573 & 606.04 & 876.20 & 1056.43 & 1.45 \\
双尺度 & 4096 & 1546738 & 925.16 & 842.51 & 1063.30 & 0.91 \\
全异 & 4096 & 16777216 & 1143.41 & 717.86 & 958.73 & 0.63 \\
\bottomrule\end{tabular*}
\papertabnote{(a) 中，堆归并比较完整三元组，行树统计两个表头和值之间的 $<$ 判断次数，每步至多两次. 读取量为实际参与归并的输入记录总数，落单行块直接传至下一层.}
\end{table}

\begin{figure}[H]\centering
\begin{tikzpicture}[x=1cm,y=1cm,font=\small]
\definecolor{lineA}{HTML}{332288}
\definecolor{lineB}{HTML}{CC6677}
\definecolor{lineC}{HTML}{117733}
\node[rotate=90] at (-1.29,1.50) {相对堆归并的加速比};
\node at (6.72,-.87) {每轴长度 $n$};
\draw (0,0)--(13.53,0) (0,0)--(0,3.24);
\draw[gridline,thin] (0,0.12250000000000012)--(13.53,0.12250000000000012);\node[left] at (0,0.12250000000000012) {0.75};
\draw[dotted,black] (0,0.7350000000000002)--(13.53,0.7350000000000002);\node[left] at (0,0.7350000000000002) {1.00};
\draw[gridline,thin] (0,1.3475000000000001)--(13.53,1.3475000000000001);\node[left] at (0,1.3475000000000001) {1.25};
\draw[gridline,thin] (0,1.9600000000000002)--(13.53,1.9600000000000002);\node[left] at (0,1.9600000000000002) {1.50};
\draw[gridline,thin] (0,2.5725000000000002)--(13.53,2.5725000000000002);\node[left] at (0,2.5725000000000002) {1.75};
\draw[gridline,thin] (0,3.1850000000000005)--(13.53,3.1850000000000005);\node[left] at (0,3.1850000000000005) {2.00};
\node at (0.85,-.35) {512};
\node at (4.67,-.35) {1024};
\node at (8.49,-.35) {2048};
\node at (12.309999999999999,-.35) {4096};
\draw[lineA,solid,line width=1pt] (0.85, 2.45418)--(4.67, 2.79772)--(8.49, 2.94227)--(12.309999999999999, 2.75544);
\node[right] at (12.429999999999998,2.75544) {1.82};
\draw[lineA,solid,line width=1pt] (2.01,3.76)--(3.05,3.76);\node[right] at (3.0999999999999996,3.76) {线性支撑};
\draw[lineA,fill=white,line width=.88pt] (0.85,2.45418) circle[radius=.094cm];
\draw[lineA,fill=white,line width=.88pt] (4.67,2.79772) circle[radius=.094cm];
\draw[lineA,fill=white,line width=.88pt] (8.49,2.94227) circle[radius=.094cm];
\draw[lineA,fill=white,line width=.88pt] (12.309999999999999,2.75544) circle[radius=.094cm];
\draw[lineA,fill=white,line width=.88pt] (2.53,3.76) circle[radius=.094cm];
\draw[lineB,dashed,line width=1pt] (0.85, 1.4552)--(4.67, 1.42347)--(8.49, 1.81063)--(12.309999999999999, 1.82715);
\node[right] at (12.429999999999998,1.82715) {1.45};
\draw[lineB,dashed,line width=1pt] (5.5600000000000005,3.76)--(6.6,3.76);\node[right] at (6.65,3.76) {含离群值};
\draw[lineB,fill=white,line width=.88pt] (0.85,1.4552) ++(-.09,-.09) rectangle ++(.18,.18);
\draw[lineB,fill=white,line width=.88pt] (4.67,1.42347) ++(-.09,-.09) rectangle ++(.18,.18);
\draw[lineB,fill=white,line width=.88pt] (8.49,1.81063) ++(-.09,-.09) rectangle ++(.18,.18);
\draw[lineB,fill=white,line width=.88pt] (12.309999999999999,1.82715) ++(-.09,-.09) rectangle ++(.18,.18);
\draw[lineB,fill=white,line width=.88pt] (6.08,3.76) ++(-.09,-.09) rectangle ++(.18,.18);
\draw[lineC,dash dot,line width=1pt] (0.85, 0.35936)--(4.67, 0.37295)--(8.49, 0.48875)--(12.309999999999999, 0.51612);
\node[right] at (12.429999999999998,0.51612) {0.91};
\draw[lineC,dash dot,line width=1pt] (9.11,3.76)--(10.149999999999999,3.76);\node[right] at (10.2,3.76) {双尺度};
\draw[lineC,fill=white,line width=.88pt] (0.85,0.35936) ++(0,.115)--++(.11,-.20)--++(-.22,0)--cycle;
\draw[lineC,fill=white,line width=.88pt] (4.67,0.37295) ++(0,.115)--++(.11,-.20)--++(-.22,0)--cycle;
\draw[lineC,fill=white,line width=.88pt] (8.49,0.48875) ++(0,.115)--++(.11,-.20)--++(-.22,0)--cycle;
\draw[lineC,fill=white,line width=.88pt] (12.309999999999999,0.51612) ++(0,.115)--++(.11,-.20)--++(-.22,0)--cycle;
\draw[lineC,fill=white,line width=.88pt] (9.629999999999999,3.76) ++(0,.115)--++(.11,-.20)--++(-.22,0)--cycle;
\end{tikzpicture}\par
\cnenfigcaption{三类输入上平衡行归并相对优化堆归并的加速比}{Speedup of balanced row merging over optimized heap merging on three input families}
\label{zh-fig:experiment2}\end{figure}
\endgroup

\FloatBarrier

\subsection{固定样本下的等值推断}

 在分块输入的 12544 个格中，按第~\ref{zh-sec:batch} 节的两步规则抽取 672 对同值格. 这组对照不加入森林，抽样量为 $3d$. 扫描共遇到 634 种目标和值，抽样后得到 311 条互异的非零差行. 直接合并时，将每次扫描找到的同值格全部合为一组. 用核指纹时，只把抽中的差行放入矩阵 $A$，再对整个网格分组.

在有理数域上求出 $\ker A$ 的一组基 $u_1,\ldots,u_t$，以 $(\vz u_1,\ldots,\vz u_t)$ 标记格 $z$. 两格标记相同当且仅当其差行属于 $\rowsp_{\mathbb Q}(A)$. 表~\ref{zh-tab:3} 以这一划分为参照，每组取最小编号的格为代表，逐格核对代表编号.
\begin{table}[H]\centering
\cnentablecaption{固定样本下三种合并方式与有理数消元结果的比较 ($S=6648$，有理秩 194)}{Compression on a common witness sample ($S=6648$, rational rank 194)}
\label{zh-tab:3}\papertabletype\setlength{\tabcolsep}{3pt}
\begin{tabular*}{\paperdisplaywidth}{@{\hspace{4pt}\extracolsep{\fill}}lrrrrrrr@{\hspace{4pt}}}\toprule
方法 & 消去数 & 保留数 & \shortstack{与参照结果不同的\\格数} & 稀疏乘次数 & 核验次数 & 回退次数 & 输出项数 \\\midrule
直接合并 & 837 & 11707 & 4982 & 0 & 0 & 0 & 12544 \\
核指纹 & 5803 & 6741 & 0 & 1282 & 5804 & 0 & 12544 \\
两法合用 & 5811 & 6733 & 8 & 1282 & 5804 & 0 & 12544 \\
有理数消元 & 5803 & 6741 & 0 & -- & -- & -- & 12544 \\
\bottomrule\end{tabular*}
\papertabnote{有理数消元给出参照划分. 每次稀疏乘应用一次 $D_2A^\top D_1A$，核验次数仅计各维指纹分组时的桶内和值相等性检验，不含随后的直接合并. 两法合用时，一维核验 1 次，二维核验 5803 次，随后直接合并又消去 8 个代表. 达到指纹维数上限后若仍有异值同桶，则回退. 破折号表示不适用.}
\end{table}

直接合并消去 837 项，占初始项数的 6.7\%. 同一批样本经核指纹推断后消去 5803 项，占 46.3\%，留下的 6741 组与有理数消元所得的划分完全一致. 该输入有 6648 种和值，至多可消去 $12544-6648=5896$ 项，故这两种方法分别消去了全部冗余项的 14.2\% 和 98.4\%. 若再把扫描找到的同值格合并，还能多消去 8 项.

\FloatBarrier
\subsection{森林对收尾排序的影响}

算法~2 在部分行列中选取等式后，只再抽取 $d$ 对同值格. 为考察森林所起的作用，每组输入选用 9 个种子 (55 至 63). 每个种子运行两次，一次执行算法~2，另一次在生成标记后跳过部分行列排序和建森林两步，只用抽得的 $d$ 对同值格构造 $A$. 逐次核对两边抽到的格对及其顺序，共得到 72 组样本完全相同的配对结果.

\begin{table}[H]\centering
\cnentablecaption{相同抽样下加入森林前后的收尾代表数}{Final representative counts with and without the forest for matched samples}
\label{zh-tab:paired}\papertabletype\setlength{\tabcolsep}{3pt}
\begin{tabular*}{\paperdisplaywidth}{@{\hspace{3pt}\extracolsep{\fill}}lrrrrrrrr@{\hspace{3pt}}}\toprule
输入 & $n$ & $S$ & $T$ & 初排格数 & 森林边数 & \shortstack{无森林时\\代表数} & \shortstack{有森林时\\代表数} & \shortstack{$R=S$\\运行占比} \\\midrule
分块 & 112 & 6648 & 4 & 5664 & 163 & 12425 & 6910 & 1/9\\
双尺度 & 256 & 11674 & 4 & 29824 & 378 & 65101 & 11918 & 3/9\\
原构造 & 64 & 568 & 4 & 1896 & 93 & 3882 & 568 & 5/9\\
原构造 & 256 & 4336 & 4 & 29824 & 378 & 9674 & 4847 & 2/9\\
对称构造 & 32 & 138 & 4 & 478 & 47 & 887 & 138 & 8/9\\
对称构造 & 128 & 822 & 4 & 7662 & 187 & 16107 & 822 & 5/9\\
对称构造 & 512 & 5358 & 8 & 59660 & 900 & 20787 & 5870 & 2/9\\
全异 & 32 & 1024 & 4 & 478 & 0 & 1024 & 1024 & 9/9\\
\bottomrule\end{tabular*}
\papertabnote{原构造与对称构造见例~1. 格数、边数及代表数各取 9 次运行的中位数. 末列给出算法~2 恰好为每种和值保留一个代表的次数与总次数之比.}
\end{table}

\FloatBarrier
表~\ref{zh-tab:paired} 中，七组含重复和值的输入共有 63 次配对，每次加入森林后，参加收尾排序的代表数都减少了. 在双尺度输入上，单用 512 对样本时，65536 个格中仍有 65101 个代表 (中位数). 加入森林后，中位数降到 11918，已接近实际的 11674 种和值. 对例~1 的对称构造，$n=512$ 时，代表数中位数由 20787 降至 5870，9 次中有 2 次每种和值恰好只剩一个代表.

\begin{figure}[H]\centering
\begin{tikzpicture}[x=1cm,y=1cm,font=\footnotesize]
\node at (.58,4.53) {输入};\node at (1.91,4.53) {$n$};
\node at (.58,4.0) {分块};\node at (1.91,4.0) {112};
\node at (4.984999999999999,4.53) {(a) 收尾代表数};\node at (8.129999999999999,4.53) {中位数};
\draw[gridline,thin] (2.58,.43)--(2.58,4.24);
\node at (2.58,.15) {0.0};
\draw[gridline,thin] (3.267142857142857,.43)--(3.267142857142857,4.24);
\draw[gridline,thin] (3.954285714285714,.43)--(3.954285714285714,4.24);
\node at (3.954285714285714,.15) {0.5};
\draw[gridline,thin] (4.6414285714285715,.43)--(4.6414285714285715,4.24);
\draw[black,dashed] (5.328571428571428,.43)--(5.328571428571428,4.24);
\node at (5.328571428571428,.15) {1.0};
\draw[gridline,thin] (6.015714285714285,.43)--(6.015714285714285,4.24);
\draw[gridline,thin] (6.702857142857143,.43)--(6.702857142857143,4.24);
\node at (6.702857142857143,.15) {1.5};
\draw[gridline,thin] (7.39,.43)--(7.39,4.24);
\draw (2.58,.43)--(7.39,.43);
\draw[blue,line width=.8pt] (4.05074,3.934)--(4.05074,4.066) (4.05074,4.0)--(4.23736,4.0) (4.23736,3.934)--(4.23736,4.066);
\draw[blue,line width=.85pt,fill=blue] (4.1094,4.0) circle[radius=.067cm];
\node at (8.129999999999999,4.0) {0.56};
\node at (11.534999999999998,4.53) {(b) 成对和比较次数};\node at (14.679999999999998,4.53) {中位数};
\draw[gridline,thin] (9.129999999999999,.43)--(9.129999999999999,4.24);
\node at (9.129999999999999,.15) {0.0};
\draw[gridline,thin] (9.817142857142857,.43)--(9.817142857142857,4.24);
\draw[gridline,thin] (10.504285714285713,.43)--(10.504285714285713,4.24);
\node at (10.504285714285713,.15) {0.5};
\draw[gridline,thin] (11.19142857142857,.43)--(11.19142857142857,4.24);
\draw[black,dashed] (11.878571428571426,.43)--(11.878571428571426,4.24);
\node at (11.878571428571426,.15) {1.0};
\draw[gridline,thin] (12.565714285714284,.43)--(12.565714285714284,4.24);
\draw[gridline,thin] (13.252857142857142,.43)--(13.252857142857142,4.24);
\node at (13.252857142857142,.15) {1.5};
\draw[gridline,thin] (13.939999999999998,.43)--(13.939999999999998,4.24);
\draw (9.129999999999999,.43)--(13.939999999999998,.43);
\draw[teal,line width=.8pt] (12.0351,3.934)--(12.0351,4.066) (12.0351,4.0)--(12.21001,4.0) (12.21001,3.934)--(12.21001,4.066);
\draw[teal,line width=.85pt,fill=white] (12.11867,4.0) ++(-.068,-.068) rectangle ++(.136,.136);
\node at (14.679999999999998,4.0) {1.09};
\node at (.58,3.5300000000000002) {双尺度};\node at (1.91,3.5300000000000002) {256};
\draw[gridline,thin] (0,3.2950000000000004)--(15.27,3.2950000000000004);
\draw[blue,line width=.8pt] (3.07285,3.4640000000000004)--(3.07285,3.596) (3.07285,3.5300000000000002)--(3.12391,3.5300000000000002) (3.12391,3.4640000000000004)--(3.12391,3.596);
\draw[blue,line width=.85pt,fill=blue] (3.08313,3.5300000000000002) circle[radius=.067cm];
\node at (8.129999999999999,3.5300000000000002) {0.18};
\draw[teal,line width=.8pt] (11.39837,3.4640000000000004)--(11.39837,3.596) (11.39837,3.5300000000000002)--(11.54794,3.5300000000000002) (11.54794,3.4640000000000004)--(11.54794,3.596);
\draw[teal,line width=.85pt,fill=white] (11.45984,3.5300000000000002) ++(-.068,-.068) rectangle ++(.136,.136);
\node at (14.679999999999998,3.5300000000000002) {0.85};
\node at (.58,3.06) {原构造};\node at (1.91,3.06) {64};
\draw[blue,line width=.8pt] (2.97969,2.994)--(2.97969,3.126) (2.97969,3.06)--(4.47695,3.06) (4.47695,2.994)--(4.47695,3.126);
\draw[blue,line width=.85pt,fill=blue] (3.02747,3.06) circle[radius=.067cm];
\node at (8.129999999999999,3.06) {0.16};
\draw[teal,line width=.8pt] (11.2473,2.994)--(11.2473,3.126) (11.2473,3.06)--(13.11365,3.06) (13.11365,2.994)--(13.11365,3.126);
\draw[teal,line width=.85pt,fill=white] (11.45418,3.06) ++(-.068,-.068) rectangle ++(.136,.136);
\node at (14.679999999999998,3.06) {0.85};
\node at (.58,2.59) {原构造};\node at (1.91,2.59) {256};
\draw[gridline,thin] (0,2.355)--(15.27,2.355);
\draw[blue,line width=.8pt] (2.76324,2.524)--(2.76324,2.6559999999999997) (2.76324,2.59)--(4.18743,2.59) (4.18743,2.524)--(4.18743,2.6559999999999997);
\draw[blue,line width=.85pt,fill=blue] (3.95684,2.59) circle[radius=.067cm];
\node at (8.129999999999999,2.59) {0.50};
\draw[teal,line width=.8pt] (11.1091,2.524)--(11.1091,2.6559999999999997) (11.1091,2.59)--(13.60086,2.59) (13.60086,2.524)--(13.60086,2.6559999999999997);
\draw[teal,line width=.85pt,fill=white] (13.28345,2.59) ++(-.068,-.068) rectangle ++(.136,.136);
\node at (14.679999999999998,2.59) {1.51};
\node at (.58,2.12) {对称构造};\node at (1.91,2.12) {32};
\draw[blue,line width=.8pt] (2.98266,2.0540000000000003)--(2.98266,2.186) (2.98266,2.12)--(3.78033,2.12) (3.78033,2.0540000000000003)--(3.78033,2.186);
\draw[blue,line width=.85pt,fill=blue] (3.00762,2.12) circle[radius=.067cm];
\node at (8.129999999999999,2.12) {0.16};
\draw[teal,line width=.8pt] (11.15488,2.0540000000000003)--(11.15488,2.186) (11.15488,2.12)--(12.57449,2.12) (12.57449,2.0540000000000003)--(12.57449,2.186);
\draw[teal,line width=.85pt,fill=white] (11.4578,2.12) ++(-.068,-.068) rectangle ++(.136,.136);
\node at (14.679999999999998,2.12) {0.85};
\node at (.58,1.6500000000000004) {对称构造};\node at (1.91,1.6500000000000004) {128};
\draw[blue,line width=.8pt] (2.72012,1.5840000000000003)--(2.72012,1.7160000000000004) (2.72012,1.6500000000000004)--(3.91631,1.6500000000000004) (3.91631,1.5840000000000003)--(3.91631,1.7160000000000004);
\draw[blue,line width=.85pt,fill=blue] (2.74211,1.6500000000000004) circle[radius=.067cm];
\node at (8.129999999999999,1.6500000000000004) {0.06};
\draw[teal,line width=.8pt] (11.45388,1.5840000000000003)--(11.45388,1.7160000000000004) (11.45388,1.6500000000000004)--(12.97881,1.6500000000000004) (12.97881,1.5840000000000003)--(12.97881,1.7160000000000004);
\draw[teal,line width=.85pt,fill=white] (11.91112,1.6500000000000004) ++(-.068,-.068) rectangle ++(.136,.136);
\node at (14.679999999999998,1.6500000000000004) {1.01};
\node at (.58,1.1800000000000002) {对称构造};\node at (1.91,1.1800000000000002) {512};
\draw[gridline,thin] (0,0.9450000000000002)--(15.27,0.9450000000000002);
\draw[blue,line width=.8pt] (3.20908,1.114)--(3.20908,1.2460000000000002) (3.20908,1.1800000000000002)--(3.92345,1.1800000000000002) (3.92345,1.114)--(3.92345,1.2460000000000002);
\draw[blue,line width=.85pt,fill=blue] (3.43447,1.1800000000000002) circle[radius=.067cm];
\node at (8.129999999999999,1.1800000000000002) {0.31};
\draw[teal,line width=.8pt] (12.12096,1.114)--(12.12096,1.2460000000000002) (12.12096,1.1800000000000002)--(12.70389,1.1800000000000002) (12.70389,1.114)--(12.70389,1.2460000000000002);
\draw[teal,line width=.85pt,fill=white] (12.48687,1.1800000000000002) ++(-.068,-.068) rectangle ++(.136,.136);
\node at (14.679999999999998,1.1800000000000002) {1.22};
\node at (.58,0.71) {全异};\node at (1.91,0.71) {32};
\draw[blue,line width=.8pt] (5.32857,0.6439999999999999)--(5.32857,0.776) (5.32857,0.71)--(5.32857,0.71) (5.32857,0.6439999999999999)--(5.32857,0.776);
\draw[blue,line width=.85pt,fill=blue] (5.32857,0.71) circle[radius=.067cm];
\node at (8.129999999999999,0.71) {1.00};
\draw[teal,line width=.8pt] (12.57246,0.6439999999999999)--(12.57246,0.776) (12.57246,0.71)--(13.15969,0.71) (13.15969,0.6439999999999999)--(13.15969,0.776);
\draw[teal,line width=.85pt,fill=white] (12.87662,0.71) ++(-.068,-.068) rectangle ++(.136,.136);
\node at (14.679999999999998,0.71) {1.36};
\node at (8.25,-.34) {加入森林后的数值与未加入时的比值};
\end{tikzpicture}
\cnenfigcaption{收尾代表数与总比较次数的变化 (以未加入森林时为基准)}{Ratios with versus without the forest for matched samples}
\label{zh-fig:ratios}
\end{figure}

图~\ref{zh-fig:ratios} 中，每对实验都以未加入森林时的读数为分母. 点表示 9 个比值的中位数，横线两端分别为最小值和最大值. 比较次数计入去重、部分行列排序、抽样、分组核验和收尾排序. 在双尺度输入上，收尾代表数之比的中位数为 0.18，总比较次数之比为 0.85. 在分块输入上，前者为 0.56，后者却为 1.09. 在后一组输入上，尽管收尾代表数减少，算法总共做的比较反而更多.

\FloatBarrier
在这 72 组配对中，省略森林时有 1 次用一维指纹通过核验，68 次用了两维，3 次用了三维. 加入森林后，45 次只用一维，其余 27 次均用两维. 每次运行平均使用的维数由 $146/72$ 降至 $99/72$，降幅为 32.2\%.

\subsection{单批抽样与多轮抽样的用时比较}\label{zh-sec:timing}

森林减少了收尾代表数，却要先对部分行列排序. 这部分开销能否由少做几轮抽样和分组来补偿？我们在第 5.1 节的同一台机器上用 C++17 实现算法~2，与多轮算法及优化堆归并重新配对计时. 两种随机方法共用有限域运算、Krylov 递推及指纹分组程序. 多轮算法按文献\upcite{original} 的固定轮数策略，每轮抽取 $6d$ 对活动格，共做 $\lceil\log_2\log_2(n+2)\rceil$ 轮. 单批算法只运行一个副本. 两种实现都缓存整数和值，用比较确定次序，输出相同格式的三元组. 第~\ref{zh-sec:tail} 节中的多副本策略只用于推导尾概率.

每组输入先将三种方法各预热一次，再将六种执行次序各测一次. 三个种子 55、1729 和 20261128 各对应一对互为逆序的执行次序. 输入在计时前生成，每次运行结束后检查全部三元组. 表~\ref{zh-tab:native} 的两列比值均由未舍入的中位数计算.

在四档双尺度输入上，多轮算法的中位用时为单批算法的 1.36 至 2.13 倍. 以 $n=4096$ 为例，多轮算法最后只剩 $S=1546738$ 个代表，单批算法则留下 1550643 至 1566901 个. 保留这些同值代表增加了一些排序工作，但免去了后续各轮的扫描和分组，中位用时由 5.76~s 降至 3.54~s. 同组优化堆归并用时为 0.803~s，仍快于两种核指纹方法.

\begin{table}[H]\centering
\cnentablecaption{三种方法在同一批输入上的用时中位数 (ms)}{Median running times on the same inputs (ms)}
\label{zh-tab:native}\papertabletype\setlength{\tabcolsep}{3pt}
\begin{tabular*}{\paperdisplaywidth}{@{\extracolsep{\fill}}lrrrrrrr@{}}\toprule
输入 & $n$ & $S$ & 堆归并 (H) & 多轮算法 (M) & 单批算法 (F) & M/F & F/H \\\midrule
双尺度 & 256 & 11674 & 2.25 & 17.42 & 12.84 & 1.36 & 5.71 \\
双尺度 & 512 & 43559 & 9.70 & 69.15 & 32.43 & 2.13 & 3.34 \\
双尺度 & 1024 & 125581 & 42.78 & 280.95 & 139.31 & 2.02 & 3.26 \\
双尺度 & 4096 & 1546738 & 802.97 & 5764.17 & 3540.81 & 1.63 & 4.41 \\
原构造 & 256 & 4336 & 2.52 & 24.45 & 8.85 & 2.76 & 3.51 \\
原构造 & 1024 & 33760 & 49.07 & 249.89 & 154.85 & 1.61 & 3.16 \\
原构造 & 4096 & 266176 & 947.82 & 5563.50 & 4111.53 & 1.35 & 4.34 \\
对称构造 & 512 & 5358 & 10.24 & 54.65 & 30.95 & 1.77 & 3.02 \\
分块 & 112 & 6648 & 0.20 & 3.92 & 2.38 & 1.65 & 11.90 \\
全异 & 1024 & 1048576 & 38.75 & 319.48 & 173.49 & 1.84 & 4.48 \\
\bottomrule\end{tabular*}
\papertabnote{各方法取 6 次运行的中位数，用未舍入的中位数计算比值. H 采用堆顶替换，M 按固定轮数运行，F 运行算法~2 的单个副本.}
\end{table}

按该输入上单批算法六次运行的总用时计算，初次排序与建森林占 11.3\%，阶梯抽样与整理约束占 5.5\%，抽取素数与计算核向量占 34.9\%，基数分组与核验占 34.1\%，收尾排序与写出占 10.2\%. 余下时间用于准备和释放工作数组等. 分组与核验所花的时间已经接近核采样.

\subsection{抽样对代表数与用时的影响}
表~\ref{zh-tab:robust} 将种子改为 55 至 74，对每组输入另测 20 次单批算法. 在 $n=4096$ 的双尺度输入上，20 次都留下了多于 $S$ 个代表，最多的一次比 $S$ 多 28191 个. 最后排序时，和值相同的代表仍取同一秩，20 份输出均通过核对.

\begin{table}[H]\centering
\cnentablecaption{单批算法在 20 个种子下的代表数、指纹维数与用时}{Representatives, fingerprint dimensions and running time over 20 seeds}
\label{zh-tab:robust}\papertabletype\setlength{\tabcolsep}{3pt}
\begin{tabular*}{\paperdisplaywidth}{@{\extracolsep{\fill}}lrrrrrrr@{}}\toprule
输入 & $n$ & \shortstack{$R=S$\\运行占比} & $R$ 中位数 & $R$ 范围 & \shortstack{使用 1/2/3 维\\的次数} & \shortstack{用时中位数\\(ms)} & \shortstack{四分位距\\(ms)} \\\midrule
双尺度 & 256 & 5/20 & 11916 & 11674--12882 & 16/4/0 & 8.13 & 0.85 \\
双尺度 & 512 & 15/20 & 43559 & 43559--44308 & 20/0/0 & 31.64 & 0.77 \\
双尺度 & 1024 & 8/20 & 126540.5 & 125581--127602 & 19/1/0 & 138.61 & 3.03 \\
双尺度 & 4096 & 0/20 & 1558759 & 1550643--1574929 & 17/3/0 & 3517.04 & 93.57 \\
原构造 & 256 & 6/20 & 4592 & 4336--5357 & 16/4/0 & 8.37 & 0.87 \\
原构造 & 1024 & 1/20 & 36829.5 & 33760--37856 & 15/5/0 & 154.54 & 27.71 \\
原构造 & 4096 & 0/20 & 305076 & 286652--319402 & 13/7/0 & 4157.06 & 2620.25 \\
对称构造 & 512 & 4/20 & 5870 & 5358--6894 & 19/1/0 & 30.94 & 1.03 \\
分块 & 112 & 1/20 & 6861 & 6648--7500 & 0/20/0 & 2.38 & 0.17 \\
全异 & 1024 & 20/20 & 1048576 & 1048576--1048576 & 0/19/1 & 173.47 & 6.53 \\
\bottomrule\end{tabular*}
\papertabnote{第六列依次列出使用一维、二维和三维指纹的运行次数. 四分位距为用时的第 75 百分位数与第 25 百分位数之差，分位数按从 0 起算的位置 $19q$ 线性插值.}
\end{table}

两组计时使用的种子不同. 以 $n=256$ 的双尺度输入为例，表~\ref{zh-tab:native} 的 6 次配对运行中有 4 次需要两维指纹，表~\ref{zh-tab:robust} 的 20 次运行中则只有 4 次需要两维. 两组用时的中位数分别为 12.84 和 8.13~ms.

\Needspace{5\baselineskip}
例~1 原构造在 $n=4096$ 时的用时相对分散. 将 20 次运行按通过核验时的指纹维数分开，使用一维的 13 次运行中位用时为 4.12~s，使用两维的 7 次为 6.93~s. 增加一个分量就要再抽一个核向量，并重新遍历网格分组. 在全异输入上，没有等式可供合并，20 次均有 $R=S=N$，其中 19 次用两维，1 次用了三维.

\FloatBarrier

\subsection{输出次序与计数引理的核验}

对长度为 1 至 5、取值限于 $\{-1,0,2\}$ 的非降序数组，穷举全部 811 对等长输入，另测 100 组有理数输入和 16 组重数分布不均的输入. 对两轴均为 $(0,\ldots,n-1)$ 的情形，取 $n=2,3,4$，遍历全部 336 种标记方案. 为检验八维核验仍不通过时的处理，在碰撞输入上将每次抽取的素数固定为 2，12 次运行均退回逐格排序. 以上各组及表~\ref{zh-tab:paired} 的 144 次运行均与独立排序结果逐项相符.

对第~\ref{zh-sec:weight} 节的计数，分别从 $\{0,\ldots,5\}$ 中选出含 0、大小不超过 4 的集合构成两轴. 在 676 对集合的 68644 种标记情形中，共得到 55474 个非空的候选集合，其中 76 个集合的总权重恰为 3. 另在三个小网格上枚举抽样后可能得到的行空间，按其概率逐一求和，在模 2 和模 3 下共核对了 448 种情形，均满足式~\eqref{zh-eq:coverage}.

C++17 实现另与 Python 逐例核对了 928 组输入的森林边数、矩阵行数、指纹维数、稀疏乘次数、回退标记及收尾代表数，均一致. 其中包括 811 对小规模输入、100 对随机整数数组、12 组模 2 碰撞、4 组结构化输入和一组接近整数边界的输入. 两个额外测试的和值分别超出有符号 64 位整数的上下界，程序均在生成和值前拒绝输入.
\FloatBarrier

\Needspace{9\baselineskip}
\section{讨论}

\subsection{比较权限和适用范围}
例~1 的对称构造有 $\Theta(n^{3/2})$ 种和值. 在这族输入上，平衡行归并沿任一方向分行都需 $\Theta(N\log n)$ 时间，算法~2 的期望总时间则为 $\Theta(N)$. 两种算法的差别在于如何利用分散在不同行块中的等式. 行归并要等到两个行块相遇时才能拼接下标链，森林中的一条等式却可以同其他等式相加减，用来合并不在所选行列中的格.

对于 $S=\Theta(N)$ 的输入，即使每种和值只保留一个代表，最后仍需排定 $\Theta(N)$ 个代表的次序. 仅靠合并同值格，无法从定理~\ref{zh-thm:main} 得到一般输入上的 $o(N\log n)$ 时间界. Zamir\upcite{zamir} 用随机选出的坐标构造带符号的森林，按间距大小处理不等式. 在本文的比较模型中，即使已知全部成对和的次序，仍可能无法比较两个间距的大小. 如何直接利用原始成对和之间的不等式来减少排序开销，仍值得研究.

若允许 Zamir\upcite{zamir} 使用的常数项加和比较与随机字操作，可将其算法与算法~2 交错执行，先完成者给出结果. 两者都按原下标排列同值项. 交错执行所需的步数至多为先完成者步数的两倍，故无需预知 $S$ 就可得到期望时间界
\[
            O\bigl(N+\min\{S\log n,\,N\log\log n\}\bigr).
\]
这个组合使用较宽的比较权限. 在式~\eqref{zh-eq:test} 的限制下，当所有和值互异时，森林中一条边也没有，仍需寻找等值合并以外的办法.

\Needspace{13\baselineskip}
\subsection{标记概率与素数的选择}
行列的标记概率直接影响式~\eqref{zh-eq:K} 中的两项估计. 标记越密，越容易在所选行列中找到等式，但列出的格越多，估计增量秩时还要计入更多的标记坐标. 若要使这一步确定化，需在 $O(N)$ 时间内选出一组行列，使例外等式的总权重与尚需补足的秩同时足够小. 

素数的选择也会影响哪些格能够分开. 例如，在两轴上都取
\[
           (0,1,2,4,8,16,32,64,128,256,257).
\]
本例用坐标值作下标. 取所有 $t>0$ 对应的 $x_t+y_0=x_0+y_t$，再取
$x_{2t}+y_0=x_t+y_t$ ($t=1,2,4,\ldots,128$) 和 $x_{257}+y_0=x_{256}+y_1$.
这 19 条等式可以在未标记任何坐标时由一批 22 次抽样得到，其余三次取自身即可. 每个解都满足
\[
             x_{257}-x_0=257(x_1-x_0).
\]
此时 $H=256$. 若固定选用 257，和值不同的两格 $(257,0)$ 和 $(0,0)$ 对所有核向量都有相同指纹. 在同一域上重复抽取核向量也无法将它们分开，因而算法~2 计算每个分量时都独立重抽素数.

\subsection{实现开销与空间}
实验中，单批算法有时比多轮算法留下更多的代表，却花了更少的时间. 继续求核向量能否节省时间，取决于少排一些代表所省的比较能否抵消再次遍历网格和做有限域运算的开销. 在 $n=4096$ 的双尺度实例上，分组核验与求核两项合计已占总用时的 69.0\%. 减少对网格的重复读写，与改进稀疏乘同样值得考虑.

还可考察分块输出能否节省工作空间. 堆归并可用 $O(n)$ 个机器字逐项输出，两种算法分别保存下标链或各格的指纹与秩，最坏均需 $O(N)$ 空间.

\Needspace{9\baselineskip}
\section{结论}

对于小和集 $X+Y$，既可以在归并相邻行块时直接合并同值格，也可以从已知等式推断其他等值关系. 两种方法都只需比较原始成对和. 平衡行归并在 $S=O(n)$ 时达到确定性 $\Theta(N)$ 时间，并容许每轴有 $O(n/\log n)$ 个位置未知的离群坐标. 对更一般的小和集，先由部分行列建立等式森林，再抽取一批同值格对，收尾代表数的期望上界为 $S+O(n^{7/4})$. 由此得到 $O(N+S\log n)$ 的期望总时间界，通过常数个独立副本还可获得同阶的高概率保证. 当 $S=O(N/\log n)$ 时，两者都达到输出下界.

\Needspace{7\baselineskip}
\subsection*{研究与复现说明}
\noindent\textbf{版本与材料}\quad 本文在多轮算法\upcite{original} 和\href{https://github.com/WLDKK/xy-sorting-repro/releases/tag/strict-v1}{单批抽样研究札记}的基础上，给出了运行时间的尾概率分析和单批算法的对照实验. 前者的代码和记录见\href{https://github.com/WLDKK/xy-sorting-repro/releases/tag/v1.4.4}{版本 v1.4.4}，后者的参考程序与有限核验见 strict-v1.

\noindent\textbf{基金项目}\quad 国家自然科学基金 (62606412，62506308).

\noindent\textbf{利益冲突}\quad 作者声明无利益冲突.

\noindent\textbf{AI 使用声明}\quad 在本文稿的准备过程中，作者使用了 GPT-6.2 Astra 进行文本重组、文本翻译和代码编写整理等工作，并借助 AI 推敲单批算法及其证明、核对实验结果. 作者已对 AI 生成内容进行人工核查，并对全文内容的准确性、完整性和原创性承担全部责任.
\FloatBarrier
\clearpage
\fancyhead[L]{\small\color{ink}\refname}
\renewcommand{\refname}{References / 参考文献}
\pdfbookmark[0]{References / 参考文献}{bibliography}
\begingroup
\linespread{1.04}
\endgroup
\end{document}